\PassOptionsToPackage{hyphens}{url}
\documentclass[sigconf,nonacm,pbalance]{acmart}

\usepackage{tabularx}

\usepackage{xurl}
\makeatletter
\DeclareUrlCommand\path{\urlstyle{tt}\useOriginalUrlSetting\g@addto@macro\UrlBreaks{\do\-\do\_\do\.}\Urlmuskip=0mu plus 0.5mu}
\DeclareUrlCommand\codeid{\urlstyle{tt}\useOriginalUrlSetting\g@addto@macro\UrlBreaks{\do\-\do\_\do\.}}
\@ifpackageloaded{newtxmath}{}{\usepackage{amssymb}}
\makeatother
\usepackage{array}
\usepackage{enumitem}
\usepackage{placeins}

\theoremstyle{acmplain}
\newtheorem{theorem}{Theorem}
\newtheorem{lemma}{Lemma}
\newtheorem{corollary}{Corollary}
\newtheorem{proposition}{Proposition}
\theoremstyle{acmdefinition}
\newtheorem{definition}{Definition}

\newcommand{\sysbc}{ButterflyCloak}
\newcommand{\sysox}{\ensuremath{\mathcal{O}_{\mathrm{ext}}}}
\newcommand{\sysbs}{BiShield-TEE}

\newcommand{\supp}{\operatorname{supp}}
\newcommand{\Wpre}{\ensuremath{W_{\mathrm{pre}}}}
\newcommand{\Keff}{\ensuremath{K_{\mathrm{eff}}}}
\newcommand{\Thetac}{\ensuremath{\Theta_{\mathrm{cont}}}}
\newcommand{\bsRecovery}{98.46}

\newcommand{\bsRelW}{0.00219}
\newcommand{\bsTime}{255.0}
\newcommand{\bsGain}{9.11}
\newcommand{\bsRatioGain}{8.55}

\newcommand{\valHeadPublicMean}{76.35}
\newcommand{\valFullFTMean}{83.94}

\newcommand{\valHeadAttackMin}{91.95}
\newcommand{\valHeadAttackMax}{92.09}

\newcommand{\valHeadGapMax}{0.48}
\newcommand{\valQnliVictimAcc}{91.54}
\newcommand{\valQnliPublicMean}{69.37}

\newcommand{\valQnliFullFTMean}{72.91}

\newcommand{\valQnliAttackMin}{90.87}
\newcommand{\valQnliAttackMax}{90.98}
\newcommand{\valQkvPublicMSE}{2.56\times10^{-3}}
\newcommand{\valQkvRecoveredMSE}{9.76\times10^{-5}}
\newcommand{\valQkvFactor}{26.3}

\newcommand{\qvalChatVicSolve}{35.2}

\newcommand{\qvalChatVicLimit}{8.2}
\newcommand{\qvalChatPubInstKL}{0.2043}

\newcommand{\qvalChatPubInstSolve}{34.0}
\newcommand{\qvalChatPubInstAnswerAgreement}{21.5}

\newcommand{\qvalChatPubInstLimit}{25.0}

\newcommand{\qvalChatDiagBaseVicTokenAgreement}{85.6}
\newcommand{\qvalChatDiagBaseVicSolve}{17.2}

\newcommand{\qvalChatOxInstKL}{0.0179}
\newcommand{\qvalChatOxInstTokenAgreement}{97.1}
\newcommand{\qvalChatOxInstSolve}{30.5}
\newcommand{\qvalChatOxInstAnswerAgreement}{31.6}

\newcommand{\qvalChatOxInstLimit}{8.2}
\newcommand{\qvalChatBsInstKL}{0.0081}
\newcommand{\qvalChatBsInstTokenAgreement}{97.7}
\newcommand{\qvalChatBsInstSolve}{28.1}
\newcommand{\qvalChatBsInstAnswerAgreement}{28.9}

\newcommand{\qvalChatBsInstLimit}{10.2}

\newcommand{\qvalChatBsInstAdapTokenAgreement}{97.1}
\newcommand{\qvalChatBsInstAdapSolve}{28.9}

\newcommand{\ccsAttackAssetA}{%
\begin{tabular}{@{}llrrrrr@{}}
\toprule
Family & Shape & $\Wpre$ & Joint I\&O & \sysbs{} & Bilateral $\sysox{}$ ($T=1/4$)$^\S$ & \sysbc{} \\
\midrule
$W_q$ & $768\times768$ & $0.01668$ & $1.0002$ & $0.00235$ ($97.8\%$) & $0.00383/0.00244$ ($94.6/97.8\%$) & Functional fit$^\P$ \\
$W_k$ & $768\times768$ & $0.01669$ & $1.0003$ & $0.00238$ ($97.9\%$) & $0.00378/0.00243$ ($94.8/97.8\%$) & Functional fit$^\P$ \\
$W_v$ & $768\times768$ & $0.02080$ & $1.0007$ & $0.00215$ ($98.9\%$) & $0.00437/0.00316$ ($95.5/97.7\%$) & Functional fit$^\P$ \\
$W_o$ & $768\times768$ & $0.02168$ & $1.0006$ & $0.00215$ ($99.0\%$) & $0.00448/0.00331$ ($95.7/97.7\%$) & $0.00088$ ($99.5\%$)$^\ddagger$ \\
$W_{f_1}$ & $768\times3072$ & $0.01877$ & $0.8905$ & $0.00256$ ($98.1\%$) & $0.00351/0.00275$ ($96.5/97.8\%$) & $0.00077$ ($99.7\%$)$^\ddagger$ \\
$W_d$ & $3072\times768$ & $0.01797$ & $1.3430$ & $0.00158$ ($99.1\%$) & $0.00367/0.00286$ ($95.4/97.4\%$) & $0.00268$ ($95.7\%$)$^\ddagger$ \\
\midrule
\textbf{ALL} & $72$ tensors & $0.01877$ & $1.0392$ & $0.00219$ ($98.5\%$) & $0.00394/0.00283$ ($95.4/97.7\%$) & \shortstack{$35$ weights +\\$36$ Q/K/V fits}$^\P$ \\
\bottomrule
\end{tabular}

\par\smallskip
\begin{tabular}{@{}lrrr@{}}
\toprule
Functional component & Projections & Public held-out MSE & Fitted held-out MSE \\
\midrule
\sysbc{} Q/K/V & $36$ & $\valQkvPublicMSE$ & $\valQkvRecoveredMSE$ \\
\bottomrule
\end{tabular}

}

\newcommand{\ccsAttackAssetB}{%
\textit{Pipeline statistics}
\par\smallskip
\begin{tabular}{@{}lrrrrr@{}}
\toprule
Noise / dtype & $\|E\|_2/\|A\|_2$ & Support (B; O) & Fits (B/O) & Unflagged (B/O) & Median $\epsilon_{\mathrm{Gr}}$ (B/O) \\
\midrule
$0$ & $0$ & $40/40; 40/40$ & $40/40$ & $40/40$ & $5.5\mathrm{e}{-16}/5.5\mathrm{e}{-16}$ \\
$1.0\mathrm{e}{-6}$ & $4.9\mathrm{e}{-7}$ & $40/40; 35/40$ & $40/35$ & $40/35$ & $3.1\mathrm{e}{-7}/3.1\mathrm{e}{-7}$ \\
$1.0\mathrm{e}{-5}$ & $4.9\mathrm{e}{-6}$ & $40/40; 34/40$ & $40/34$ & $40/34$ & $3.1\mathrm{e}{-6}/3.1\mathrm{e}{-6}$ \\
$1.0\mathrm{e}{-4}$ & $4.9\mathrm{e}{-5}$ & $40/40; 34/40$ & $40/34$ & $40/34$ & $3.0\mathrm{e}{-5}/3.1\mathrm{e}{-5}$ \\
$1.0\mathrm{e}{-3}$ & $4.9\mathrm{e}{-4}$ & $31/40; 32/40$ & $31/32$ & $31/32$ & $3.1\mathrm{e}{-4}/3.1\mathrm{e}{-4}$ \\
$1.0\mathrm{e}{-2}$ & $4.9\mathrm{e}{-3}$ & $15/40; 15/40$ & $15/15$ & $14/15$ & $4.2\mathrm{e}{-3}/4.2\mathrm{e}{-3}$ \\
FP32 & $1.6\mathrm{e}{-8}$ & $40/40; 26/40$ & $40/26$ & $40/26$ & $1.1\mathrm{e}{-8}/1.2\mathrm{e}{-8}$ \\
FP16 & $1.3\mathrm{e}{-4}$ & $40/40; 36/40$ & $40/36$ & $40/36$ & $9.0\mathrm{e}{-5}/9.7\mathrm{e}{-5}$ \\
\bottomrule
\end{tabular}
\par\smallskip
\textit{Evaluation-only theoretical diagnostics}
\par\smallskip
\begin{tabular}{@{}lrrrrrrrr@{}}
\toprule
Noise / dtype & $0$ & $1.0\mathrm{e}{-6}$ & $1.0\mathrm{e}{-5}$ & $1.0\mathrm{e}{-4}$ & $1.0\mathrm{e}{-3}$ & $1.0\mathrm{e}{-2}$ & FP32 & FP16 \\
\midrule
Cond.\ B (\%) & $100.0$ & $72.5$ & $72.5$ & $35.0$ & $0.0$ & $0.0$ & $97.5$ & $5.0$ \\
Cond.\ O (\%) & $100.0$ & $17.5$ & $17.5$ & $15.0$ & $0.0$ & $0.0$ & $0.0$ & $0.0$ \\
DK hold (\%) & $100.0$ & $100.0$ & $100.0$ & $100.0$ & $100.0$ & $100.0$ & $100.0$ & $100.0$ \\
\bottomrule
\end{tabular}

}

\newcommand{\ccsAttackAssetC}{%
\begin{tabular}{@{}lrrrrrrrr@{}}
\toprule
$(n,m,\rho,T)$ & \shortstack{Persistent\\trials} & \shortstack{Lemma~\ref{th:persistent}\\bound (\%)} & Success/eligible & Mx/Rp & $\epsilon_{\mathrm{act}}$ & $\epsilon_M$ & $\epsilon_{\mathrm{Gr}}$ & Time \\
\midrule
$(16,12,12,3)$ & $4$ & $3.6$ & $96/96$ & $32.15/0.57$ & $4.3\mathrm{e}{-15}$ & $7.6\mathrm{e}{-15}$ & $3.2\mathrm{e}{-15}$ & $0.02\mathrm{s}$ \\
$(16,12,12,4)$ & $0$ & $0.24$ & $100/100$ & $28.00/0.50$ & $1.6\mathrm{e}{-15}$ & $3.7\mathrm{e}{-15}$ & $1.7\mathrm{e}{-15}$ & $0.03\mathrm{s}$ \\
$(16,14,10,4)^\dagger$ & $0$ & $0.24$ & $100/100$ & $20.86/0.37$ & $1.4\mathrm{e}{-15}$ & $1.8\mathrm{e}{-15}$ & $1.2\mathrm{e}{-15}$ & $0.03\mathrm{s}$ \\
$(32,24,24,3)$ & $2$ & $1.7$ & $98/98$ & $51.44/0.43$ & $6.3\mathrm{e}{-15}$ & $6.3\mathrm{e}{-15}$ & $6.4\mathrm{e}{-15}$ & $0.11\mathrm{s}$ \\
$(32,24,24,4)$ & $0$ & $0.054$ & $100/100$ & $72.00/0.60$ & $1.7\mathrm{e}{-15}$ & $2.2\mathrm{e}{-15}$ & $9.3\mathrm{e}{-16}$ & $0.15\mathrm{s}$ \\
$(32,24,24,5)$ & $0$ & $0.0017$ & $100/100$ & $51.90/0.43$ & $1.3\mathrm{e}{-15}$ & $2.5\mathrm{e}{-15}$ & $1.4\mathrm{e}{-15}$ & $0.15\mathrm{s}$ \\
$(48,36,36,4)$ & $0$ & $0.023$ & $50/50$ & $99.36/0.54$ & $1.1\mathrm{e}{-15}$ & $1.4\mathrm{e}{-15}$ & $1.6\mathrm{e}{-15}$ & $0.43\mathrm{s}$ \\
\bottomrule
\end{tabular}

}

\newcommand{\ccsAttackAssetD}{%
\textit{(a) Wrapper configuration and dimension bounds}
\par\smallskip
\begin{tabular}{@{}llrr@{}}
\toprule
Group / scheme & Keys; mask & $\Keff$ bound & $\Keff/(dn)$ \\
\midrule
\textbf{G1: SOTER/TSQP}$^\dagger$~\cite{soter,tsqp} & 1-sd Id; Scale $D$; $0$ & $d\ (n)$ & $.03(.13)/.13\%$ \\
\textbf{G1: TransLinkGuard}~\cite{translinkguard} & 2-sd $\Pi_{L,R}$; Identity; $0$ & $0$ & $.00/.00\%$ \\
\textbf{G1: NNSplitter/Mag.}$^\dagger$~\cite{nnsplitter,magnitude} & 1-sd Id; Identity; $1\%S$ & $0\ ({+}\rho_sdn)$ & $.00\%\ ({+}1\%S)$ \\
\textbf{G1: LoRO}~\cite{loro} & 1-sd Id; Identity; Rk-$2$ & $2(d+n-2)$ & $.33/.52\%$ \\
\midrule
\textbf{G2: ShadowNet}~\cite{shadownet} & 1-sd $\Pi_R$; Scale $D$; $0$ & $d\ (n)$ & $.03(.13)/.13\%$ \\
\textbf{G2: GroupCover}~\cite{groupcover} & 1-sd $\sigma$; $2\times2\ B$; $0$ & $d\ (n)$ & $.03(.13)/.13\%$ \\
\textbf{G2: ArrowCloak}~\cite{arrowmatch} & 1-sd $\Pi_R$; Scale $D$; Rk-$1$ & $2d+n-1^\S$ & $.20(.29)/.29\%$ \\
\textbf{G2: $\mathcal O_{\mathrm{prior}}$}~\cite{boundary} & 1-sd $\Pi_{L,R}$; $D$; Rk-$2{+}1\%S$ & $3d+2n-4^\S$ & $.36(.46)/.65\%$ \\
\midrule
\textbf{G3: \sysbc{}}~\cite{beyond} & Bnd $\Pi_L$; $D+\mathrm{LN}$; butterfly & n/a; LN $2d$ & --- \\
\textbf{G3: $\sysox{}$ ($T=1$)}~\cite{boundary} & Bil $\sigma_{L,R}$; Bil $B$; Rk-$2{+}1\%S$ & $3(d+n)-4$ & $.49/.78\%$ \\
\textbf{G3: $\sysox{}$ ($T=4$)}~\cite{boundary} & Bil $\sigma_{L,R}$; Bil $B$; Rk-$2{+}1\%S$ & $d+n$ (aligned) & $.16/.26\%$ \\
\textbf{G3: \sysbs{}}~\cite{bishield} & Bil $\{\pm1\}$; $(D_{l,r},u,v)$ & $2(d+n)-3$ & $.33/.52\%$ \\
\bottomrule
\end{tabular}
\par\smallskip
\textit{(b) Layer-level reconstruction metrics}
\par\smallskip
\begin{tabular}{@{}lrrrrr@{}}
\toprule
& \multicolumn{4}{c}{Relative weight error $\mathrm{relW}$ $\downarrow$} & Update-energy recovery $\uparrow$ \\
\cmidrule(lr){2-5}
Group / scheme & PP & SL & LS/JIO & Proposed & Proposed (\%) \\
\midrule
\textbf{G1: SOTER/TSQP}$^\dagger$~\cite{soter,tsqp} & $.0004$ & $.0004$ & $.0005$ & $\mathbf{0.00038}$ & $99.96\%$ \\
\textbf{G1: TransLinkGuard}~\cite{translinkguard} & $.0000$ & $14.23$ & $.9126$ & $\mathbf{0.00000}$ & $100.00\%$ \\
\textbf{G1: NNSplitter/Mag.}$^\dagger$~\cite{nnsplitter,magnitude} & $.0026$ & $.5006$ & $.4151$ & $\mathbf{0.00259}$ & $98.30\%$ \\
\textbf{G1: LoRO}~\cite{loro} & $.0011$ & $.7007$ & $.0012$ & $\mathbf{0.00110}$ & $99.69\%$ \\
\midrule
\textbf{G2: ShadowNet}~\cite{shadownet} & $.0004$ & $.0004$ & $.0005$ & $\mathbf{0.00038}$ & $99.96\%$ \\
\textbf{G2: GroupCover}~\cite{groupcover} & $.5030$ & $.4921$ & $.0007$ & $\mathbf{0.00044}$ & $99.95\%$ \\
\textbf{G2: ArrowCloak}~\cite{arrowmatch} & $.0009$ & $.0441$ & $.5072$ & $\mathbf{0.00084}$ & $99.82\%$ \\
\textbf{G2: $\mathcal O_{\mathrm{prior}}$}~\cite{boundary} & $.0187$ & $.8638$ & $.6468$ & $\mathbf{0.00286}$ & $97.94\%$ \\
\midrule
\textbf{G3: \sysbc{}}~\cite{beyond} & $59.49$ & $8.768$ & $.6344$ & $\mathbf{0.00054}$ & $99.95\%$ \\
\textbf{G3: $\sysox{}$ ($T=1$)}~\cite{boundary} & $.3834$ & $1.074$ & $.6691$ & $\mathbf{0.00288}$ & $97.91\%$ \\
\textbf{G3: $\sysox{}$ ($T=4$)}~\cite{boundary} & $.2401$ & $1.074$ & $.6691$ & $\mathbf{0.00268}$ & $98.19\%$ \\
\textbf{G3: \sysbs{}}~\cite{bishield} & $18.96$ & $17.98$ & $1.257$ & $\mathbf{0.00211}$ & $98.83\%$ \\
\bottomrule
\end{tabular}

}

\newcommand{\ccsAttackAssetE}{%
\begin{tabular}{@{}lcrr@{}}
\toprule
Model / training & Seeds & Accuracy (\%) & Victim agr.\ (\%) \\
\midrule
\multicolumn{4}{@{}l@{}}{\textbf{BERT-Base SST-2 ($872$ val.; victim $92.43\%$)}} \\
Public + head & 5 & $76.35\pm0.29$ & $78.88\pm0.21$ \\
Public full fine-tuning & 3 & $83.94\pm0.70$ & $85.02\pm0.85$ \\
$\sysox{}$ (bilateral, $T=1$) & 5 & $91.95\pm0.10$ & $99.29\pm0.10$ \\
$\sysox{}$ (bilateral, $T=4$) & 5 & $91.97\pm0.16$ & $99.31\pm0.16$ \\
$\sysox{}$ (released grid) & 5 & $92.09\pm0.00$ & $99.43\pm0.00$ \\
\sysbs{} (static) & 5 & $91.97\pm0.00$ & $99.31\pm0.00$ \\
\sysbc{} (boundary) & 5 & $91.95\pm0.13$ & $99.29\pm0.13$ \\
\midrule
\multicolumn{4}{@{}l@{}}{\textbf{BERT-Base QNLI ($5{,}463$ val.; victim $91.54\%$)}} \\
Public + head & 5 & $69.37\pm0.09$ & $69.73\pm0.11$ \\
Public full fine-tuning & 3 & $72.91\pm1.79$ & $73.70\pm1.87$ \\
$\sysox{}$ (released grid) & 5 & $90.87\pm0.03$ & $97.38\pm0.02$ \\
\sysbs{} (static) & 5 & $90.98\pm0.02$ & $97.43\pm0.02$ \\
\bottomrule
\end{tabular}

}

\newcommand{\ccsAttackAssetF}{%
\begin{tabular}{@{}lrrrrr@{}}
\toprule
& \multicolumn{2}{c}{Teacher-forced ($200$)} & \multicolumn{3}{c}{Greedy ($256$)} \\
\cmidrule(lr){2-3}\cmidrule(lr){4-6}
Model / surrogate & KL & Token agreement & Answer agreement & Solve accuracy & Cap rate \\
\midrule
Victim & $0.0000$ & $100.0$ & $99.6^{\ast}$ & $35.2$ & $8.2$ \\
Public Instruct ($\Wpre$) & $0.2043$ & $91.6$ & $21.5$ & $34.0$ & $25.0$ \\
$\sysox{}$ surrogate & $0.0179$ & $97.1$ & $31.6$ & $30.5$ & $8.2$ \\
\sysbs{} surrogate & $0.0081$ & $97.7$ & $28.9$ & $28.1$ & $10.2$ \\
Public Base (non-parent) & $0.3327$ & $89.0$ & $21.5$ & $25.4$ & $77.7$ \\
Base + exact victim $W$ & $0.3336$ & $85.6$ & $17.2$ & $17.2$ & $84.8$ \\
\bottomrule
\end{tabular}

}

\begin{document}
\emergencystretch=1em

\title[Recovering Weights and Activations in TEE-Offloaded Models]{Recovering Weights and Activations in TEE-Offloaded Models:\texorpdfstring{\\}{ }Checkpoint Fitting and Replay Geometry}

\author{Guoxiao Liu}
\authornote{These authors contributed equally to this work.}
\affiliation{%
  \institution{Tsinghua University}
  \country{China}
}
\email{lgx22@mails.tsinghua.edu.cn}

\author{Menghui Zhang}
\authornotemark[1]
\affiliation{%
  \institution{Shandong University}
  \country{China}
}
\email{zhangmenghui@mail.sdu.edu.cn}

\author{Chunhuan Zhao}
\affiliation{%
  \institution{Tsinghua University}
  \country{China}
}
\email{zhaochunhuan@outlook.com}

\author{Jiejing Wen}
\authornote{Corresponding author.}
\affiliation{%
  \institution{Shandong University}
  \country{China}
}
\email{jjwen@sdu.edu.cn}

\renewcommand{\shortauthors}{Liu et al.}

\begin{abstract}
Transformer inference can exceed the memory available in a resource-constrained
trusted execution environment (TEE). Offloading linear layers to an untrusted GPU
exposes obfuscated weights and boundary activation streams to the host.
We study what those observations reveal about private model updates and
internal activations.

With a public checkpoint, local fitting on the correct discrete branch and
sparse support loses only the tangent component of a small update to first
order. In local experiments, we estimate all $72$ BERT-Base linear tensors
under \sysbs{} and $\sysox{}$. With conditionally aligned boundary inputs,
the \sysbc{} simulation estimates $35$ weights and fits $36$ attention
projections functionally. In the
Qwen2.5-0.5B evaluation, surrogates improve greedy answer agreement with the
victim but solve fewer problems than the public parent.

Without a public checkpoint, linked noiseless views of a fixed activation
matrix across at least three epochs yield almost-sure recovery of activations
and input keys up to a common permutation in exact arithmetic. This result
applies to the continuous random-matching variant under the stated
identifiability assumptions and no persistent pair. In the integer-grid
controls, the same pipeline does not achieve full recovery.

\end{abstract}



\maketitle

\section{Introduction}
\label{sec:intro}

\noindent\textbf{Observation 1.} Key non-uniqueness does not imply weight
confidentiality. A public pretrained checkpoint can constrain an estimate
of private fine-tuned weights even when several keys explain the
observation~\cite{attention,bert,llama,qwen,phi3,mobilellm,apple}.

\noindent\textbf{Observation 2.} Key refresh can preserve activation geometry.
When multiple epochs expose linkable views of the same internal activation
matrix, the views still share structure. This observation requires a fixed
$X$ and does not apply when per-pass input masking changes it.

\begin{figure*}[t]
\centering
\includegraphics{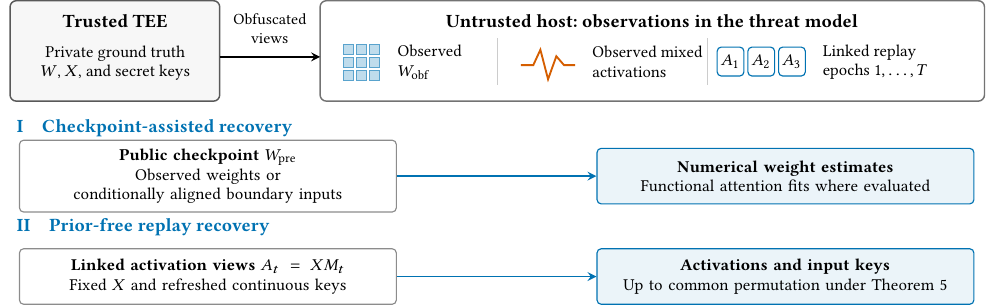}
\caption{Modeled host observations and recovery outputs. Conditionally aligned
boundary inputs are supplied to the simulation. Table~\ref{tab:protocol_scope}
gives the observation budgets. The aligned-weight result is separate
(\S\ref{sec:leakage}).}
\Description{Private weights, activations, and keys are inside the TEE.
The modeled host view contains obfuscated weights and mixed activations.
The checkpoint route uses either observed weights or conditionally aligned
boundary inputs. The replay route uses linked mixed views of fixed
activations under continuous keys and recovers activations and input keys
up to a common permutation under its stated conditions.}

\label{fig:lcaw_sop}
\end{figure*}

Memory pressure can make full enclave execution costly in the
resource-constrained settings we consider~\cite{occlumency,darknetz}. In the
partition in Figure~\ref{fig:lcaw_sop}, the enclave delegates linear operations
to an untrusted GPU and retains keys, mask cancellation, and selected
nonlinearities~\cite{slalom,soter,shadownet,translinkguard}. The host can
inspect GPU memory and boundary traffic in our threat
model~\cite{sok,deepsteal,hermes}. This exposes an obfuscated weight stream
and an activation stream that depends on the offload interface.

\noindent\textbf{Algebraic wrappers and host observations.}
Earlier analyses used public checkpoints to study leakage from unilateral
permutations and scalings~\cite{noprivacy,arrowmatch,beyond,boundary,bishield}.
The three wrappers in \S\ref{sec:model} use different protections:
\sysbs{} uses non-unique bilateral keys~\cite{bishield},
$\sysox{}$ combines bilateral block keys with additive masks~\cite{boundary},
and \sysbc{} removes its full-rank butterfly mask inside the
enclave~\cite{beyond}. We ask what information remains exposed through the
weight and activation streams.

\noindent\textbf{Contributions.}
We study published wrappers and use an adapted SpectralLeak baseline
(\S\ref{sec:eval}); \S\ref{sec:related} distinguishes earlier checkpoint-based
analyses from the following contributions.

\noindent\emph{Local weight analysis.}
On the correct discrete branch, with fixed sparse support and a small
update, our tangent projection characterizes first-order information loss
in checkpoint fitting (\S\ref{sec:regime2}).

\noindent\emph{Numerical recovery and functional fitting.}
SOP-VarPro addresses bilateral weight mixing. For \sysbc{}, we separately
estimate numerical weights and fit attention outputs in simulation with
conditionally aligned inputs (\S\ref{sec:regime2}).

\noindent\emph{Prior-free replay geometry.}
For linked views with continuous random-matching normalized block keys,
we give an activation and input-key recovery algorithm and its conditions.
Integer-grid controls separate direction leakage from full recovery
(\S\ref{sec:regime1}, \S\ref{sec:eval_blind}).
\section{System Model, Target Defenses, and Threat Regimes}
\label{sec:model}

\subsection{Offloaded Linear Layers and Wrapper Model}
Consider a linear layer with private weight matrix $W \in \mathbb{R}^{d \times n}$.
In fine-tuned deployments initialized from a public pre-trained checkpoint
$\Wpre$, we write $W = \Wpre + \Delta$, where $\|\Delta\|_F \ll \|\Wpre\|_F$.
Given a batch of $m$ token activations $X \in \mathbb{R}^{m\times d}$ (or
$\mathbb{R}^{m\times n}$ when indexing input channels by $n$ in
\S\ref{sec:regime1}), the enclave delegates the $O(mdn)$ matrix multiplication
to the untrusted GPU while applying lightweight key transforms, mask
cancellations, and nonlinearities inside the enclave
(Figure~\ref{fig:lcaw_sop}). We measure relative weight recovery error
by $\mathrm{relW}=\|\widehat W-W\|_F/\|W\|_F$.

\begin{definition}[Wrapper Model]
\label{def:lcaw}
Existing TEE linear-layer defenses follow one of two architectural pathways:
\begin{enumerate}[leftmargin=*,labelsep=0.45em,topsep=2pt,itemsep=1pt,parsep=0pt]
\item \textbf{Weight-side wrappers:} At key-refresh epoch $t$, the defense
stores $W_{\mathrm{obf},t} = M_{L,t}^{-1}(W + L_t + S)M_{R,t}$ on the GPU,
where $M_{L,t}\in\mathbb{R}^{d\times d}$ and $M_{R,t}\in\mathbb{R}^{n\times n}$
are invertible keys, $L_t=U_{r,t}V_{r,t}^\top$ is a per-view rank-$r$ mask
($r=O(1)$), and $S$ is a static sparse mask with at most $s = \rho_s dn$
nonzeros ($\rho_s \ll 1$). On each pass, the enclave sends
$A_{\mathrm{in},t}=XM_{L,t}$ to the GPU, receives
$A_{\mathrm{out},t}=A_{\mathrm{in},t}W_{\mathrm{obf},t} = X(W+L_t+S)M_{R,t}$,
and applies $M_{R,t}^{-1}$ and subtracts $X(L_t+S)$ inside the TEE. We summarize
a weight-side family by $(\Pi,\Thetac,r,s)$, where $\Pi$ is the finite set of
discrete permutation/sign choices and $\Thetac$ is the smooth manifold of
continuous key parameters $(\theta_L,\theta_R)$ of dimension $O(d+n)$.
\item \textbf{Boundary-stripped wrappers (\sysbc{}):} The defense publishes
$W_{\mathrm{obf}} = \Pi_{\mathrm{row}}(DW + \alpha M_{\mathrm{bfly}})$ using a
full-rank butterfly matrix $M_{\mathrm{bfly}}$ with fast $\widetilde{O}(d+n)$
multiplication. The enclave cancels $\alpha X M_{\mathrm{bfly}}$ before
LayerNorm and GELU. The learned post-LayerNorm affine map has $2d$ parameters
$(\gamma,\beta)\in\mathbb{R}^{2d}$; boundary alignment and residual-scale
estimation remain separate steps in \S\ref{sec:discussion-boundary}.
\end{enumerate}
\end{definition}

Table~\ref{tab:lcaw_taxonomy} (\S\ref{sec:eval_end2end}) groups thirteen
representative configurations into single-primitive (\textbf{G1}), composite
unilateral/group (\textbf{G2}), and bilateral or boundary-stripped wrappers
(\textbf{G3}). Across all weight-side schemes, the continuous keys and low-rank
masks have few effective degrees of freedom relative to $dn$:

\begin{proposition}[Effective parameter count of weight wrappers]
\label{prop:lcaw-reduction}
All twelve prior weight-obfuscation defenses and the canonical unilateral
wrapper $\mathcal{O}_{\mathrm{prior}}$~\cite{boundary} in
Table~\ref{tab:lcaw_taxonomy} follow Definition~\ref{def:lcaw}. For every
weight-side wrapper, the continuous keys and rank-$r$ masks have at most
$\Keff(d,n)\le3(d+n)-4=O(d+n)$ effective parameters (excluding the $s$ sparse
entries of $S$): specifically, $\Keff\le2(d+n)-3$ for \sysbs{} and
$\Keff\le3(d+n)-4$ for bilateral $\sysox{}$. Boundary-stripped \sysbc{} leaves
$2d$ post-LayerNorm affine parameters across exposed sub-layer boundaries.
Scheme-by-scheme counts are derived in Appendix~\ref{app:proofs}.
\end{proposition}

\subsection{The Three Primary Target Defenses}
We focus on three G3 defenses from recent literature.

\textbf{1.~$\sysox{}$ (Bilateral $2\times 2$ unimodular block mixing with
low-rank and sparse masks~\cite{boundary}).}
In $\sysox{}$~\cite[Secs.~6.2--6.3, Eq.~(18)]{boundary}, epoch $t$ publishes
$W_{\mathrm{obf},t} = M_{L,t}^{-1}(W+L_t+S)M_{R,t}$ and sends mixed activations
$A_t = X M_{L,t}$ to the GPU, where $L_t$ is a per-epoch low-rank mask and $S$
is a $1\%$-sparse mask. Appendix~C of~\cite{boundary} defines keys from
invertible small blocks and introduces the unimodular $2\times 2$ block
construction for an $n\times n$ key $M_t \in \mathcal{M}$:
\begin{equation}
\label{eq:block_law}
M_t = \Pi_{\mathrm{out},t}\operatorname{diag}(B_{t,1},\dots,B_{t,n/2})\Pi_{\mathrm{in},t},
\end{equation}
where each $2\times 2$ block is parameterized by $(\alpha,\beta)$ as
$B(\alpha,\beta) := \bigl(\begin{smallmatrix}1 & \alpha \\ \beta & 1+\alpha\beta\end{smallmatrix}\bigr)$,
with $\det B(\alpha,\beta)=1$ and inverse
$B(\alpha,\beta)^{-1} = \bigl(\begin{smallmatrix}1+\alpha\beta & -\alpha\\ -\beta & 1\end{smallmatrix}\bigr)$.
Here $\Pi_{\mathrm{out},t}$ pairs the $n$ columns (atoms) of $X$ into $n/2$
disjoint two-atom blocks (a perfect matching $\sigma_t$), and $\Pi_{\mathrm{in},t}$
permutes the mixed output columns. Table~\ref{tab:oext-configs} distinguishes
the released code (commit \texttt{55b6db58}) from our two controls.
The continuous variant also uses a different weight-mask rank and strength,
so differences between the weight experiments cannot be attributed to
matching or block parameters alone.

\begin{table}[t]
\centering
\caption{The three $\sysox{}$ configurations. The random-matching grid
control evaluates activations. Its weight masks are outside that comparison.}
\label{tab:oext-configs}
\footnotesize
\begin{tabularx}{\columnwidth}{@{}p{.34\columnwidth}X@{}}
\toprule
Configuration & Pairing, key family, and scope \\
\midrule
Released fixed grid & Fixed adjacent pairs, $\alpha,\beta\in\{-2,-1,0,1,2\}$.
Rank-$1$ mask with norm $\approx3\|W\|_F$. Static weights and replay control. \\
Random-matching grid & Uniform random pairs on the same grid.
Replay control in \S\ref{sec:eval_blind}. \\
Continuous random matching & Uniform random pairs,
$\alpha,\beta\sim U[-0.8,0.8]$ independently. Weight experiments use rank-$2$
$L_t$ with $\|L_t\|_F=\|W\|_F$ and $1\%$-sparse $S$ at $5\times$ RMS.
Theorem~\ref{th:blind} concerns this key family. \\
\bottomrule
\end{tabularx}
\end{table}

\textbf{2.~\sysbs{} (Bilateral diagonal scaling and Householder
reflections~\cite{bishield}).}
\sysbs{}~\cite[Sec.~5, App.~E.4]{bishield} is a zero-query static weight
defense that publishes $W_{\mathrm{obf}} = M_L^{-1} W M_R$ with
$M_L^{-1} = H(u_\star)D_l^\star$ and $M_R = D_r^\star G(v_\star)$, where
$H(u_\star)=I_d - 2u_\star u_\star^\top$ ($u_\star\in S^{d-1}$) and
$G(v_\star)=I_n - 2v_\star v_\star^\top$ ($v_\star\in S^{n-1}$) are Householder
reflections and $D_l^\star, D_r^\star$ have entries drawn log-uniformly from
$[-10,-0.1]\cup[0.1,10]$ ($\kappa(D_l^\star),\kappa(D_r^\star)\le 10^2$).
Expanding around the diagonally scaled core $M_\star \triangleq D_l^\star W D_r^\star$
shows that $W_{\mathrm{obf}} = M_\star + L_{\mathrm{eff}}(u_\star,v_\star)$ is
a rank-$2$ perturbation of $M_\star$:
\begin{equation}
\label{eq:bishield_rank2}
L_{\mathrm{eff}} = -2u_\star(u_\star^\top M_\star) - 2(M_\star v_\star)v_\star^\top + 4(u_\star^\top M_\star v_\star)u_\star v_\star^\top.
\end{equation}

\textbf{3.~\sysbc{} ($512\times$ full-rank butterfly mask stripped at sub-layer
boundaries~\cite{beyond}).}
\sysbc{}~\cite[Eq.~(20), App.~F]{beyond} publishes $W_{\mathrm{obf}} =
\Pi_{\mathrm{row}}(DW + \alpha M_{\mathrm{bfly}})$, where $M_{\mathrm{bfly}}$ is a
keyed butterfly of the input width (a product of $\lceil\log_2 n\rceil$ orthogonal
$2\times 2$ stages), shaped to $W$ by truncating or stacking across output rows,
and scaled to $\alpha = 512\,\operatorname{med}_i\|(DW)_{i,:}\|_2 /
\operatorname{med}_i\|(M_{\mathrm{bfly}})_{i,:}\|_2$. On the static weight channel,
the (near-)orthonormal rows of $M_{\mathrm{bfly}}$ leak $100\%$ of
$\Pi_{\mathrm{row}}$ and $D$ (median relative error $7.5\times 10^{-4}$;
\S\ref{sec:discussion-boundary}), vs.\ the $0.117\%$ baseline
in~\cite[Table~12]{beyond}. Rather than peel the static mask, we use runtime
boundaries after the enclave cancels $\alpha X M_{\mathrm{bfly}}$ before
LayerNorm and GELU. Boundary regression uses aligned streams; cancellation
of the additive butterfly term alone does not establish that raw GPU buffers
are free of permutation or scaling (\S\ref{sec:discussion-boundary}).

\subsection{Threat Model and Attack Regimes}
\label{sec:protocol}

\begin{table}[t]
\centering
\caption{Attack resources and recovered objects in the evaluated defense
configurations. $T$ counts linked replay epochs or, for conditional weight-mask
removal, already-aligned weight views.}
\label{tab:protocol_scope}
\scriptsize
\setlength\tabcolsep{1.4pt}
\begin{tabular}{@{}>{\raggedright\arraybackslash}p{0.25\columnwidth}>{\raggedright\arraybackslash}p{0.245\columnwidth}c>{\raggedright\arraybackslash}p{0.13\columnwidth}>{\raggedright\arraybackslash}p{0.235\columnwidth}@{}}
\toprule
Target / variant & Evaluation inputs & $\Wpre$ & Epochs & Recovered object (\S) \\
\midrule
\sysbs{}~\cite{bishield} & Static $W_{\mathrm{obf}}$ & Yes & $0$ (static) & $\widehat W$ (\S\ref{sec:sop-varpro}, \ref{sec:eval_end2end}) \\
$\sysox{}$ (integer grid) & Static $W_{\mathrm{obf}}$ & Yes & $0$ (static) & $\widehat W$, keys (\S\ref{sec:eval_end2end}, \ref{sec:eval_blind}) \\
$\sysox{}$ (cont.\ bil.) & $W_{\mathrm{obf},t}, A_t = X M_{L,t}$ & Yes & $T\in\{1,4\}$ & $\widehat W, X, M_t$ (\S\ref{sec:sop-varpro}, \ref{sec:eval_end2end}) \\
\sysbc{}~\cite{beyond} & Conditionally aligned inputs & Yes & $T=1$ & $35$ weights + $36$ functional Q/K/V fits$^\dagger$ (\S\ref{sec:discussion-boundary}, \ref{sec:eval_end2end}) \\
\midrule
$\sysox{}$ (continuous blind replay) & Linked $A_t = X M_t$ & No & $T\ge 3$ & $X\Pi_\star^\top, \Pi_\star M_t$ (\S\ref{sec:regime1}, \ref{sec:eval_blind}) \\
Conditional weight-mask removal & $Z_t = W + S + L_t$ & No & $T\ge 3$ & $W + S$ (\S\ref{sec:mask-removal}) \\
Per-view input mask & $(X{+}L_{X,t})M_{L,t}$ & --- & Unlinked & Out of scope (\S\ref{sec:scope}) \\
\bottomrule
\end{tabular}
\par\smallskip\raggedright\footnotesize
Static weight recovery uses $0$ queries. Activation calibration records
$1{,}024$ tokens ($75$ sequences) per epoch for continuous bilateral $\sysox{}$
and $9{,}029$ tokens ($640$ sequences) for \sysbc{}, using public SST-2 training
inputs. The standalone classifier head separately uses $134$ victim labels;
matched label budgets do not imply matched observation budgets.
$^\dagger$\sysbc{} estimates $12$ $W_{f_1}$, $12$ $W_o$, and $11$ $W_d$
matrices and functionally fits $36$ Q/K/V projections; the final $W_d$ is
outside this boundary route. Blind recovery assumes fixed-$X$ linked views
and the conditions of Theorem~\ref{th:blind}; conditional weight-mask removal
assumes Theorem~\ref{th:recovery-law} and recovers $W+S$.
\end{table}

Following the standard threat model of the evaluated defenses~\cite{beyond,boundary,bishield},
the adversary controls the host OS and accelerator bus, observing offloaded
weights and boundary activations (Table~\ref{tab:protocol_scope}):

\textbf{Regime~I: Checkpoint-assisted recovery ($\Wpre$ available, \S\ref{sec:regime2}).}
The victim model is fine-tuned from $\Wpre$ ($W=\Wpre+\Delta$). For static
weight defenses (\sysbs{} and the released integer-grid instantiation of
$\sysox{}$), the attacker uses only $W_{\mathrm{obf}}$ and $\Wpre$ (\emph{zero}
queries). For our continuous bilateral instantiation of $\sysox{}$ ($T\in\{1,4\}$)
and \sysbc{} ($T=1$), the attacker records boundary activations on known
calibration inputs and runs $\Wpre$ on the same inputs for a Layer-$0$
reference. When the classification head stays inside the enclave, the attacker
uses $134$ victim labels to train a replacement classification head with
the recovered encoder frozen (Appendix~\ref{app:solver-settings}).

\textbf{Regime~II: Prior-free replay recovery (no $\Wpre$, \S\ref{sec:regime1}).}
We consider our continuous, random-matching instantiation of $\sysox{}$.
The attacker has no public checkpoint and is assumed to obtain linked
activation views across $T\ge 3$ key-refresh epochs. Replaying the same
external inference batch yields a fixed unknown internal activation matrix
$X$ only with a fixed model and relevant execution context, deterministic
inference, consistent token/row correspondence, and no per-pass input mask.
The attacker neither knows nor directly sets $X$, and host control alone does
not imply the ability to trigger arbitrary key refreshes. Under these replay
conditions, the observations are $A_t=XM_t\in\mathbb{R}^{m\times n}$, or
noisy views $\widehat A_t=XM_t+E_t$.
For noiseless views satisfying Theorem~\ref{th:blind}'s assumptions,
conditional on no persistent pair, the algorithm almost surely recovers $X$
and the input keys $M_t$ up to a common permutation $\Pi_\star$ from these
views alone in exact arithmetic.
The per-pass input masking implemented in \path{layer_bench.py} lies outside
this fixed-$X$ setting; \S\ref{sec:eval_blind} separately evaluates the
released integer grid.
The separate weight-side result in \S\ref{sec:leakage} assumes already-aligned
views and recovers $W+S$ under Theorem~\ref{th:recovery-law}'s conditions.
It leaves the ambiguity between $W$ and $S$.

\section{Regime~I: Checkpoint-Assisted Recovery}
\label{sec:regime2}

\subsection{Why Checkpoint Fitting Works: Local Tangent Projection}
\label{sec:bishield-sdp}

Suppose a weight-side wrapper obscures $W = \Wpre + \Delta$ as $W_{\mathrm{obf}}$.
As shown by Wang et al.~\cite[App.~D]{bishield}, bilateral wrappers such as
\sysbs{} admit continuous families of keys that yield the exact same
$W_{\mathrm{obf}}$, making the true key $p_\star$ unidentifiable from
$W_{\mathrm{obf}}$ alone. However, an attacker with $\Wpre$ need not identify
$p_\star$; instead, they search over candidate parameters
$p=(\theta_L,\theta_R,L,S)$ and select the reconstruction
$\Psi(p) = M_L W_{\mathrm{obf}} M_R^{-1} - L - S$ closest to $\Wpre$ in
Frobenius norm.

Geometrically, on the correct discrete key branch and fixed sparse support
$\Omega$ ($|\Omega|=s$), the smooth local image of $\Psi$ through
$W=\Psi(p_\star)$ has tangent space
$\mathcal{T}_\star=\operatorname{im}D\Psi(p_\star)$. For sufficiently small
$\Delta$, the nearest point to $\Wpre=W-\Delta$ on this local image loses
the tangent component of $\Delta$ and retains its orthogonal component to
first order:

\begin{theorem}[Local tangent projection]
\label{th:unified-sdp}\label{th:bilateral-sdp}
Fix a discrete key choice and a sparse support $\Omega$ of size $s$. For
parameters $p=(\theta_L,\theta_R,L,S)$ with $\operatorname{rank}(L)=r$ and
$\supp(S)\subseteq\Omega$, consider the candidate reconstruction map
$\Psi(p)=M_L W_{\mathrm{obf}}M_R^{-1}-L-S$. Assume $\Psi$ is $C^2$ with
constant rank $K$ in a neighborhood of the true parameter $p_\star$
($\Psi(p_\star)=W$), and restrict $\Psi$ to its local embedded image through
$W$. Then its tangent space $\mathcal T_\star=\operatorname{im}D\Psi(p_\star)$
at $W$ has dimension at most
\begin{equation}\label{eq:keff_bound}
K\le \Keff+s,\quad
\Keff\le\dim(\Thetac)+r(d+n-r).
\end{equation}
For $\Wpre=W-\Delta$ with $\|\Delta\|_F$ sufficiently small within this local
branch, the nearest candidate $\widehat W^\dagger = \operatorname{argmin}_{\widehat W}
\|\widehat W - \Wpre\|_F^2$ satisfies
\begin{equation}\label{eq:first_order_proj}
\widehat W^\dagger-W=-P_{\mathcal T_\star}\Delta + O(\|\Delta\|_F^2),
\end{equation}
where $P_{\mathcal T_\star}$ is the orthogonal projector onto $\mathcal T_\star$.
\end{theorem}

Appendix~\ref{app:proofs} proves Theorem~\ref{th:unified-sdp} and specifies the
local chart and curvature bounds. The theorem characterizes the local,
first-order reconstruction error on the correct branch. It does not guarantee
identification of the discrete keys or sparse support, or convergence of a
nonconvex solver to this local solution; these remain algorithmic tasks
evaluated below. For a $d\times n$ layer, a rank-$r$ mask contributes at most
$r(d+n-r)$ tangent dimensions (and fewer when the key and mask are coupled,
as in \sysbs{} where $\Keff\le 2(d+n)-3$). For an isotropic random
perturbation, the ratio of expected lost energy to expected total energy is
$K/(dn)\le(\Keff+s)/(dn)$, with parameter-count bounds of $0.46\%$ for
\sysbs{} on BERT-Base ($0.52\%$ on $768\times768$ attention layers and
$0.33\%$ on $3072\times768$ FFN layers). These are local isotropic benchmarks,
not recovery-rate guarantees for every fine-tuning update.

\textbf{Empirical verification on real fine-tuning updates.}
Across $216$ \sysbs{} BERT-Base tensor instances (one SST-2 checkpoint and
two key configurations of the QNLI checkpoint, with $72$ tensors per
configuration), $\mathcal{T}_\star$ absorbs
only $0.68\%$--$0.75\%$ mean update energy
$\|P_{\mathcal T_\star}\Delta\|_F^2/\|\Delta\|_F^2$ ($1.50\%$ max, vs.\ $0.46\%$
isotropic), and $1.71\%$ on Layer-$0$ bilateral $\sysox{}$ FFN weights.
In these evaluated BERT-Base cases, more than $98\%$ of the update energy lies
orthogonal to the local tangent space. This projection audit describes local
geometry; \S\ref{sec:sop-varpro} and \S\ref{sec:eval} evaluate the numerical
solver's achieved reconstruction.

\subsection{Three Numerical Obstacles to Checkpoint Fitting}
\label{sec:traps}

Although the projection audit places over $98\%$ of update energy outside
the local tangent space in the evaluated BERT-Base cases, accurate numerical
fitting must address three obstacles:

\textbf{Obstacle 1: Condition-number amplification in \sysbs{}.}
By Eq.~\eqref{eq:bishield_rank2}, for independent uniform $u_\star\in S^{d-1},
v_\star\in S^{n-1}$ the rank-$2$ Householder term $L_{\mathrm{eff}}$ is small
relative to the diagonally scaled core $M_\star = D_l^\star W D_r^\star$,
\begin{equation}
\label{eq:householder_norm}
\frac{\bigl(\mathbb E\|L_{\mathrm{eff}}\|_F^2\bigr)^{1/2}}{\|M_\star\|_F}
=\sqrt{\tfrac4d+\tfrac4n-\tfrac8{dn}}\approx 8\%
\end{equation}
for a $768\times 3072$ FFN layer, which motivates initializing
$(\widehat D_l,\widehat D_r)$ from entrywise ratios
$(W_{\mathrm{obf}})_{ij}/(\Wpre)_{ij}$ at large checkpoint entries. Dividing
$W_{\mathrm{obf}}$ by $(\widehat D_l,\widehat D_r)$, as in \sysbs{}'s
\texttt{Joint I\&O} baseline~\cite[App.~E.2]{bishield}, permits worst-case
residual-norm amplification by $\kappa(D_l)\kappa(D_r)$, up to $10^4$
($10^8$ in squared error). This bound need not be attained on every run;
the evaluated baseline diverges (\S\ref{sec:eval}). Stage~II instead scales
the checkpoint forward.

\textbf{Obstacle 2: Ill-conditioned whitening in $\sysox{}$.}
After stripping $M_{L,t}$ to obtain $W_{\mathrm{in},t}=M_{L,t}W_{\mathrm{obf},t}=(W+S+L_t)M_{R,t}$,
aligning columns against $\Wpre = U_p \Sigma_p V_p^\top$ via exact inverse SVD
whitening ($U_p \Sigma_p^{-1}$) can amplify perturbations from the $1\%$
sparse mask $S$ and rank-$r$ mask $L_t$. Relative to the leading singular
direction, the weakest direction has an amplification factor
$\sigma_1(\Wpre)/\sigma_{768}(\Wpre)\approx800$, which can corrupt
two-atom block identification.

\textbf{Obstacle 3: Removing a full-norm low-rank mask in one epoch.}
The continuous $\sysox{}$ weight experiment uses a rank-$2$ mask with
$\|L_t\|_F=\|W\|_F$. For the idealized independent Gaussian single-column
benchmark in Proposition~\ref{prop:marginal-benchmark}, RMS error scales as
$1/\sqrt{T}$ and the specified noise level and target error require $317$
epochs. A view count for the structured mask would require a separate
analysis or measurement.
Lemma~\ref{lem:inpainting} describes an ideal single-epoch alternative:
after key alignment and sparse-mask removal, projecting out the true
$r$-dimensional column space of $L_1$ and completing that subspace from
$\Wpre$ eliminates $L_1$ exactly. With an estimated orthonormal basis
$\widehat Q$, the same estimator instead has error
$(I-\widehat Q\widehat Q^\top)L_1-\widehat Q\widehat Q^\top\Delta$.
The first term is residual mask error; the second is the update component
replaced by the checkpoint. The ideal lemma does not bound the accuracy of
the estimated subspace:

\begin{lemma}[Checkpoint completion after low-rank mask projection]
\label{lem:inpainting}
Suppose keys are aligned and the sparse mask is removed, leaving
$Z_1=W+L_1$ with $\operatorname{rank}(L_1)=r$. Let $Q_1\in\mathbb{R}^{d\times r}$
be an orthonormal basis for $\operatorname{col}(L_1)$ and
$P_1^\perp=I_d-Q_1Q_1^\top$. Then the completed estimator
$\widehat W_1=P_1^\perp Z_1+Q_1Q_1^\top\Wpre$ eliminates $L_1$ exactly and
satisfies $\widehat W_1-W=-Q_1Q_1^\top\Delta$. If $\operatorname{col}(L_1)$ is
Haar-uniform and independent of $\Delta\ne 0$, then
$\mathbb E\|\widehat W_1-W\|_F^2/\|\Delta\|_F^2=r/d$ ($0.26\%$ for $r=2, d=768$).
\end{lemma}
\begin{proof}
Since $P_1^\perp L_1=0$, substituting $Z_1=W+L_1$ and $\Wpre=W-\Delta$ gives
$\widehat W_1 - W = -Q_1Q_1^\top\Delta$. Taking expectations with
$\mathbb E[Q_1Q_1^\top]=(r/d)I_d$ yields $r/d$.
\end{proof}

\subsection{Weight-Side Recovery: The SOP-VarPro Algorithm}
\label{sec:sop-varpro}

To address Obstacles 1--3, our solver \emph{SOP-VarPro}
(\allowbreak structured-\allowbreak orbit peeling with variable projection)
uses the following per-view checkpoint residual for epoch $t$. In the
observation model, $S$ is a static sparse mask shared across epochs, whereas
$L_t$ and refreshed keys are epoch-dependent. The candidate key parameters
$(\theta_L,\theta_R)$ and masks $(L_t,S)$ enter as follows:
\begin{equation}
\label{eq:sop_obj}
\min_{\substack{\theta_L,\theta_R \\ \operatorname{rank}(L_t)\le r,\; \|S\|_0\le s}}
\bigl\| M_{L,t} W_{\mathrm{obf},t} M_{R,t}^{-1} - L_t - S - \Wpre \bigr\|_F^2.
\end{equation}
The three-stage procedure uses Eq.~\eqref{eq:sop_obj} for initialization,
mask estimation/peeling, and refinement; this description does not assert a
global optimum. Hyperparameters appear in Appendix~\ref{app:solver-settings}.

\textbf{Stage~I: Discrete initialization.}
We recover the discrete structure $\Pi$ and initial scales without amplifying
noise: Hungarian matching against $\Wpre$ for unilateral wrappers; for \sysbs{},
entrywise ratios $(W_{\mathrm{obf}})_{ij}/(\Wpre)_{ij}$ on large checkpoint
entries (Eq.~\eqref{eq:householder_norm}); and Tikhonov-regularized whitening to
identify two-atom blocks for block wrappers (testing all $25$ integer inverses
per pair on the released $\sysox{}$ grid).

\textbf{Stage~II: Mask peeling.}
Two moves address Obstacles~1 and~3. For \sysbs{}, we scale the
\emph{checkpoint} forward to $M_0=\widehat D_l\Wpre\widehat D_r$ to avoid
the possible inverse-scaling amplification. Its discrepancy
$M_0-W_{\mathrm{obf}}\approx-L_{\mathrm{eff}}$ supplies a rank-$2$ singular
subspace for estimating $(\widehat u,\widehat v)$
(Eq.~\eqref{eq:bishield_rank2}). The residual remains coupled to the
Householder keys; it is not an independently optimized free rank-$2$ mask.
For $\sysox{}$, we alternate rank-$r$ projection and sparse thresholding to
estimate $(\widehat L_t,\widehat S)$ and complete the projected subspace
from $\Wpre$ as motivated by Lemma~\ref{lem:inpainting}.

\textbf{Stage~III: Continuous refinement.}
For continuous parameters, refinement uses L-BFGS-B over scale-preconditioned
Householder coordinates for \sysbs{}, and two-\allowbreak parameter
Gauss--Newton per $2\times2$ block for continuous block keys. The released
integer grid uses the finite search in Stage~I; the continuous parameter
interval is not a replacement for that grid. Appendix~\ref{app:solver-settings}
specifies alternating diagonal updates for \sysbs{}.
In multi-layer fits, a tensor whose observable distance
$\|\widehat W-\Wpre\|_F/\allowbreak\|\Wpre\|_F$ exceeds a guard $g$
($\operatorname{median}+4\,\mathrm{MAD}$ or fixed $g$;
Appendix~\ref{app:solver-settings}) is reverted to $\Wpre$.

\subsection{Activation Alignment and Boundary Regression}
\label{sec:discussion-boundary}

The activation channel serves two roles in Regime~I: (A)~aligning mixed
activation streams $A_t = X M_{L,t}$ in bilateral $\sysox{}$ to strip $M_{L,t}$
before SOP-VarPro, and (B)~recovering weights directly across sub-layer
boundaries in \sysbc{}.

\textbf{Part~A: Local anchor propagation for deep activation alignment.}
When an attacker recovers activation column directions $\{\widehat u_i\}_{i=1}^n$
up to an unknown permutation, they can resolve the permutation by matching each
$\widehat u_i$ to its nearest neighbor in a public reference $X_{\mathrm{pub}}$
under the projective angle $\angle(u,v)=\arccos(|u^\top v|/(\|u\|\|v\|))\in[0,\pi/2]$:

\begin{lemma}[Angular margin for public-dictionary alignment]
\label{lem:align}
Let $\Phi_{\min} = \min_{i\ne j}\angle(X_{\mathrm{pub}}[:,i], X_{\mathrm{pub}}[:,j])$
be the minimum angular separation between distinct columns of the public
reference. Nearest-neighbor matching labels every recovered column $i$
correctly if its estimation error plus its fine-tuning drift from the public
reference is less than $\Phi_{\min}/2$, i.e.,
$\angle(\widehat u_i,x_i)+\angle(x_i,X_{\mathrm{pub}}[:,i])<\Phi_{\min}/2$.
\end{lemma}
\begin{proof}
By the triangle inequality, $\angle(\widehat u_i, X_{\mathrm{pub}}[:,i]) <
\Phi_{\min}/2$, whereas for any $j\ne i$, $\angle(\widehat u_i, X_{\mathrm{pub}}[:,j])
\ge \Phi_{\min} - \Phi_{\min}/2 = \Phi_{\min}/2$.
\end{proof}

Generating $X_{\mathrm{pub}}^{(\ell)}$ by running $\Wpre$ end-to-end from
Layer~$0$ to Layer~$\ell$ accumulates fine-tuning drift across depth: by
Layer~$11$ of BERT-Base, median drift reaches $0.94\text{ rad}$, violating
Lemma~\ref{lem:align}'s margin ($\Phi_{\min}/2=0.315\text{ rad}$). To reduce
this drift, \emph{local anchor propagation} uses the activation
$\widehat A_{\ell-1}$ already reconstructed by the attack at the previous
boundary as input to a \emph{single} public sub-layer:
$X_{\mathrm{anchor}}^{(\ell)}=f_\ell^{\mathrm{loc}}(\widehat A_{\ell-1})$.
This construction requires recovered boundaries rather than evaluation-only
ground-truth activations.
The multi-epoch $\sysox{}$ activation pipeline (\S\ref{sec:eval_bert}) pairs
these anchors with five steps: (\textbf{R1})~regularized SVD whitened pair
pruning; (\textbf{R2})~two-atom block matching; (\textbf{R3})~IRLS dictionary
refinement; (\textbf{R4})~cross-epoch subspace intersection repair; and
(\textbf{R5})~scale selection for the normalized block family
(\S\ref{sec:base}). R4 requires multiple epochs, and the scale-uniqueness
guarantee of Theorem~\ref{th:blockfamily} requires $T\ge2$ under its stated
conditions. The $T=1$ results do not inherit these cross-epoch guarantees.

\textbf{Part~B: Sub-layer boundary regression for \sysbc{}.}
The static-weight result uses modeled host observations. The runtime
simulation starts with aligned boundary quantities
(Table~\ref{tab:observation-provenance}). After cancellation of the
$512\times$ butterfly mask, host-visible values can still carry a permutation
or scaling. Establishing end-to-end feasibility requires traces linking
permitted raw observations to alignment, regression, and evaluation, with
the private scoring inputs isolated. The aligned BERT-Base sub-layer relations
($N_{\mathrm{layer}}=12$, $d=768$, $n_{\mathrm{ffn}}=3072$) are:
$AO=\operatorname{MHA}(UW_q{+}b_q,UW_k{+}b_k,UW_v{+}b_v)$,
$R=\operatorname{LN}_1(U{+}AO\,W_o{+}b_o)$,
$G=\operatorname{GELU}(RW_{f_1}{+}b_{f_1})$, and
$U'=\operatorname{LN}_2(R{+}GW_d{+}b_d)$.
Using boundary alignment via $X_{\mathrm{anchor}}^{(\ell)}$, the attack
estimates $35$ weight matrices by boundary regression ($12$ $W_{f_1}$,
$12$ $W_o$, and $11$ $W_d$) and fits $36$ Q/K/V projections by
attention-output regression. Layer~$11$'s $W_d$ feeds the enclave pooler
directly and is not covered by the same observable boundary path. These
$71$ components are not all uniquely identified original parameter matrices.
The three fitting steps are detailed in Appendix~\ref{app:solver-settings}:
\begin{enumerate}[leftmargin=*,labelsep=0.45em,topsep=2pt,itemsep=1pt,parsep=0pt]
\item \emph{FFN input ($W_{f_1}$):} We estimate each GELU column's positive
scale using minimum-based calibration. A finite calibration batch need not
attain GELU's global minimum; the procedure uses the public-minimum target
and screening guards in Appendix~\ref{app:solver-settings}. GELU is
not globally one-to-one on its negative-output range, so Newton--Raphson
alone does not select the true inverse branch. We retain well-conditioned
entries whose inferred preactivations are close to the public preactivations,
using checkpoint-assisted branch selection, then solve a $\Wpre$-anchored
regression for $(W_{f_1},b_{f_1})$.
\item \emph{Residual-block weights ($W_o,W_d$) and LayerNorm:} We use a
variance-matching estimate within checkpoint-anchored alternating fitting
of $W_o,W_d$, biases, and LayerNorm affines. For the pre-affine normalized
vector $z_i=(y_i-\mu_i\mathbf1)/\sqrt{v_i+\epsilon}$, with
$v_i=\|y_i-\mu_i\mathbf1\|_2^2/d$, its squared norm is
$\|z_i\|_2^2=dv_i/(v_i+\epsilon)$. The norm is exactly $\sqrt d$ only
in the idealization that omits the learned affine and stabilization
$\epsilon$; the learned-affine output has no fixed norm.
Post-LayerNorm observations alone generally do not identify every
pre-normalization weight coordinate. In this boundary model, a compatible
change $W\mapsto W+a\mathbf1^\top$ adds a common feature offset to each
token's pre-LayerNorm vector, which LayerNorm removes. Checkpoint anchoring
constrains the fit and selects a reconstruction representative. Additional
static constraints or other boundaries may provide further information.
\item \emph{Attention ($W_q,W_k,W_v$):} We fit the Q/K/V projections by
minimizing token-level MSE between $\operatorname{MHA}(\cdot)$ and aligned
$AO$, initialized at $\Wpre$. Raw Q/K/V parameters are not uniquely
identified: for invertible $M$, the headwise transformation
$Q\mapsto QM$, $K\mapsto KM^{-\top}$ leaves $QK^\top$ unchanged (at the
parameter level, the corresponding biases must also be transformed).
We therefore report functionally fitted attention modules. Held-out
attention-output MSE falls from $\valQkvPublicMSE$ to
$\valQkvRecoveredMSE$, a $\valQkvFactor\times$ reduction; finite-sample
fit does not prove exact functional equivalence on every input.
\end{enumerate}

\section{Regime~II: Prior-Free Recovery from Multi-Epoch Replay}
\label{sec:regime1}

Without a public checkpoint $\Wpre$, our prior-free route targets the
continuous random-matching instantiation of $\sysox{}$. Under the fixed-$X$
linked-replay model of \S\ref{sec:protocol} and standing assumptions below,
Theorem~\ref{th:blind} gives almost-sure recovery of the unknown
$X=[x_1,\dots,x_n]$ and input keys $M_t$ up to a common permutation from
noiseless $A_t=XM_t\in\mathbb{R}^{m\times n}$, conditional on $T\ge3$,
no persistent pair, and exact arithmetic. Its arithmetic complexity is
$O(n^4m+n^3Tm)$; this is not a claim of practical full-width prior-free
performance. Pure blind experiments reach $n=128$, whereas the $n=768$
activation results use checkpoint-guided R1--R5/local anchors
(\S\ref{sec:eval_blind}, \S\ref{sec:discussion-boundary}).

\textbf{Replay premise.}
Consider a deterministic service that internally reprocesses the same batch
across at least three operator-scheduled key epochs. The analysis assumes the
host obtains a mixed view in each required epoch and can associate the same
token rows across views. The host need not control refresh. Fresh per-pass
input masking can change the matrix that enters the wrapper, removing the
shared-$X$ premise of this analysis.

\textbf{Key families.}
The release uses a fixed integer grid. A random-matching integer control
changes pairings while retaining discrete parameters. Our continuous
random-matching variant changes pairings and removes the finite grid and
its positive-probability zero coefficients. The integer control recovers all
directions in $393/394$ non-persistent trials, with $0/394$ full recoveries
(\S\ref{sec:eval_blind}). The full guarantee applies to the continuous design
under Theorem~\ref{th:blind}, with the two integer cases evaluated separately.

\noindent\textbf{Geometric intuition (Figure~\ref{fig:pipeline}).}
Two planes involving the same atom and different partners share that atom's
direction. The figure shows immediate separation, later separation, and
persistent pairing. The true atoms and their partners are latent.
The paired observations and normalized block family distinguish this setting
from ordinary sparse dictionary learning (Appendix~\ref{app:compare}).
The analysis separates direction identification from scale identifiability.
\begin{enumerate}[leftmargin=*,labelsep=0.45em,topsep=2pt,itemsep=1pt,parsep=0pt]
\item \emph{Recovering column directions by intersecting 2D planes:}
In epoch $t$, $M_t$ pairs the $n$ columns (atoms) of $X$ into $n/2$ disjoint
blocks via a matching $\sigma_t$ and mixes each pair $(x_i,x_{\sigma_t(i)})$ by
an invertible $2\times 2$ block $B(\alpha_t,\beta_t)$, spanning the exact 2D
plane $U_{i,t} = \operatorname{span}(x_i,x_{\sigma_t(i)})$. Whenever atom $i$
pairs with distinct partners $j\ne k$ across two epochs and $x_i,x_j,x_k$ are
linearly independent, intersecting the two planes isolates
$\operatorname{span}(x_i) = U_{i,1}\cap U_{i,2}$.
\item \emph{Scale calibration in the normalized two-parameter block family:}
The family $B(\alpha,\beta)=
\bigl(\begin{smallmatrix}1&\alpha\\\beta&1+\alpha\beta\end{smallmatrix}\bigr)$
has both $B_{11}=1$ and $\det B=1$. For a correctly identified and ordered
block with unit atom directions $u_i,u_j$, projecting observed columns gives
$K=[u_i,u_j]^+A_t^{\mathrm{blk}}=
\operatorname{diag}(r_i,r_j)B(\alpha_t,\beta_t)$, hence
$r_i=K_{11}$ and $r_j=\det K/K_{11}$. Cross-epoch consistency selects among
ordering/sign candidates under Theorem~\ref{th:blockfamily}'s conditions.
Determinant one alone for an arbitrary $2\times2$ matrix does not provide
this scale-identification mechanism.
\end{enumerate}

\noindent\textbf{Standing assumptions.}
To formalize this geometry, we state four conditions on $X$ and the block keys:
\begin{itemize}[leftmargin=*,labelsep=0.45em,topsep=2pt,itemsep=1pt,parsep=0pt]
\item \textbf{A1* ($8$-sparse column independence):}
Every subset of at most $8$ columns of $X$ is linearly independent
($\ker X\cap\{z:\|z\|_0\le8\}=\{0\}$). Notably, A1* permits rank-deficient
activations ($\operatorname{rank}X < n$) while ensuring that any linear
combination of $\le 4$ atoms has unique coordinates (mere pairwise independence
A1w is insufficient; see Lemma~\ref{lem:sparse} in Appendix~\ref{app:proofs}).
\item \textbf{A2 (Nonzero bounded block parameters):}
Each block has $\alpha,\beta\in[-0.8,0.8]\setminus\{0\}$, so
$1+\alpha\beta\in[0.36,1.64]$.
\item \textbf{A3 (Partner diversity):}
Every atom $i$ pairs with at least two distinct partners across the $T$ epochs,
so $\bigcap_{t=1}^T U_{i,t}=\operatorname{span}(x_i)$ under A1*. A pair of atoms
is called \emph{persistent} if it remains paired in all $T$ epochs; under
independent uniform matchings, a union bound shows that a persistent pair exists
with probability at most $\frac{n}{2(n-1)^{T-1}}$, which is $O(1/n)$ for $T=3$
and $O(1/n^2)$ for $T=4$ (Lemma~\ref{th:persistent} in Appendix~\ref{app:proofs}).
\item \textbf{A4 (Jointly continuous block randomness):}
Conditioned on the epoch matchings, the vector of all block parameters
$\{(\alpha_{t,b},\beta_{t,b})\}_{b=1}^{n/2}$ in each epoch $t$ has a joint
Lebesgue density, and these parameter vectors are independent across epochs.
\end{itemize}

\subsection{Identifiability and Unimodular Scale Pinning}
\label{sec:base}

Because the pairing permutation $\Pi_{\mathrm{out},t}$ in
Eq.~\eqref{eq:block_law} relabels columns arbitrarily, a common permutation
$\Pi_\star$ of $X$ can be absorbed into the keys.
Theorem~\ref{th:base} is a conditional identifiability statement with known
block groupings and atom-parallel alternatives. Within that setting, the
normalized family $B_{11}=1$, $\det B=1$ and cross-epoch consistency remove
scale, sign, and within-block ordering ambiguity almost surely for $T\ge2$
under A1*, A2, and A4. The complete blind guarantee, which also recovers
directions and supports, is Theorem~\ref{th:blind}.

\begin{theorem}[Permutation gauge and known-support identifiability]
\label{th:perm}
\label{th:base}
For any permutation matrix $\Pi_\star$, the pair $(X\Pi_\star^\top, \Pi_\star M_t)$
produces identical observations $A_t = XM_t$ with valid keys
$\Pi_\star M_t \in \mathcal{M}$. Conversely, under A1*, A2, A4, known block
groupings, and $T \ge 2$, almost surely over the block parameters, any
alternative factorization $(\widehat X, \widehat M_t)$ with
$\widehat M_t \in \mathcal{M}$ and atom-parallel columns
$\widehat X = X\Pi_\star^\top C$ (for diagonal invertible $C$) satisfies
$C = I_n$, so $\widehat X = X\Pi_\star^\top$ and $\widehat M_t = \Pi_\star M_t$.
\end{theorem}

Why does $C=I_n$ hold? In a single epoch, an attacker who knows the two unit
directions $\{u_i,u_j\}$ of a block still faces four possible row/column swaps
$P,Q\in\{I,J\}$ (where $J = \bigl(\begin{smallmatrix}0&1\\1&0\end{smallmatrix}\bigr)$)
and two extraction orders, yielding at most seven candidate scale ratios per
atom. However, every non-identity scale candidate is a nonconstant rational
function of that epoch's random parameters $(\alpha_t,\beta_t)$, which cannot
remain constant across two independent epochs except on a measure-zero event.
The $(I,J)$ branch is excluded
because its transformed parameter $\alpha'=1/\alpha$ lies outside the
admissible interval, as shown in Appendix~\ref{app:proofs}:

\begin{theorem}[Unimodular blocks pin exact scales across epochs]
\label{th:blockfamily}
Let $\mathcal B=\{B(\alpha,\beta):\alpha,\beta\in[-0.8,0.8]\}$. Requiring a
rescaled and swapped block $Q\operatorname{diag}(\sigma_1,\sigma_2)B(\alpha,\beta)P$
to remain in $\mathcal{B}$ over $P,Q\in\{I,J\}$ restricts the scale multipliers
$(\sigma_1,\sigma_2)$ (with $\varrho = 1+\alpha\beta$) to at most four branches:
$(I,I)\mapsto(1,1)$; $(I,J)\mapsto(1/\alpha,-\alpha)$ (immediately excluded
since $|1/\alpha|\ge 1.25>0.8$); $(J,I)\mapsto(-\beta,1/\beta)$; and
$(J,J)\mapsto(\varrho,\varrho^{-1})$. Across both atom orders, a single epoch
admits at most seven scale candidates per atom. Under A2 and A4, intersecting
the candidate sets across $T\ge 2$ epochs leaves only $\{1\}$ almost surely,
pinning exact scales, signs, and intra-block orderings simultaneously.
\end{theorem}

\subsection{Constructive Polynomial-Time Blind Recovery}
\label{sec:blind}

\begin{figure*}[t]
\centering
\includegraphics{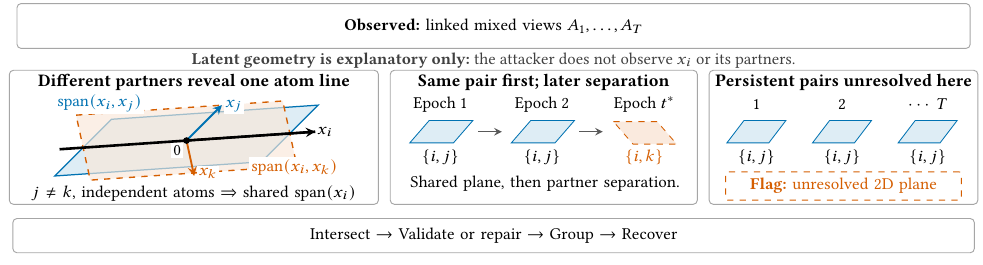}
\caption{Linked mixed views are the observations. The planes illustrate
latent geometry. Persistent pairs are unresolved by this algorithm.
Theorem~\ref{th:blind} requires continuous random matching, $T\ge3$,
no persistent pair, noiseless views and exact arithmetic under its stated
assumptions. The conditional scale result (Theorem~\ref{th:blockfamily})
uses $T\ge2$ under its own conditions.}
\Description{Three panels illustrate distinct partners, a later change
of partner, and a persistent pair. The observed inputs are linked mixed
activation views. The latent planes explain the geometric result.}
\label{fig:pipeline}
\end{figure*}

The lower half of Figure~\ref{fig:pipeline} turns this geometry into an
observed-data procedure. Because $\Pi_{\mathrm{in},t}$ scrambles column order,
the attacker does not know which columns of $A_t$ share a $2\times 2$ block.
The algorithm therefore forms all $\binom{n}{2}$ candidate pair-planes
$U_{t,\{a,b\}} := \operatorname{span}\{A_t[:,a], A_t[:,b]\}$ in each epoch $t$.
Only $n/2$ are true \emph{within-block} planes spanning two atoms of $X$;
the other $\binom{n}{2}-n/2$ are \emph{cross-block} planes mixing up to four
atoms. Later epochs validate candidate lines and split shared planes when
partners separate.

A key geometric question is whether intersecting cross-block planes across
epochs can produce false 1D lines. Under A1*, A2, A4 and $T\ge3$ without
persistent pairs, Theorem~\ref{th:exclusion} shows that directions certified
by 1D intersections across all epochs are almost surely true atom lines.
A persistent-pair flag is an algorithmic status outside this guarantee;
it is not a proof of information-theoretic impossibility.

\begin{theorem}[Exclusion of wrong and mixed column pairs]
\label{th:exclusion}
Under A1*, A2, A4, and $T \ge 2$, almost surely over the block parameters:
\begin{enumerate}[leftmargin=*,labelsep=0.45em,topsep=2pt,itemsep=1pt,parsep=0pt]
\item[(i)] Any candidate sequence of planes containing at least two cross-block
epochs has trivial intersection $\{0\}$.
\item[(ii)] Any sequence of within-block planes has intersection $\{0\}$, a true
atom line $\operatorname{span}(x_i)$, or a shared 2D block plane
$\operatorname{span}(x_i,x_j)$.
\item[(iii)] A \emph{mixed} sequence (one cross-block epoch and within-block
planes in all other epochs) has a nonzero intersection iff the within-block
epochs share a pair $\{i,j\}$ that also remains paired in the cross-block epoch
and the cross-block pair picks one column from that block, producing a spurious
mixed line $\operatorname{span}(x_i+\beta x_j)$ or $\operatorname{span}(\alpha x_i +
(1+\alpha\beta)x_j)$. Any epoch in which $\{i,j\}$ separates eliminates this
mixed line.
\item[(iv)] Consequently, across $T \ge 3$ epochs with no persistent pairs,
every direction certified by a 1D intersection across all $T$ epochs is almost
surely a true atom line $\operatorname{span}(x_i)$.
\end{enumerate}
\end{theorem}

Theorem~\ref{th:exclusion} directly motivates our four-step blind algorithm
(Figure~\ref{fig:pipeline}, full pseudocode in Appendix~\ref{app:blind}), which
intersects candidate planes in epochs~$1$ and~$2$, filters mixed lines and
splits shared 2D planes in epochs $t\ge 3$, and applies
Theorem~\ref{th:blockfamily} to pin exact scales:

\begin{theorem}[Constructive polynomial-time blind recovery]
\label{th:blind}
\label{cor:randmatch}
Under A1*, A2, A4, and $T \ge 3$, conditioned on the matchings $\{\sigma_t\}$
having no persistent pair (which holds with probability at least
$1 - \frac{n}{2(n-1)^{T-1}}$ under independent uniform perfect matchings
across epochs), the four-step
algorithm of Figure~\ref{fig:pipeline} and Appendix~\ref{app:blind} in exact
arithmetic takes only $\{A_t\}_{t=1}^T$ and almost surely outputs
$\widehat X = X\Pi_\star^\top$ and $\widehat M_t = \Pi_\star M_t$ in
$O(n^4 m + n^3 T m)$ operations.
\end{theorem}

Appendix~\ref{app:proofs} proves the persistence bound and the
exact-arithmetic operation count.

\subsection{Stability Under Noise and Quantization}
\label{sec:stability}
\label{sec:security}

When observations are perturbed by noise or low-precision quantization,
$\widehat A_t = A_t + E_t$, planes that share a true atom $x_i$ no longer
intersect exactly. Instead of exact intersection, we estimate the common
direction by finding the unit vector closest to all planes in the family---computed
as the minimum eigenvector of the summed orthogonal-complement projectors
$H_i=\sum_t(I-P_{U_{i,t}})$:

\begin{theorem}[Davis--Kahan stability of approximate common directions]
\label{th:stability}
For clean block planes $U_{i,t}$ whose exact intersection is the 1D line
$\operatorname{span}(x_i)$, let $H_i=\sum_t(I-P_{U_{i,t}})$ and let
$\widehat H_i$ be formed from the noisy planes. Write $\gamma_i=\lambda_2(H_i)>0$
for the spectral gap of $H_i$ and $\eta_i=\|\widehat H_i-H_i\|_2$ for the
projector-sum perturbation. If $\eta_i<\gamma_i/2$, the unit minimum eigenvector
$\widehat u_i$ of $\widehat H_i$ satisfies
$\sin\angle(\widehat u_i,x_i)\le 2\eta_i/\gamma_i$.
For a finite collection of candidate families, suppose their projector-sum
perturbations are uniformly bounded by
$\eta<\tfrac12\min(\delta_\ast,\gamma_{\mathrm{sep}})$, where
$\delta_\ast,\gamma_{\mathrm{sep}}>0$ are the separation gaps defined in
Appendix~\ref{app:proofs}. Then eigenvalue thresholds on the perturbed
projector sums distinguish one-dimensional intersections from trivial
intersections and shared planes.
\end{theorem}

Theorem~\ref{th:stability} bounds errors for qualifying directions.
The spectral thresholds separate intersection dimensions given the
uniform perturbation and gap bounds in Appendix~\ref{app:proofs}.
Identifying one-dimensional intersections as atom lines also requires
the hypotheses of Theorem~\ref{th:exclusion}. Grouping, ordering, and scale
selection are separate steps. Corollary~\ref{cor:pipeline} gives conditional consolidation and
grouping thresholds assuming candidate coverage, atom separation, and a
nonincident-plane margin. The existence of such thresholds does not establish
that an attacker can infer the clean margins from observations alone.
\S\ref{sec:eval_blind} therefore distinguishes budget-informed/preset
thresholds from observation-only thresholds. Ground-truth checks of the
Davis--Kahan bound and corollary conditions are evaluation diagnostics, not
full-recovery certificates.

\subsection{Token Gram Leakage and Conditional Weight-Mask Removal}
\label{sec:leakage}
\label{sec:mask-removal}

\textbf{Permutation-invariant token-Gram leakage.}
Conditional on successful exact key recovery,
$\widehat M_t=\Pi_\star M_t$ strips the calibrated input wrapper:
$A_t\widehat M_t^{-1}=X\Pi_\star^\top$. Without a public reference to
resolve $\Pi_\star$, the permutation still cancels in
$\widehat X\widehat X^\top=X\Pi_\star^\top\Pi_\star X^\top=XX^\top$,
exposing the exact token-to-token Gram matrix under these conditions.
For a future unseen batch $X_{\mathrm{new}}$ processed under an already
calibrated key $M_t$, the attacker can compute
$\widehat X_{\mathrm{new}}=A_t^{\mathrm{new}}\widehat M_t^{-1}
=X_{\mathrm{new}}\Pi_\star^\top$ and its exact Gram matrix from a single
forward pass without replaying the new batch. This claim does not cover a
newly refreshed, uncalibrated key.
These Gram entries expose relationships among token representations.
Candidate-input identification and exact text recovery require separate
evidence beyond the relationship metrics evaluated here.

\textbf{Conditional removal of low-rank weight masks.}
While Theorem~\ref{th:blind} recovers input keys $M_{L,t}$ from linked
activation views $A_t = X M_{L,t}$, the output activation stream
$A_{\mathrm{out},t} = X(W+S+L_t)M_{R,t}$ has an epoch-dependent left factor
because $L_t$ changes each epoch. The fixed-left-factor premise of
Theorem~\ref{th:blind} therefore does not hold for this output stream, so
input-key recovery alone does not establish recovery of all right-side keys.
In input-only wrappers ($M_{R,t}=I$, where
$\widehat M_{L,t}W_{\mathrm{obf},t}=\Pi_\star(W_S+L_t)$ directly) or whenever
bilateral keys have been aligned to a common coordinate system across $T\ge 3$
epochs so the attacker observes key-aligned weight views $Z_t = W_S + L_t$
(where $W_S \triangleq W + S$ and $\operatorname{rank}(L_t)=r$), subtracting two
views cancels $W_S$ and intersecting two pairwise difference spaces isolates
each epoch's low-rank mask subspace. Under the following rank/direct-sum
conditions the recovered object is $W+S$. These aligned weight views alone
do not resolve the additive ambiguity between $W$ and $S$; other nonlinear
boundaries may add constraints (Proposition~\ref{prop:additive}):

\begin{theorem}[Exact low-rank mask removal given aligned keys]
\label{th:recovery-law}
Let $Z_t=W_S+U_{r,t}V_{r,t}^\top\in\mathbb R^{d\times n}$ be key-aligned weight
views with rank-$r$ column spaces $\mathcal V_t=\operatorname{col}(U_{r,t})$.
Assume $T\ge3$, $d\ge3r$, $n\ge2r$, every pair of row factors has rank $2r$,
and every triple of column spaces forms a direct sum. Then for any distinct
epochs $t,s,u$, we have $\mathcal V_t=\operatorname{col}(Z_t-Z_s)\cap\operatorname{col}(Z_t-Z_u)$.
Let $Q_t$ be an orthonormal basis of $\mathcal V_t$, $P_t^\perp=I_d-Q_tQ_t^\top$,
and $\mathcal P_T=\sum_{t=1}^T P_t^\perp$. Writing
$c=\max_{t\ne s}\|Q_t^\top Q_s\|_2<1$, the operator $\mathcal P_T$ satisfies
$\lambda_{\min}(\mathcal P_T)=T-\lambda_{\max}(\sum_{t=1}^TQ_tQ_t^\top)\ge(T-1)(1-c)>0$,
and $W_S=\mathcal P_T^{-1}\sum_{t=1}^T P_t^\perp Z_t$ recovers $W_S=W+S$
exactly without a checkpoint (up to the inherent layer-local additive ambiguity
between $W$ and $S$; Proposition~\ref{prop:additive} in Appendix~\ref{app:proofs}).
\end{theorem}

\section{Experimental Evaluation}
\label{sec:eval}

We evaluate our attacks across four research questions:
\textbf{RQ1 (Layer-level controls):} How do the proposed methods compare with
prior baselines in controlled tests across the $13$ wrapper configurations?
\textbf{RQ2 (Weight and functional recovery):} How closely do BERT-Base and
Qwen2.5-0.5B surrogates match the respective victim models? We evaluate
classification on SST-2 and QNLI and generation on GSM8K. The
Qwen2.5-1.5B subset tests weight fidelity.
\textbf{RQ3 (Deep activation alignment and unseen queries):} Does local anchor
propagation reduce deep-layer drift, and do calibrated keys leak token
similarities on unseen test inputs using those keys?
\textbf{RQ4 (Prior-free blind replay):} How does our blind replay algorithm
scale with layer width, noise, quantization, and discrete key grids?

\noindent\textbf{Models and metrics.}
For encoder tasks, we target fine-tuned BERT-Base models ($12$ layers, $72$
linear tensors) on SST\mbox{-}2 (\path{textattack/bert-base-uncased-SST-2},
$92.43\%$ validation accuracy~\cite{sst2}; relative update norm
$\|\Delta\|_F/\|W\|_F\in[1.46\%,2.48\%]$) and QNLI
(\path{textattack/bert-base-uncased-QNLI}, $\valQnliVictimAcc\%$ accuracy), using
\path{bert-base-uncased} as $\Wpre$. For decoder tasks, we target GSM8K-tuned
Qwen2.5-0.5B ($24$ layers, $168$ linear tensors;
\path{LahiruWije/Qwen2.5-0.5B-Instruct-GPRO-GSM8K} fine-tuned from
\path{Qwen/Qwen2.5-0.5B-Instruct}) and Qwen2.5-1.5B ($5$-layer subset, $35$
tensors up to $8960\times 1536$;
\path{YWZBrandon/openai-gsm8k_Qwen-Qwen2.5-1.5B_full_sft_2e-6} fine-tuned from
\path{Qwen/Qwen2.5-1.5B}). We report three weight
metrics: relative error $\mathrm{relW}=\|\widehat W-W\|_F/\|W\|_F$, checkpoint
gain $\mathrm{Gain}=\|\Wpre-W\|_F/\|\widehat W-W\|_F$, and \emph{update-energy
recovery} $1-\|\widehat W-W\|_F^2/\|\Delta\|_F^2$ ($100\%$ for exact recovery,
$0\%$ at $\widehat W=\Wpre$, negative when error exceeds $\|\Delta\|_F$).
Activation and key metrics appear in Appendix~\ref{app:notation}.

\subsection{RQ1 and RQ2: Layer and Full-Model Recovery}
\label{sec:eval_end2end}

\textbf{RQ1: Layer recovery across 13 wrapper configurations.}
\begin{table}[t]
\centering
\caption{Layer-level component comparison (mean $\mathrm{relW}$, lower is
better). Inputs and targets vary by row. Table~\ref{tab:lcaw_taxonomy}
gives the full results.}
\label{tab:core_comparison}
\setlength{\tabcolsep}{3pt}
\begin{tabular}{@{}lrrrr@{}}
\toprule
Scheme & PP & SL & LS/JIO & Proposed \\
\midrule
\sysbs{} & 18.96 & 17.98 & 1.257 & .00211 \\
$\sysox{}$ ($T=1$) & .3834 & 1.074 & .6691 & .00288 \\
$\sysox{}$ ($T=4$) & .2401 & 1.074 & .6691 & .00268 \\
\sysbc{} & 59.49 & 8.768 & .6344 & .00054 \\
\bottomrule
\end{tabular}
\par\smallskip\raggedright\footnotesize
SOP-VarPro targets $W_{f_1}^{\top}$ using static \sysbs{} obfuscated weights
or continuous $\sysox{}$ views with the left-side key pre-removed. The
\sysbc{} result uses conditional boundary regression on $W_o$ with
aligned inputs and one calibration pass.
\end{table}

Table~\ref{tab:core_comparison} compares projected peeling (PP),
rank-$1$ SpectralLeak adaptation (SL), and scheme-adapted least squares
(LS/JIO)~\cite{boundary,beyond,bishield}. For \sysbs{}, LS/JIO denotes
Joint I\&O with five reported iterations and unverified convergence.
The setups lack matched records for checkpoint revisions, initialization,
available observations, and compute budgets.
The five-seed \sysbs{} stage means are $0.6792$,
$0.1242$, and $0.00211$ for Stages~I--III. The stage comparison does not
isolate individual components. Raw bilateral $\sysox{}$ results are in
Table~\ref{tab:bishield_family}.

\begin{figure*}[t]
\centering
\includegraphics{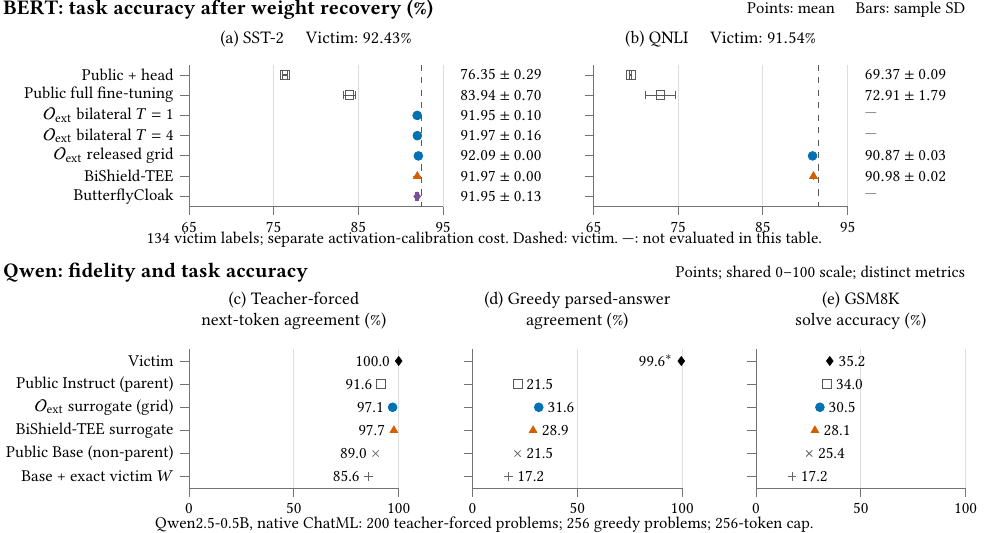}
\caption{Surrogate task performance and victim fidelity.
(a--b)~BERT validation accuracy: means and training-seed sample SD, with
victim accuracy marked by dashed lines. (c--e)~Qwen2.5-0.5B teacher-forced
next-token agreement, greedy parsed-answer agreement with the victim, and
GSM8K solve accuracy, respectively. Sample counts, budgets, and protocols
are specified in Tables~\ref{tab:surrogate_comp} and~\ref{tab:qwen_eval}b.
Qwen panels share a $0$--$100\%$ scale. The marked $99.6\%$ in (d)
is victim parseable-answer coverage ($255/256$).
Appendix~\ref{app:qwen} gives intervals for greedy statistics and the limits
of the teacher-forced aggregates.}
\Description{Five aligned dot plots. The two BERT panels show public head-only,
public full fine-tuning, and all evaluated surrogates, with training-seed sample
standard deviations and victim reference lines. Three separate Qwen panels
show teacher-forced next-token agreement, greedy parsed-answer agreement, and
GSM8K solve accuracy for the same six models. The Oext and BiShield surrogates
have 97.1 and 97.7 percent token agreement and improve answer agreement over
the public parent, while their solve accuracies of 30.5 and 28.1 percent remain
below the parent's 34.0 percent. The marked victim value of 99.6 percent
in panel (d) is parseable-answer coverage. Qwen points have no interval bars.}
\label{fig:results}
\end{figure*}

\textbf{RQ2 (Part 1): Full BERT-Base extraction on SST-2 and QNLI.}
We evaluate full-model recovery under two protocols: \emph{transplantation}
replaces offloaded linear layers inside the victim model to test compatibility
with enclave-resident parameters, while \emph{standalone surrogate construction}
installs recovered weights into $\Wpre$ and trains a replacement classification
head on $134$ victim-labeled examples with the encoder frozen. The head-only
baseline trains both pooler and classifier (Appendix~\ref{app:solver-settings}).
This label budget
is separate from activation calibration: continuous bilateral $\sysox{}$
records $1{,}024$ tokens ($75$ sequences) per epoch, and \sysbc{} records
$9{,}029$ tokens ($640$ sequences). Static weight recovery for \sysbs{} and
released integer-grid $\sysox{}$ uses zero inference queries. Thus equal
label budgets do not imply equal total attack resources. Across all $12$
BERT layers on SST-2 (Tables~\ref{tab:surrogate_comp} and
\ref{tab:bishield_family}):
\begin{itemize}[leftmargin=*,labelsep=0.45em,topsep=2pt,itemsep=1pt,parsep=0pt]
\item \emph{Zero-query 72-tensor evaluation of \sysbs{} (static weights):}
SOP-VarPro reduces weight error relative to the public checkpoint on
$72/72$ tensors, reaching mean $\mathrm{relW}=\bsRelW{}$ and a $\bsRecovery{}\%$ mean update-energy recovery score, with $92.43\%$ transplanted accuracy.
Obfuscation, numerical controls, and fitting take $\bsTime{}\,\mathrm{s}$ ($3.54\,\mathrm{s}$/tensor) with eight CPU workers.
Table~\ref{tab:surrogate_comp} reports the common fixed-head evaluation.

The logged time excludes model loading, saving, and functional evaluation.
The per-tensor time amortizes the total over $72$ tensors.
\item \emph{Continuous bilateral $\sysox{}$:} Using raw activation views and
local anchor propagation from Layer~$0$, our pipeline recovers all $72$ tensors
with mean $\mathrm{relW}=0.00394$ at $T=1$ ($95.41\%$ update recovery) and
$0.00283$ at $T=4$ ($97.69\%$ update recovery; $100\%/99.996\%$ input/output
block support accuracy, and $92.43\%$ transplanted accuracy).
\item \emph{Released integer-grid $\sysox{}$:} On the $25$-point integer grid,
deflating the rank-$1$ mask and searching the $25$ block inverses per column
pair recovers all $72$ tensors from a single static weight view
(Table~\ref{tab:qwen_eval}a, Appendix~\ref{app:qwen}), reducing mean $\mathrm{relW}$ from $0.01877$ to
$0.00336$ on SST-2 ($96.56\%$ mean update recovery; $68/72$ exact block keys)
and from $0.02403$ to $0.00434$ on QNLI ($96.33\%$ mean recovery; $67/72$ exact
keys).
\item \emph{\sysbc{} static analysis and boundary regression:} On static
$W_{\mathrm{obf}}$, exploiting the (near-)orthonormal rows of $M_{\mathrm{bfly}}$
via orthogonal-residual matching
recovers $100\%$ of row correspondences $\Pi_{\mathrm{row}}$ and diagonal scales
$D$ (median relative error $7.5\times 10^{-4}$); static peeling is not pursued.
Given conditionally aligned boundary inputs, the simulation yields $35$
weight-regression
estimates ($12$ $W_{f_1}$, $12$ $W_o$, and $11$ $W_d$) and $36$
functionally fitted Q/K/V projections. The final $W_d$ is not covered by this
boundary route. Checkpoint-assisted GELU inversion and variance-matched Wiener
ALS estimate $W_{f_1}$ with mean $\mathrm{relW}=0.00077$ ($99.74\%$ update
recovery across all $12$ layers), $W_o$ with $0.00088$ ($99.45\%$ across all
$12$ layers), and $W_d$ with $0.00268$ ($95.67\%$ across Layers~0--10, with
$92.32\%$ transplanted accuracy). Functional QKV fitting reduces held-out
attention-output MSE by $\valQkvFactor\times$ (from $\valQkvPublicMSE$ to
$\valQkvRecoveredMSE$); this measures functional fit on the evaluated inputs,
not unique recovery of the original Q/K/V parameters.
\end{itemize}

\noindent\textbf{Robustness across wrapper keys.}
Repeating the full $72$-tensor \sysbs{} attack under independently sampled
wrapper keys is stable: mean update recovery is $98.2\%$--$98.5\%$ across three
SST-2 key draws (two with fresh key streams, one reusing a historical stream),
and, after the observable median${+}4\,$MAD guard, $89.0\%$/$90.4\%$ across two
fresh QNLI draws whose raw means are dominated by a few divergent tensors the
guard reverts.

As shown in Figure~\ref{fig:results}a--b and Table~\ref{tab:surrogate_comp},
the $134$-label evaluation reports task accuracy in the figure and
agreement with victim predictions in the table, complementing the weight
errors in Table~\ref{tab:bishield_family}.
Public head-only training and full fine-tuning of $\Wpre$ reach
$\valHeadPublicMean\%$ and $\valFullFTMean\%$ on SST-2, and
$\valQnliPublicMean\%$ and $\valQnliFullFTMean\%$ on QNLI. Recovered BERT
surrogates reach $\valHeadAttackMin\%$--$\valHeadAttackMax\%$ on SST-2
(within $\valHeadGapMax$ points of the $92.43\%$ victim, with $>99.2\%$
prediction agreement) and $\valQnliAttackMin\%$--$\valQnliAttackMax\%$ on QNLI (victim
$\valQnliVictimAcc\%$), outperforming full fine-tuning of $\Wpre$ with the
same label budget by $8.0$--$18.1$ percentage points.

\textbf{RQ2 (Part 2): Scaling to Qwen2.5 decoders and generative fidelity.}
To evaluate whether weight-side fitting generalizes to decoder-only Transformers
with Grouped-Query Attention (GQA), SwiGLU MLPs, and pre-RMSNorm layers, we test
all $24$ layers ($168$ linear tensors) of a GSM8K-tuned Qwen2.5-0.5B model
(fine-tuned from \path{Qwen2.5-0.5B-Instruct}) and a $5$-layer subset ($35$
tensors) of Qwen2.5-1.5B (fine-tuned from \path{Qwen2.5-1.5B}; full subtables in
Appendix~\ref{app:qwen}, Table~\ref{tab:qwen_eval}a). Integer-grid $\sysox{}$ search recovers $153/168$
and $33/35$ exact block keys (reducing $\mathrm{relW}$ to $0.03398$ and
$0.00062$), and \sysbs{} SOP-VarPro reduces $\mathrm{relW}$ from $0.08643$ to
$0.01439$ on Qwen2.5-0.5B ($98.85\%$ median update recovery; $94.74\%$ mean
across the $152$ substantially-updated tensors) and from $0.00394$ to $0.00099$ on
Qwen2.5-1.5B ($97.93\%$ median / $86.65\%$ mean recovery), whereas
\texttt{Joint I\&O} diverges ($\mathrm{relW}>1.31$).

The Qwen2.5-0.5B evaluation on GSM8K under native ChatML ($200$ teacher-forced and
$256$ greedy-generation problems; Figure~\ref{fig:results}c--e and
Table~\ref{tab:qwen_eval}b in Appendix~\ref{app:qwen}) reports behavioral
metrics separately from the weight errors in Table~\ref{tab:qwen_eval}a. Teacher-forced
next-token agreement measures matching token choices; KL measures
probability-distribution discrepancy. Greedy parsed-answer agreement measures
agreement with the victim's answers, while solve accuracy measures correctness
against GSM8K references. Greedy generation uses a $256$-token cap:
\begin{itemize}[leftmargin=*,labelsep=0.45em,topsep=2pt,itemsep=1pt,parsep=0pt]
\item \emph{Standalone surrogates on the public parent checkpoint:} In the
evaluated Qwen2.5-0.5B victim, all $122$ non-offloaded tensors (token embeddings,
tied LM head, $49$ RMSNorms, and $72$ attention biases) match
\path{Qwen2.5-0.5B-Instruct} to $\max|\Delta|=2.98\times10^{-8}$. Public
Instruct scores $\qvalChatPubInstSolve\%$ and the victim
$\qvalChatVicSolve\%$ on GSM8K, despite differing in correctness on $87$
of $256$ recorded problems (Appendix~\ref{app:qwen}). Their reported cap
rates are $\qvalChatPubInstLimit\%$ and $\qvalChatVicLimit\%$.
Installing recovered linear weights into Public
Instruct requires no private non-offloaded parameters in this experiment. It
cuts teacher-forced KL divergence by $11\times$--$25\times$ (from
$\qvalChatPubInstKL$ to $\qvalChatOxInstKL$ and $\qvalChatBsInstKL$) and raises
teacher-forced next-token agreement to
$\qvalChatOxInstTokenAgreement\%$--$\qvalChatBsInstTokenAgreement\%$.
The victim's cap rate is $\qvalChatVicLimit\%$; the $\sysox{}$ and \sysbs{}
surrogates have rates of $\qvalChatOxInstLimit\%$ and
$\qvalChatBsInstLimit\%$, respectively. Greedy parsed-answer agreement rises
from $\qvalChatPubInstAnswerAgreement\%$ to
$\qvalChatBsInstAnswerAgreement\%$--$\qvalChatOxInstAnswerAgreement\%$.
Agreement gains relative to Public Instruct are paired on the same $256$
questions (Appendix~\ref{app:qwen}).
\par
\begin{samepage}
\noindent The fixed-rule
$\operatorname{median}+4\,\mathrm{MAD}$ guard reaches
$\qvalChatBsInstAdapTokenAgreement\%$ teacher-forced token agreement and
$\qvalChatBsInstAdapSolve\%$ solve accuracy.
\par
\end{samepage}
\item \emph{Multi-step generation and the tested non-parent checkpoint:}
Despite teacher-forced next-token agreement above $97\%$, surrogates with
residual $1.4\%$--$3.4\%$ weight error achieve GSM8K solve accuracies of
$\qvalChatBsInstSolve\%$--$\qvalChatOxInstSolve\%$ under the $256$-token
generation cap, below Public Instruct's $\qvalChatPubInstSolve\%$.
This gap is consistent with errors accumulating during autoregressive
generation; the experiment does not isolate that explanation as the sole
cause. Installing exact victim linear weights ($\mathrm{relW}=0$) into the
tested non-parent checkpoint (\path{Qwen2.5-0.5B} Base, whose non-offloaded
embeddings, RMSNorms, and attention biases differ by $11.44\%$, $0.54\%$, and
$0.69\%$) reduces teacher-forced next-token agreement to
$\qvalChatDiagBaseVicTokenAgreement\%$ and solve accuracy to
$\qvalChatDiagBaseVicSolve\%$. This control shows the importance of matching
non-offloaded parameters in this construction; it does not rule out other
checkpoints or calibration methods.
\end{itemize}

\subsection{RQ3: Deep Activation Alignment and Held-Out Queries}
\label{sec:eval_bert}
\label{sec:eval_newquery}

\begin{table}[t]
\centering
\caption{Held-out token-Gram leakage and Top-1 nearest-neighbor agreement
on sentence-disjoint test inputs. Each paired entry is relative Gram error
$\epsilon_{\mathrm{Gr}}$ (lower is better) / Top-1 agreement (\%, higher is
better). The prior-free row uses $n=32$, $m_{\mathrm{new}}=64$; BERT rows use
checkpoint-guided calibration at $n=768$, $m_{\mathrm{new}}=363$.}
\label{tab:newquery}
\scriptsize
\setlength\tabcolsep{1.0pt}
\begin{tabular}{@{}lrrrrr@{}}
\toprule
Layer & $\kappa_2$ & \textbf{Inversion} & 1-Ep$/c$ & 4-Ep & Public \\
\midrule
Prior-Free & $3.55$ & $\mathbf{4.9\text{e-}16/100}$ & $4.4\text{e-}1/61.5$ & $2.3\text{e-}1/76.8$ & $4.0\text{e-}2/95.3$ \\
L0 Q & $4.54$ & $\mathbf{9.6\text{e-}5/99.7}$ & $1.6\text{e-}1/80.2$ & $9.3\text{e-}2/88.4$ & $2.3\text{e-}2/96.1$ \\
L0 AO & $4.72$ & $\mathbf{7.6\text{e-}3/99.2}$ & $1.3\text{e-}1/90.6$ & $6.0\text{e-}2/94.8$ & $1.2\text{e-}1/88.4$ \\
L3 Q & $4.54$ & $\mathbf{1.5\text{e-}3/99.7}$ & $1.3\text{e-}1/86.2$ & $9.0\text{e-}2/91.7$ & $1.2\text{e-}1/80.4$ \\
L6 Q & $4.54$ & $\mathbf{6.4\text{e-}3/99.7}$ & $1.2\text{e-}1/88.4$ & $9.3\text{e-}2/94.8$ & $2.5\text{e-}1/71.6$ \\
\bottomrule
\end{tabular}
\par\vspace{1pt}\raggedright\scriptsize
Key inversion uses $A_1^{\mathrm{new}}\widehat M_1^{-1}$. A held-out batch
requires no replay when it uses an already-calibrated key. Calibration and
test sentences are disjoint; the full-width held-out experiment calibrates
on a $357$-token subset, separate from the complete-batch ablation in
Table~\ref{tab:multilayer}. Top-1 agreement compares the recovered and true
token nearest neighbors.
\end{table}

We measure token-similarity leakage via relative Gram error,
$\epsilon_{\mathrm{Gr}}=\|\widehat A\widehat A^\top-AA^\top\|_F/\|AA^\top\|_F$,
and compare the angular drift $\vartheta_i=\angle(x_i,X_{\mathrm{pub}}[:,i])$
with the public-dictionary separation $\Phi_{\min}$. The sufficient condition
in Lemma~\ref{lem:align} bounds estimation error plus drift by $\Phi_{\min}/2$.

\textbf{Local anchor propagation reduces deep-layer drift.}
Table~\ref{tab:multilayer} evaluates our checkpoint-guided activation pipeline
(R1--R5 with local anchors, $n=768, T=4$) across BERT layers. These full-width
results are distinct from the pure prior-free experiments, which reach $n=128$
(\S\ref{sec:eval_blind}). End-to-end public drift
$\vartheta_{\mathrm{med}}$ grows with depth and exceeds Lemma~\ref{lem:align}'s
half-angle margin from Layer~3 onward ($0.30$ vs.\ $0.20$~rad at L3; $0.50$
vs.\ $0.27$ at L6); even so, cross-epoch repair (R4--R5) recovers $100\%$ of
full-rank column supports through Layer~6 with Gram error $10^{-14}$--$10^{-13}$,
as it resolves atoms by cross-epoch intersection rather than nearest-neighbor
matching to the drifted public reference (omitting Step~R5 leaves
$9.6\%$--$14.0\%$ scale error).
By Layer~11, accumulated end-to-end drift reaches $0.94\text{ rad}$
(exceeding $\Phi_{\min}=0.63\text{ rad}$) and support recovery drops to
$87.01\%$. Replacing the end-to-end reference with our local anchor
$X_{\mathrm{anchor}}^{(11)}$ (\S\ref{sec:discussion-boundary}) cuts median
angular drift by $15\times$ (to $0.06\text{ rad}$) and restores $100\%$ support
recovery with $\epsilon_{\mathrm{Gr}}=2.2\times 10^{-14}$. Across all $48$
boundary streams in \sysbc{} ($9{,}029$ tokens, Layers~0--11), local anchor
propagation and minimum-based GELU scale calibration yield Gram errors of
$1.4\times 10^{-14}$--$4.8\times 10^{-14}$ on $U,R$ and $1.5\times
10^{-6}$--$1.0\times 10^{-4}$ on $G$.

\textbf{De-obfuscating unseen test queries under a calibrated key.}
Once an input key $\widehat M_1$ is calibrated, a new batch using that key can
be de-obfuscated as $\widehat X_{\mathrm{new}}=
A_1^{\mathrm{new}}\widehat M_1^{-1}$ without replaying the new query
(\S\ref{sec:leakage}); this does not cover a newly refreshed, uncalibrated key.
On $150$ unseen SST-2 test sentences ($363$ non-padding tokens;
Table~\ref{tab:newquery}), inverting $\widehat M_1$ reduces held-out Gram
error by $7.9\times$--$1{,}700\times$ compared to 1-epoch rescaled, 4-epoch
averaged, and public baselines. The BERT rows reach $99.2\%$--$99.7\%$
Top-1 nearest-neighbor agreement. The separate small prior-free experiment
reaches $100\%$. The metric measures token-neighbor relations.
Recovering those relations does not establish recovery of token identities
or user text.
The archived BERT records give $97.79\%$--$99.93\%$ calibration support
on the sentence-disjoint $357$-token subset. Held-out errors exceed the complete-batch values
in Table~\ref{tab:multilayer}; the remaining pseudoinverse-filled atoms and
key conditioning ($\kappa_2\approx4.7$) account for the reported residual.

\subsection{RQ4: Prior-Free Blind Recovery Under Noise and Grids}
\label{sec:eval_blind}

\textbf{Noiseless verification and width scaling.}
The historical summary of $650$ noiseless trials at $n\in\{16,32,48\}$
(Table~\ref{tab:pure_blind}) records flags for all $6$ persistent-pair
trials (Lemma~\ref{th:persistent}). It reports support and scale recovery
to numerical precision in all $644/644$ eligible non-persistent trials
($\epsilon_{\mathrm{act}},\epsilon_M,\epsilon_{\mathrm{Gr}}<10^{-14}$).
Separate width-scaling trial records use BERT Layer~$0$ query submatrices at
$(n,m)=(64,48)$ ($100$ trials, $T=3,4$) and rank-deficient
$(n,m)=(128,96)$ ($40$ trials, $T=3,4$,
$\operatorname{rank}X\in[58,84]<128$). All $140/140$ additional trials are
non-persistent and recover the supports correctly, with matrix recovery to
numerical precision ($\epsilon_{\mathrm{Gr}}\le2.06\times10^{-15}$; mean
runtime $1.24$--$1.57\,\mathrm{s}$ at $n=64$ and
$17.07$--$21.45\,\mathrm{s}$ at $n=128$). Appendix~\ref{app:openscience} collects
reported timings; no peak-memory measurements were available. These
floating-point trials check the exact-arithmetic result numerically.

\textbf{Robustness to noise and low-precision quantization.}
With observation-only thresholds (O), $34/40$ fits complete at Gaussian noise
level $10^{-4}$, $26/40$ for FP32, and $36/40$ for FP16. All these completed
fits are unflagged. At $10^{-2}$, O completes $15/40$ fits and B
(budget-informed thresholds) completes $15/40$, with $14/40$ unflagged for B.
Across completed O fits, the median Gram errors for FP16 and the $10^{-4}$
Gaussian condition are about $9.7\times10^{-5}$ and $3.1\times10^{-5}$.
Table~\ref{tab:noisy_blind} reports every condition, including incomplete
and flagged fits. Its ground-truth Cond. and Davis--Kahan entries diagnose
the theorem's conditions and direction error. Complete fit, unflagged fit,
and exact support are separate statistics.

\textbf{Direction leakage vs.\ block grouping on the $25$-point integer grid.}
We also evaluate our unmodified continuous-key blind pipeline on the $25$-point
integer grid $\alpha,\beta\in\{-2,-1,0,1,2\}$ across $800$ trials ($400$
fixed adjacent pairings, $400$ uniform random matchings). With fixed adjacent
pairings, all pairs are persistent and Step~3 flags all $400/400$ trials.
With random matchings, $394/400$ trials are non-persistent. All $25$ blocks
satisfy $\det B(\alpha,\beta)=1$, so each block on two independent atoms spans
their 2D plane. The pipeline recovers all true atom directions in $393/394$
($99.7\%$) non-persistent trials, but completes full activation and key
recovery in $0/394$. Of these trials, $351/394$ halt at Step~3's block-incidence
grouping, $39$ receive an algorithmic persistence flag despite having no true
persistent pair, $2$ are scale-flagged, and $2$ retain extra candidate
directions. Because $9/25$ ($36\%$) of integer blocks have $\alpha=0$ or
$\beta=0$ (and $2/25$ have $1+\alpha\beta=0$), $24\%$ of observed columns
are unmixed singletons; also, $|\alpha|,|\beta|\in\{1,2\}$ exceed Step~4's
$[-0.8,0.8]$ filter. These results delimit the behavior of this unmodified
pipeline on the grid; they do not establish security against other attacks.

\subsection{Scope, Limitations, and Reproducibility}
\label{sec:scope}
\label{sec:eval_repro}

\textbf{Scope and limitations.}
Our weight-side experiments cover encoder and GQA/SwiGLU decoder layers.
Activation-boundary regression (\S\ref{sec:discussion-boundary}) targets
post-LayerNorm and GELU boundaries; extending it to pre-RMSNorm and SwiGLU
requires dedicated sub-layer solvers. The BERT standalone construction trains
a replacement head with $134$ victim labels. The Qwen2.5-0.5B construction
uses Public Instruct, whose non-offloaded parameters match this victim; the
tested non-parent checkpoint lowers fidelity even with exact victim linear
weights. These constructions do not establish a general solution for arbitrary
non-offloaded parameter drift. Pure prior-free replay is evaluated through
$n=128$, with an $O(n^4m)$ pair-plane prefilter; full-width $n=768$ activation
results use checkpoint-guided R1--R5 and local anchors. The Regime~II theorem
requires linked fixed-$X$ views under deterministic inference in the
continuous, random-matching normalized block family and its stated
assumptions, including no persistent pair. Its exact-arithmetic guarantee is
separate from the numerical and noisy results above.

\textbf{Validation environment.}
The theorems characterize algebraic feasibility. The BERT and Qwen2.5
evaluations use public checkpoints in local simulation. Saved single-layer
traces check a CPU software interface. These checks do not validate
end-to-end buffer provenance, the supply of aligned \sysbc{} inputs, or
hardware-backed isolation (Appendix~\ref{app:openscience}).

To connect a software trace with a deployment result, a validation record
should identify the model build, wrapper version, numerical precision, and
operator placement for the same run. Authorized measurements at the offload
boundary can then establish which buffers the host actually receives. For the
conditional \sysbc{} evaluation, the record would also need to establish the
origin of the supplied aligned inputs. The artifact inventory in
Appendix~\ref{app:openscience} helps locate the source and records for these
checks. A deployment report should record the evidence separately for each
tested partition and mark any checks for which evidence was unavailable.
Configuration identifiers and test outcomes can be shared without releasing
private tensors.

For the behavioral results, a single agreement rate hides whether a surrogate
matches a correct victim answer or repeats a victim error. A per-problem
breakdown of agreement by victim correctness would make the difference visible.
Parse failures and outputs that reach the token cap should be reported
alongside the breakdown so that readers can see how each score was obtained.
For length-stratified results, grouping by reference solution length would keep
the same questions in each group across models. A teacher-forced extension
would require per-problem records and should account for the dependence among
positions within a sequence. The available teacher-forced aggregates in
Appendix~\ref{app:qwen} support the reported overall scores.

\subsection{Defensive Implications}
\label{sec:defense}

\textbf{Private computation and boundary exposure.}
For Regime~I, non-unique keys can still permit recovery with a public
checkpoint. Keeping confidential adapters or embeddings inside the TEE can
limit direct parameter exposure. Their effect on host-visible intermediates
also matters: a proposed partition should be tested against checkpoint-assisted
weight and boundary fitting at the actual offload interface
(\S\ref{sec:protocol}, \S\ref{sec:discussion-boundary}). Our local tangent
analysis does not determine which operations must remain trusted or whether
a partition is secure.

\textbf{Replay and key refresh.}
Key refresh leaves the fixed-$X$ premise unchanged if the host still obtains
linked views sharing the same internal $X$. Theorem~\ref{th:blind} already permits
refreshed continuous random-matching keys. Preventing linked replay, or using
fresh concealed input masks that change the observed left factor, removes a
premise of this theorem. Masking still needs checks for reuse and for other
observable streams that could reveal or cancel the mask. These measures
require evaluation against other recovery methods. A refreshed, uncalibrated
key also falls outside our single-pass held-out Gram-leakage claim, although
further linked replay may allow calibration (\S\ref{sec:leakage}).

The offline audit checks declarations and recorded mask identifiers. Runtime
isolation, mask randomness, and replay prevention require independent tests
(Appendix~\ref{app:openscience}).

\textbf{Evaluation and deployment costs.}
Blocking linked replay alone does not address the static zero-query route in Regime~I.
Defense evaluation should measure weight error, functional attention fit,
token-Gram leakage, teacher-forced token agreement, greedy answer agreement,
and task solve accuracy separately, with the public parent as a behavioral
baseline where applicable. We have not evaluated the security of these changes
or their costs in latency, throughput, enclave memory, randomness generation,
and mask correction.

An end-to-end defense evaluation should test the execution paths used during
recovery from operational failures. Retries, worker restarts, and fallback
execution may use a different partition or restore control state from a prior
run. Each test should confirm that the running partition still matches the
declared policy and that the test outcome covers the buffers observable on
that path. If a fallback uses a different partition, its confidentiality claims
need separate evidence. Reports should identify configurations in which
inference stops on a policy failure and those in which it continues under a
separately evaluated policy. A steady-state measurement covers only the path
exercised by that workload.

Before comparing partitions, the evaluation should define the protected
asset and its acceptance criterion. For a model owner's update, the criterion
can be expressed in terms of weight error or update recovery. For a user's
input, a claim about disclosure requires a task-level outcome on held-out
requests. Token-Gram error measures agreement with a reference similarity
matrix. A deployment report should state which asset each metric addresses
and which acceptance criteria were tested.

Security and resource measurements should use the same protected configuration
and request workload. For a comparison across partitions, hold model precision
and the distributions of batch size and input length fixed. For workloads
that fit inside the enclave, a fully trusted run can serve as a resource
reference. Report peak enclave memory and latency at typical and high
percentiles, along with any failed requests at the tested load. Separate
work performed once per model load or key refresh from per-request work,
since the cost of the former depends on how many requests share it. A
deployment decision can then weigh the exposure measured for each protected
asset against the cost of the same partition on a workload it can serve.

\section{Related Work}
\label{sec:related}

\textbf{Model extraction and TEE-partitioned inference.}
Black-box extraction queries prediction APIs to train student
models~\cite{tramer,knockoff,jagielski,krishna,carlini}, whereas system-level
attacks exploit rowhammer bit flips~\cite{deepsteal}, PCIe snooping~\cite{hermes},
or GPU side channels~\cite{hypertheft,ciphersteal,sok}. Because full-enclave
execution~\cite{sgx,trustzone} incurs severe paging
overhead~\cite{occlumency,darknetz} and trusted GPUs~\cite{graviton,acai} are
scarce, partitioned inference offloads linear layers via Freivalds
checks~\cite{slalom} or algebraic wrappers~\cite{soter,shadownet,translinkguard,tsqp}.

\textbf{Checkpoint-aware attacks and sparse dictionary learning.}
\emph{No Privacy Left Outside} benchmarks leakage in TEE-shielded
partitions~\cite{noprivacy}. \emph{Game of Arrows} uses the public checkpoint
as a reference for direction similarity~\cite{arrowmatch}. \sysbs{} contrasts
unilateral determinacy with bilateral key ambiguity~\cite{bishield}.
\emph{Understanding the Security Boundary} systematizes wrapper primitives,
studies Collapse, and introduces $\sysox{}$~\cite{boundary}.
\emph{Beyond Vector Hiding} studies shared-direction reuse with SpectralLeak
and LatticeLeak, and introduces \sysbc{}~\cite{beyond}.

We use the published wrapper families and adapt projected peeling,
SpectralLeak, and Joint I\&O for the controlled comparison
(Table~\ref{tab:lcaw_taxonomy}). Our local analysis asks how much of a
fine-tuning update remains estimable despite key ambiguity.
Our \sysbc{} result concerns conditional boundary regression and functional
fits. Our prior-free result concerns linked replay of fixed activations
under a continuous variant. Its paired observations and common scale
constraints differ from dictionary learning, subspace clustering, and
low-rank decomposition settings
~\cite{spielman,agarwal2014learning,arora,donohoelad,hillar2012sparse,garfinkle2019uniqueness,ssc,candes2011robust,chandrasekaran}
(Appendix~\ref{app:compare}).

\section{Conclusion}
\label{sec:conclusion}

In the offload setting studied here, a public checkpoint can help estimate
private linear weights even when the wrapper keys are non-unique. The local
result assumes the correct branch, fixed sparse support, and a small update.
Under the simulated alignment conditions, \sysbc{} yields weight
estimates and functional attention fits. The final $W_d$ is outside
the evaluated boundary route.

For the continuous random-matching variant, Theorem~\ref{th:blind} gives
almost-sure activation and input-key recovery from linked noiseless fixed
batch views in exact arithmetic under its stated conditions. Token-Gram
leakage on new inputs uses the same calibrated key. Recovery of $W+S$
is a separate result for aligned weight views
(Theorem~\ref{th:recovery-law}). These results motivate evaluating the
exposed boundary, replay policy, and residual leakage together
(\S\ref{sec:defense}).

\FloatBarrier
\bibliographystyle{ACM-Reference-Format}
\bibliography{references}


\begin{thebibliography}{47}


\ifx \showCODEN    \undefined \def \showCODEN     #1{\unskip}     \fi
\ifx \showISBNx    \undefined \def \showISBNx     #1{\unskip}     \fi
\ifx \showISBNxiii \undefined \def \showISBNxiii  #1{\unskip}     \fi
\ifx \showISSN     \undefined \def \showISSN      #1{\unskip}     \fi
\ifx \showLCCN     \undefined \def \showLCCN      #1{\unskip}     \fi
\ifx \shownote     \undefined \def \shownote      #1{#1}          \fi
\ifx \showarticletitle \undefined \def \showarticletitle #1{#1}   \fi
\ifx \showURL      \undefined \def \showURL       {\relax}        \fi
\providecommand\bibfield[2]{#2}
\providecommand\bibinfo[2]{#2}
\providecommand\natexlab[1]{#1}
\providecommand\showeprint[2][]{arXiv:#2}

\bibitem[Abdin et~al\mbox{.}(2024)]%
        {phi3}
\bibfield{author}{\bibinfo{person}{Marah Abdin}, \bibinfo{person}{Jyoti Aneja}, \bibinfo{person}{Hany Awadalla}, \bibinfo{person}{Ahmed Awadallah}, \bibinfo{person}{Ammar~Ahmad Awan}, \bibinfo{person}{Nguyen Bach}, \bibinfo{person}{Amit Bahree}, \bibinfo{person}{Arash Bakhtiari}, \bibinfo{person}{Jianmin Bao}, \bibinfo{person}{Harkirat Behl}, \bibinfo{person}{Alon Benhaim}, \bibinfo{person}{Misha Bilenko}, \bibinfo{person}{Johan Bjorck}, \bibinfo{person}{S{\'e}bastien Bubeck}, \bibinfo{person}{Martin Cai}, \bibinfo{person}{Qin Cai}, \bibinfo{person}{Vishrav Chaudhary}, \bibinfo{person}{Dong Chen}, \bibinfo{person}{Dongdong Chen}, \bibinfo{person}{Weizhu Chen}, \bibinfo{person}{Yen-Chun Chen}, \bibinfo{person}{Yi-Ling Chen}, \bibinfo{person}{Hao Cheng}, \bibinfo{person}{Parul Chopra}, \bibinfo{person}{Xiyang Dai}, \bibinfo{person}{Matthew Dixon}, \bibinfo{person}{Ronen Eldan}, \bibinfo{person}{Victor Fragoso}, \bibinfo{person}{Jianfeng Gao}, \bibinfo{person}{Mei Gao}, \bibinfo{person}{Min Gao}, \bibinfo{person}{Amit Garg}, \bibinfo{person}{Allie Del~Giorno}, \bibinfo{person}{Abhishek Goswami}, \bibinfo{person}{Suriya Gunasekar}, \bibinfo{person}{Emman Haider}, \bibinfo{person}{Junheng Hao}, \bibinfo{person}{Russell~J. Hewett}, \bibinfo{person}{Wenxiang Hu}, \bibinfo{person}{Jamie Huynh}, \bibinfo{person}{Dan Iter}, \bibinfo{person}{Sam~Ade Jacobs}, \bibinfo{person}{Mojan Javaheripi}, \bibinfo{person}{Xin Jin}, \bibinfo{person}{Nikos Karampatziakis}, \bibinfo{person}{Piero Kauffmann}, \bibinfo{person}{Mahoud Khademi}, \bibinfo{person}{Dongwoo Kim}, \bibinfo{person}{Young~Jin Kim}, \bibinfo{person}{Lev Kurilenko}, \bibinfo{person}{James~R. Lee}, \bibinfo{person}{Yin~Tat Lee}, \bibinfo{person}{Yuanzhi Li}, \bibinfo{person}{Yunsheng Li}, \bibinfo{person}{Chen Liang}, \bibinfo{person}{Lars Liden}, \bibinfo{person}{Xihui Lin}, \bibinfo{person}{Zeqi Lin}, \bibinfo{person}{Ce Liu}, \bibinfo{person}{Liyuan Liu}, \bibinfo{person}{Mengchen Liu}, \bibinfo{person}{Weishung Liu}, \bibinfo{person}{Xiaodong Liu}, \bibinfo{person}{Chong Luo}, \bibinfo{person}{Piyush Madan}, \bibinfo{person}{Ali Mahmoudzadeh}, \bibinfo{person}{David Majercak}, \bibinfo{person}{Matt Mazzola}, \bibinfo{person}{Caio C{\'e}sar~Teodoro Mendes}, \bibinfo{person}{Arindam Mitra}, \bibinfo{person}{Hardik Modi}, \bibinfo{person}{Anh Nguyen}, \bibinfo{person}{Brandon Norick}, \bibinfo{person}{Barun Patra}, \bibinfo{person}{Daniel Perez-Becker}, \bibinfo{person}{Thomas Portet}, \bibinfo{person}{Reid Pryzant}, \bibinfo{person}{Heyang Qin}, \bibinfo{person}{Marko Radmilac}, \bibinfo{person}{Liliang Ren}, \bibinfo{person}{Gustavo de Rosa}, \bibinfo{person}{Corby Rosset}, \bibinfo{person}{Sambudha Roy}, \bibinfo{person}{Olatunji Ruwase}, \bibinfo{person}{Olli Saarikivi}, \bibinfo{person}{Amin Saied}, \bibinfo{person}{Adil Salim}, \bibinfo{person}{Michael Santacroce}, \bibinfo{person}{Shital Shah}, \bibinfo{person}{Ning Shang}, \bibinfo{person}{Hiteshi Sharma}, \bibinfo{person}{Yelong Shen}, \bibinfo{person}{Swadheen Shukla}, \bibinfo{person}{Xia Song}, \bibinfo{person}{Masahiro Tanaka}, \bibinfo{person}{Andrea Tupini}, \bibinfo{person}{Praneetha Vaddamanu}, \bibinfo{person}{Chunyu Wang}, \bibinfo{person}{Guanhua Wang}, \bibinfo{person}{Lijuan Wang}, \bibinfo{person}{Shuohang Wang}, \bibinfo{person}{Xin Wang}, \bibinfo{person}{Yu Wang}, \bibinfo{person}{Rachel Ward}, \bibinfo{person}{Wen Wen}, \bibinfo{person}{Philipp Witte}, \bibinfo{person}{Haiping Wu}, \bibinfo{person}{Xiaoxia Wu}, \bibinfo{person}{Michael Wyatt}, \bibinfo{person}{Bin Xiao}, \bibinfo{person}{Can Xu}, \bibinfo{person}{Jiahang Xu}, \bibinfo{person}{Weijian Xu}, \bibinfo{person}{Jilong Xue}, \bibinfo{person}{Sonali Yadav}, \bibinfo{person}{Fan Yang}, \bibinfo{person}{Jianwei Yang}, \bibinfo{person}{Yifan Yang}, \bibinfo{person}{Ziyi Yang}, \bibinfo{person}{Donghan Yu}, \bibinfo{person}{Lu Yuan}, \bibinfo{person}{Chenruidong Zhang}, \bibinfo{person}{Cyril Zhang}, \bibinfo{person}{Jianwen Zhang}, \bibinfo{person}{Li~Lyna Zhang}, \bibinfo{person}{Yi Zhang}, \bibinfo{person}{Yue Zhang}, \bibinfo{person}{Yunan Zhang}, {and} \bibinfo{person}{Xiren Zhou}.} \bibinfo{year}{2024}\natexlab{}.
\newblock \bibinfo{title}{{Phi-3} technical report: A highly capable language model locally on your phone}.
\newblock
\showeprint[arxiv]{2404.14219}
\urldef\tempurl%
\url{https://arxiv.org/abs/2404.14219}
\showURL{%
\tempurl}


\bibitem[Agarwal et~al\mbox{.}(2014)]%
        {agarwal2014learning}
\bibfield{author}{\bibinfo{person}{Alekh Agarwal}, \bibinfo{person}{Animashree Anandkumar}, \bibinfo{person}{Prateek Jain}, \bibinfo{person}{Praneeth Netrapalli}, {and} \bibinfo{person}{Rashish Tandon}.} \bibinfo{year}{2014}\natexlab{}.
\newblock \showarticletitle{Learning sparsely used overcomplete dictionaries}. In \bibinfo{booktitle}{\emph{Proc. 27th Conf. Learn. Theory (COLT)}} \emph{(\bibinfo{series}{Proceedings of Machine Learning Research}, Vol.~\bibinfo{volume}{35})}. \bibinfo{pages}{123--137}.
\newblock
\urldef\tempurl%
\url{https://proceedings.mlr.press/v35/agarwal14a.html}
\showURL{%
\tempurl}


\bibitem[Arora et~al\mbox{.}(2014)]%
        {arora}
\bibfield{author}{\bibinfo{person}{Sanjeev Arora}, \bibinfo{person}{Rong Ge}, {and} \bibinfo{person}{Ankur Moitra}.} \bibinfo{year}{2014}\natexlab{}.
\newblock \showarticletitle{New algorithms for learning incoherent and overcomplete dictionaries}. In \bibinfo{booktitle}{\emph{Proc. 27th Conf. Learn. Theory (COLT)}} \emph{(\bibinfo{series}{Proceedings of Machine Learning Research}, Vol.~\bibinfo{volume}{35})}. \bibinfo{pages}{779--806}.
\newblock
\urldef\tempurl%
\url{https://proceedings.mlr.press/v35/arora14.html}
\showURL{%
\tempurl}


\bibitem[Cand{\`e}s et~al\mbox{.}(2011)]%
        {candes2011robust}
\bibfield{author}{\bibinfo{person}{Emmanuel~J. Cand{\`e}s}, \bibinfo{person}{Xiaodong Li}, \bibinfo{person}{Yi Ma}, {and} \bibinfo{person}{John Wright}.} \bibinfo{year}{2011}\natexlab{}.
\newblock \showarticletitle{Robust principal component analysis?}
\newblock \bibinfo{journal}{\emph{J. ACM}} \bibinfo{volume}{58}, \bibinfo{number}{3} (\bibinfo{year}{2011}), \bibinfo{pages}{1--37}.
\newblock
\href{https://doi.org/10.1145/1970392.1970395}{doi:\nolinkurl{10.1145/1970392.1970395}}


\bibitem[Carlini et~al\mbox{.}(2024)]%
        {carlini}
\bibfield{author}{\bibinfo{person}{Nicholas Carlini}, \bibinfo{person}{Daniel Paleka}, \bibinfo{person}{Krishnamurthy~Dj Dvijotham}, \bibinfo{person}{Thomas Steinke}, \bibinfo{person}{Jonathan Hayase}, \bibinfo{person}{A.~Feder Cooper}, \bibinfo{person}{Katherine Lee}, \bibinfo{person}{Matthew Jagielski}, \bibinfo{person}{Milad Nasr}, \bibinfo{person}{Arthur Conmy}, \bibinfo{person}{Eric Wallace}, \bibinfo{person}{David Rolnick}, {and} \bibinfo{person}{Florian Tram{\`e}r}.} \bibinfo{year}{2024}\natexlab{}.
\newblock \showarticletitle{Stealing part of a production language model}. In \bibinfo{booktitle}{\emph{Proc. 41st Int. Conf. Mach. Learn. (ICML)}} \emph{(\bibinfo{series}{Proceedings of Machine Learning Research}, Vol.~\bibinfo{volume}{235})}. \bibinfo{pages}{5680--5705}.
\newblock
\urldef\tempurl%
\url{https://proceedings.mlr.press/v235/carlini24a.html}
\showURL{%
\tempurl}


\bibitem[Chandrasekaran et~al\mbox{.}(2011)]%
        {chandrasekaran}
\bibfield{author}{\bibinfo{person}{Venkat Chandrasekaran}, \bibinfo{person}{Sujay Sanghavi}, \bibinfo{person}{Pablo~A. Parrilo}, {and} \bibinfo{person}{Alan~S. Willsky}.} \bibinfo{year}{2011}\natexlab{}.
\newblock \showarticletitle{Rank-sparsity incoherence for matrix decomposition}.
\newblock \bibinfo{journal}{\emph{SIAM J. Optim.}} \bibinfo{volume}{21}, \bibinfo{number}{2} (\bibinfo{year}{2011}), \bibinfo{pages}{572--596}.
\newblock
\href{https://doi.org/10.1137/090761793}{doi:\nolinkurl{10.1137/090761793}}


\bibitem[Costan and Devadas(2016)]%
        {sgx}
\bibfield{author}{\bibinfo{person}{Victor Costan} {and} \bibinfo{person}{Srinivas Devadas}.} \bibinfo{year}{2016}\natexlab{}.
\newblock \bibinfo{booktitle}{\emph{{Intel SGX} explained}}.
\newblock \bibinfo{type}{Report} 2016/086. \bibinfo{institution}{Cryptology ePrint Archive}.
\newblock
\urldef\tempurl%
\url{https://eprint.iacr.org/2016/086}
\showURL{%
\tempurl}


\bibitem[Devlin et~al\mbox{.}(2019)]%
        {bert}
\bibfield{author}{\bibinfo{person}{Jacob Devlin}, \bibinfo{person}{Ming-Wei Chang}, \bibinfo{person}{Kenton Lee}, {and} \bibinfo{person}{Kristina Toutanova}.} \bibinfo{year}{2019}\natexlab{}.
\newblock \showarticletitle{{BERT}: Pre-training of deep bidirectional transformers for language understanding}. In \bibinfo{booktitle}{\emph{Proc. Conf. North Amer. Chapter Assoc. Comput. Linguistics: Hum. Lang. Technol. (NAACL-HLT)}}, Vol.~\bibinfo{volume}{1}. \bibinfo{pages}{4171--4186}.
\newblock
\href{https://doi.org/10.18653/v1/N19-1423}{doi:\nolinkurl{10.18653/v1/N19-1423}}


\bibitem[Donoho and Elad(2003)]%
        {donohoelad}
\bibfield{author}{\bibinfo{person}{David~L. Donoho} {and} \bibinfo{person}{Michael Elad}.} \bibinfo{year}{2003}\natexlab{}.
\newblock \showarticletitle{Optimally sparse representation in general (nonorthogonal) dictionaries via $\ell^1$ minimization}.
\newblock \bibinfo{journal}{\emph{Proc. Natl. Acad. Sci. USA}} \bibinfo{volume}{100}, \bibinfo{number}{5} (\bibinfo{year}{2003}), \bibinfo{pages}{2197--2202}.
\newblock
\href{https://doi.org/10.1073/pnas.0437847100}{doi:\nolinkurl{10.1073/pnas.0437847100}}


\bibitem[Elhamifar and Vidal(2013)]%
        {ssc}
\bibfield{author}{\bibinfo{person}{E. Elhamifar} {and} \bibinfo{person}{R. Vidal}.} \bibinfo{year}{2013}\natexlab{}.
\newblock \showarticletitle{Sparse subspace clustering: Algorithm, theory, and applications}.
\newblock \bibinfo{journal}{\emph{IEEE Trans. Pattern Anal. Mach. Intell.}} \bibinfo{volume}{35}, \bibinfo{number}{11} (\bibinfo{year}{2013}), \bibinfo{pages}{2765--2781}.
\newblock
\href{https://doi.org/10.1109/tpami.2013.57}{doi:\nolinkurl{10.1109/tpami.2013.57}}


\bibitem[Garfinkle and Hillar(2019)]%
        {garfinkle2019uniqueness}
\bibfield{author}{\bibinfo{person}{Charles~J. Garfinkle} {and} \bibinfo{person}{Christopher~J. Hillar}.} \bibinfo{year}{2019}\natexlab{}.
\newblock \showarticletitle{On the uniqueness and stability of dictionaries for sparse representation of noisy signals}.
\newblock \bibinfo{journal}{\emph{IEEE Trans. Signal Process.}} \bibinfo{volume}{67}, \bibinfo{number}{23} (\bibinfo{year}{2019}), \bibinfo{pages}{5884--5892}.
\newblock
\href{https://doi.org/10.1109/tsp.2019.2935914}{doi:\nolinkurl{10.1109/tsp.2019.2935914}}


\bibitem[Gunter et~al\mbox{.}(2024)]%
        {apple}
\bibfield{author}{\bibinfo{person}{Tom Gunter}, \bibinfo{person}{Zirui Wang}, \bibinfo{person}{Chong Wang}, \bibinfo{person}{Ruoming Pang}, \bibinfo{person}{Andy Narayanan}, \bibinfo{person}{Aonan Zhang}, \bibinfo{person}{Bowen Zhang}, \bibinfo{person}{Chen Chen}, \bibinfo{person}{Chung-Cheng Chiu}, \bibinfo{person}{David Qiu}, \bibinfo{person}{Deepak Gopinath}, \bibinfo{person}{Dian~Ang Yap}, \bibinfo{person}{Dong Yin}, \bibinfo{person}{Feng Nan}, \bibinfo{person}{Floris Weers}, \bibinfo{person}{Guoli Yin}, \bibinfo{person}{Haoshuo Huang}, \bibinfo{person}{Jianyu Wang}, \bibinfo{person}{Jiarui Lu}, \bibinfo{person}{John Peebles}, \bibinfo{person}{Ke Ye}, \bibinfo{person}{Mark Lee}, \bibinfo{person}{Nan Du}, \bibinfo{person}{Qibin Chen}, \bibinfo{person}{Quentin Keunebroek}, \bibinfo{person}{Sam Wiseman}, \bibinfo{person}{Syd Evans}, \bibinfo{person}{Tao Lei}, \bibinfo{person}{Vivek Rathod}, \bibinfo{person}{Xiang Kong}, \bibinfo{person}{Xianzhi Du}, \bibinfo{person}{Yanghao Li}, \bibinfo{person}{Yongqiang Wang}, \bibinfo{person}{Yuan Gao}, \bibinfo{person}{Zaid Ahmed}, \bibinfo{person}{Zhaoyang Xu}, \bibinfo{person}{Zhiyun Lu}, \bibinfo{person}{Al Rashid}, \bibinfo{person}{Albin~Madappally Jose}, \bibinfo{person}{Alec Doane}, \bibinfo{person}{Alfredo Bencomo}, \bibinfo{person}{Allison Vanderby}, \bibinfo{person}{Andrew Hansen}, \bibinfo{person}{Ankur Jain}, \bibinfo{person}{Anupama~Mann Anupama}, \bibinfo{person}{Areeba Kamal}, \bibinfo{person}{Bugu Wu}, \bibinfo{person}{Carolina Brum}, \bibinfo{person}{Charlie Maalouf}, \bibinfo{person}{Chinguun Erdenebileg}, \bibinfo{person}{Chris Dulhanty}, \bibinfo{person}{Dominik Moritz}, \bibinfo{person}{Doug Kang}, \bibinfo{person}{Eduardo Jimenez}, \bibinfo{person}{Evan Ladd}, \bibinfo{person}{Fangping Shi}, \bibinfo{person}{Felix Bai}, \bibinfo{person}{Frank Chu}, \bibinfo{person}{Fred Hohman}, \bibinfo{person}{Hadas Kotek}, \bibinfo{person}{Hannah~Gillis Coleman}, \bibinfo{person}{Jane Li}, \bibinfo{person}{Jeffrey Bigham}, \bibinfo{person}{Jeffery Cao}, \bibinfo{person}{Jeff Lai}, \bibinfo{person}{Jessica Cheung}, \bibinfo{person}{Jiulong Shan}, \bibinfo{person}{Joe Zhou}, \bibinfo{person}{John Li}, \bibinfo{person}{Jun Qin}, \bibinfo{person}{Karanjeet Singh}, \bibinfo{person}{Karla Vega}, \bibinfo{person}{Kelvin Zou}, \bibinfo{person}{Laura Heckman}, \bibinfo{person}{Lauren Gardiner}, \bibinfo{person}{Margit Bowler}, \bibinfo{person}{Maria Cordell}, \bibinfo{person}{Meng Cao}, \bibinfo{person}{Nicole Hay}, \bibinfo{person}{Nilesh Shahdadpuri}, \bibinfo{person}{Otto Godwin}, \bibinfo{person}{Pranay Dighe}, \bibinfo{person}{Pushyami Rachapudi}, \bibinfo{person}{Ramsey Tantawi}, \bibinfo{person}{Roman Frigg}, \bibinfo{person}{Sam Davarnia}, \bibinfo{person}{Sanskruti Shah}, \bibinfo{person}{Saptarshi Guha}, \bibinfo{person}{Sasha Sirovica}, \bibinfo{person}{Shen Ma}, \bibinfo{person}{Shuang Ma}, \bibinfo{person}{Simon Wang}, \bibinfo{person}{Sulgi Kim}, \bibinfo{person}{Suma Jayaram}, \bibinfo{person}{Vaishaal Shankar}, \bibinfo{person}{Varsha Paidi}, \bibinfo{person}{Vivek Kumar}, \bibinfo{person}{Xin Wang}, \bibinfo{person}{Xin Zheng}, \bibinfo{person}{Walker Cheng}, \bibinfo{person}{Yael Shrager}, \bibinfo{person}{Yang Ye}, \bibinfo{person}{Yasu Tanaka}, \bibinfo{person}{Yihao Guo}, \bibinfo{person}{Yunsong Meng}, \bibinfo{person}{Zhao~Tang Luo}, \bibinfo{person}{Zhi Ouyang}, \bibinfo{person}{Alp Aygar}, \bibinfo{person}{Alvin Wan}, \bibinfo{person}{Andrew Walkingshaw}, \bibinfo{person}{Andy Narayanan}, \bibinfo{person}{Antonie Lin}, \bibinfo{person}{Arsalan Farooq}, \bibinfo{person}{Brent Ramerth}, \bibinfo{person}{Colorado Reed}, \bibinfo{person}{Chris Bartels}, \bibinfo{person}{Chris Chaney}, \bibinfo{person}{David Riazati}, \bibinfo{person}{Eric~Liang Yang}, \bibinfo{person}{Erin Feldman}, \bibinfo{person}{Gabriel Hochstrasser}, \bibinfo{person}{Guillaume Seguin}, \bibinfo{person}{Irina Belousova}, \bibinfo{person}{Joris Pelemans}, \bibinfo{person}{Karen Yang}, \bibinfo{person}{Keivan~Alizadeh Vahid}, \bibinfo{person}{Liangliang Cao}, \bibinfo{person}{Mahyar Najibi}, \bibinfo{person}{Marco Zuliani}, \bibinfo{person}{Max Horton}, \bibinfo{person}{Minsik Cho}, \bibinfo{person}{Nikhil Bhendawade}, \bibinfo{person}{Patrick Dong}, \bibinfo{person}{Piotr Maj}, \bibinfo{person}{Pulkit Agrawal}, \bibinfo{person}{Qi Shan}, \bibinfo{person}{Qichen Fu}, \bibinfo{person}{Regan Poston}, \bibinfo{person}{Sam Xu}, \bibinfo{person}{Shuangning Liu}, \bibinfo{person}{Sushma Rao}, \bibinfo{person}{Tashweena Heeramun}, \bibinfo{person}{Thomas Merth}, \bibinfo{person}{Uday Rayala}, \bibinfo{person}{Victor Cui}, \bibinfo{person}{Vivek~Rangarajan Sridhar}, \bibinfo{person}{Wencong Zhang}, \bibinfo{person}{Wenqi Zhang}, \bibinfo{person}{Wentao Wu}, \bibinfo{person}{Xingyu Zhou}, \bibinfo{person}{Xinwen Liu}, \bibinfo{person}{Yang Zhao}, \bibinfo{person}{Yin Xia}, \bibinfo{person}{Zhile Ren}, {and} \bibinfo{person}{Zhongzheng Ren}.} \bibinfo{year}{2024}\natexlab{}.
\newblock \bibinfo{title}{{Apple Intelligence} foundation language models}.
\newblock
\showeprint[arxiv]{2407.21075v1}
\urldef\tempurl%
\url{https://arxiv.org/abs/2407.21075v1}
\showURL{%
\tempurl}


\bibitem[Hillar and Sommer(2015)]%
        {hillar2012sparse}
\bibfield{author}{\bibinfo{person}{Christopher~J. Hillar} {and} \bibinfo{person}{Friedrich~T. Sommer}.} \bibinfo{year}{2015}\natexlab{}.
\newblock \showarticletitle{When can dictionary learning uniquely recover sparse data from subsamples?}
\newblock \bibinfo{journal}{\emph{IEEE Trans. Inf. Theory}} \bibinfo{volume}{61}, \bibinfo{number}{11} (\bibinfo{year}{2015}), \bibinfo{pages}{6290--6297}.
\newblock
\href{https://doi.org/10.1109/tit.2015.2460238}{doi:\nolinkurl{10.1109/tit.2015.2460238}}


\bibitem[Hou et~al\mbox{.}(2022)]%
        {magnitude}
\bibfield{author}{\bibinfo{person}{Jiahui Hou}, \bibinfo{person}{Huiqi Liu}, \bibinfo{person}{Yunxin Liu}, \bibinfo{person}{Yu Wang}, \bibinfo{person}{Peng-Jun Wan}, {and} \bibinfo{person}{Xiang-Yang Li}.} \bibinfo{year}{2022}\natexlab{}.
\newblock \showarticletitle{Model protection: Real-time privacy-preserving inference service for model privacy at the edge}.
\newblock \bibinfo{journal}{\emph{IEEE Trans. Dependable Secure Comput.}} \bibinfo{volume}{19}, \bibinfo{number}{6} (\bibinfo{year}{2022}), \bibinfo{pages}{4270--4284}.
\newblock
\href{https://doi.org/10.1109/TDSC.2021.3126315}{doi:\nolinkurl{10.1109/TDSC.2021.3126315}}


\bibitem[Jagielski et~al\mbox{.}(2020)]%
        {jagielski}
\bibfield{author}{\bibinfo{person}{Matthew Jagielski}, \bibinfo{person}{Nicholas Carlini}, \bibinfo{person}{David Berthelot}, \bibinfo{person}{Alex Kurakin}, {and} \bibinfo{person}{Nicolas Papernot}.} \bibinfo{year}{2020}\natexlab{}.
\newblock \showarticletitle{High accuracy and high fidelity extraction of neural networks}. In \bibinfo{booktitle}{\emph{Proc. 29th USENIX Security Symp.}} \bibinfo{pages}{1345--1362}.
\newblock
\urldef\tempurl%
\url{https://www.usenix.org/conference/usenixsecurity20/presentation/jagielski}
\showURL{%
\tempurl}


\bibitem[Krishna et~al\mbox{.}(2020)]%
        {krishna}
\bibfield{author}{\bibinfo{person}{Kalpesh Krishna}, \bibinfo{person}{Gaurav~Singh Tomar}, \bibinfo{person}{Ankur~P. Parikh}, \bibinfo{person}{Nicolas Papernot}, {and} \bibinfo{person}{Mohit Iyyer}.} \bibinfo{year}{2020}\natexlab{}.
\newblock \showarticletitle{Thieves on {Sesame Street}! {Model} extraction of {BERT}-based {APIs}}. In \bibinfo{booktitle}{\emph{Proc. 8th Int. Conf. Learn. Represent. (ICLR)}}.
\newblock
\urldef\tempurl%
\url{https://arxiv.org/abs/1910.12366}
\showURL{%
\tempurl}


\bibitem[Lee et~al\mbox{.}(2019)]%
        {occlumency}
\bibfield{author}{\bibinfo{person}{Taegyeong Lee}, \bibinfo{person}{Zhiqi Lin}, \bibinfo{person}{Saumay Pushp}, \bibinfo{person}{Caihua Li}, \bibinfo{person}{Yunxin Liu}, \bibinfo{person}{Youngki Lee}, \bibinfo{person}{Fengyuan Xu}, \bibinfo{person}{Chenren Xu}, \bibinfo{person}{Lintao Zhang}, {and} \bibinfo{person}{Junehwa Song}.} \bibinfo{year}{2019}\natexlab{}.
\newblock \showarticletitle{{Occlumency}: Privacy-preserving remote deep-learning inference using {SGX}}. In \bibinfo{booktitle}{\emph{Proc. 25th Annu. Int. Conf. Mobile Comput. Netw. (MobiCom)}}. \bibinfo{pages}{1--17}.
\newblock
\href{https://doi.org/10.1145/3300061.3345447}{doi:\nolinkurl{10.1145/3300061.3345447}}


\bibitem[Li et~al\mbox{.}(2024)]%
        {translinkguard}
\bibfield{author}{\bibinfo{person}{Qinfeng Li}, \bibinfo{person}{Zhiqiang Shen}, \bibinfo{person}{Zhenghan Qin}, \bibinfo{person}{Yangfan Xie}, \bibinfo{person}{Xuhong Zhang}, \bibinfo{person}{Tianyu Du}, \bibinfo{person}{Sheng Cheng}, \bibinfo{person}{Xun Wang}, {and} \bibinfo{person}{Jianwei Yin}.} \bibinfo{year}{2024}\natexlab{}.
\newblock \showarticletitle{{TransLinkGuard}: Safeguarding transformer models against model stealing in edge deployment}. In \bibinfo{booktitle}{\emph{Proc. 32nd ACM Int. Conf. Multimedia (MM)}}. \bibinfo{pages}{3479--3488}.
\newblock
\href{https://doi.org/10.1145/3664647.3680786}{doi:\nolinkurl{10.1145/3664647.3680786}}


\bibitem[Liu et~al\mbox{.}(2024)]%
        {mobilellm}
\bibfield{author}{\bibinfo{person}{Zechun Liu}, \bibinfo{person}{Changsheng Zhao}, \bibinfo{person}{Forrest Iandola}, \bibinfo{person}{Chen Lai}, \bibinfo{person}{Yuandong Tian}, \bibinfo{person}{Igor Fedorov}, \bibinfo{person}{Yunyang Xiong}, \bibinfo{person}{Ernie Chang}, \bibinfo{person}{Yangyang Shi}, \bibinfo{person}{Raghuraman Krishnamoorthi}, \bibinfo{person}{Liangzhen Lai}, {and} \bibinfo{person}{Vikas Chandra}.} \bibinfo{year}{2024}\natexlab{}.
\newblock \showarticletitle{{MobileLLM}: Optimizing sub-billion parameter language models for on-device use cases}. In \bibinfo{booktitle}{\emph{Proc. 41st Int. Conf. Mach. Learn. (ICML)}} \emph{(\bibinfo{series}{Proceedings of Machine Learning Research}, Vol.~\bibinfo{volume}{235})}. \bibinfo{pages}{32431--32454}.
\newblock
\urldef\tempurl%
\url{https://proceedings.mlr.press/v235/liu24ce.html}
\showURL{%
\tempurl}


\bibitem[Mo et~al\mbox{.}(2020)]%
        {darknetz}
\bibfield{author}{\bibinfo{person}{Fan Mo}, \bibinfo{person}{Ali~Shahin Shamsabadi}, \bibinfo{person}{Kleomenis Katevas}, \bibinfo{person}{Soteris Demetriou}, \bibinfo{person}{Ilias Leontiadis}, \bibinfo{person}{Andrea Cavallaro}, {and} \bibinfo{person}{Hamed Haddadi}.} \bibinfo{year}{2020}\natexlab{}.
\newblock \showarticletitle{{DarkneTZ}: Towards model privacy at the edge using trusted execution environments}. In \bibinfo{booktitle}{\emph{Proc. 18th Int. Conf. Mobile Syst., Appl., Services (MobiSys)}}. \bibinfo{pages}{161--174}.
\newblock
\href{https://doi.org/10.1145/3386901.3388946}{doi:\nolinkurl{10.1145/3386901.3388946}}


\bibitem[Nayan et~al\mbox{.}(2024)]%
        {sok}
\bibfield{author}{\bibinfo{person}{Tushar Nayan}, \bibinfo{person}{Qiming Guo}, \bibinfo{person}{Mohammed~Al Duniawi}, \bibinfo{person}{Marcus Botacin}, \bibinfo{person}{Selcuk Uluagac}, {and} \bibinfo{person}{Ruimin Sun}.} \bibinfo{year}{2024}\natexlab{}.
\newblock \showarticletitle{{SoK}: All you need to know about on-device {ML} model extraction---The gap between research and practice}. In \bibinfo{booktitle}{\emph{Proc. 33rd USENIX Security Symp.}} \bibinfo{pages}{5233--5250}.
\newblock
\urldef\tempurl%
\url{https://www.usenix.org/conference/usenixsecurity24/presentation/nayan}
\showURL{%
\tempurl}


\bibitem[Orekondy et~al\mbox{.}(2019)]%
        {knockoff}
\bibfield{author}{\bibinfo{person}{Tribhuvanesh Orekondy}, \bibinfo{person}{Bernt Schiele}, {and} \bibinfo{person}{Mario Fritz}.} \bibinfo{year}{2019}\natexlab{}.
\newblock \showarticletitle{Knockoff nets: Stealing functionality of black-box models}. In \bibinfo{booktitle}{\emph{Proc. IEEE/CVF Conf. Comput. Vis. Pattern Recognit. (CVPR)}}. \bibinfo{pages}{4949--4958}.
\newblock
\href{https://doi.org/10.1109/cvpr.2019.00509}{doi:\nolinkurl{10.1109/cvpr.2019.00509}}


\bibitem[Pinto and Santos(2019)]%
        {trustzone}
\bibfield{author}{\bibinfo{person}{Sandro Pinto} {and} \bibinfo{person}{Nuno Santos}.} \bibinfo{year}{2019}\natexlab{}.
\newblock \showarticletitle{Demystifying {Arm TrustZone}: A comprehensive survey}.
\newblock \bibinfo{journal}{\emph{ACM Comput. Surv.}} \bibinfo{volume}{51}, \bibinfo{number}{6} (\bibinfo{year}{2019}), \bibinfo{pages}{1--36}.
\newblock
\href{https://doi.org/10.1145/3291047}{doi:\nolinkurl{10.1145/3291047}}


\bibitem[{Qwen} et~al\mbox{.}(2024)]%
        {qwen}
\bibfield{author}{\bibinfo{person}{{Qwen}}, \bibinfo{person}{An Yang}, \bibinfo{person}{Baosong Yang}, \bibinfo{person}{Beichen Zhang}, \bibinfo{person}{Binyuan Hui}, \bibinfo{person}{Bo Zheng}, \bibinfo{person}{Bowen Yu}, \bibinfo{person}{Chengyuan Li}, \bibinfo{person}{Dayiheng Liu}, \bibinfo{person}{Fei Huang}, \bibinfo{person}{Haoran Wei}, \bibinfo{person}{Huan Lin}, \bibinfo{person}{Jian Yang}, \bibinfo{person}{Jianhong Tu}, \bibinfo{person}{Jianwei Zhang}, \bibinfo{person}{Jianxin Yang}, \bibinfo{person}{Jiaxi Yang}, \bibinfo{person}{Jingren Zhou}, \bibinfo{person}{Junyang Lin}, \bibinfo{person}{Kai Dang}, \bibinfo{person}{Keming Lu}, \bibinfo{person}{Keqin Bao}, \bibinfo{person}{Kexin Yang}, \bibinfo{person}{Le Yu}, \bibinfo{person}{Mei Li}, \bibinfo{person}{Mingfeng Xue}, \bibinfo{person}{Pei Zhang}, \bibinfo{person}{Qin Zhu}, \bibinfo{person}{Rui Men}, \bibinfo{person}{Runji Lin}, \bibinfo{person}{Tianhao Li}, \bibinfo{person}{Tingyu Xia}, \bibinfo{person}{Xingzhang Ren}, \bibinfo{person}{Xuancheng Ren}, \bibinfo{person}{Yang Fan}, \bibinfo{person}{Yang Su}, \bibinfo{person}{Yichang Zhang}, \bibinfo{person}{Yu Wan}, \bibinfo{person}{Yuqiong Liu}, \bibinfo{person}{Zeyu Cui}, \bibinfo{person}{Zhenru Zhang}, {and} \bibinfo{person}{Zihan Qiu}.} \bibinfo{year}{2024}\natexlab{}.
\newblock \bibinfo{title}{{Qwen2.5} technical report}.
\newblock
\showeprint[arxiv]{2412.15115v1}
\urldef\tempurl%
\url{https://arxiv.org/abs/2412.15115v1}
\showURL{%
\tempurl}


\bibitem[Rakin et~al\mbox{.}(2022)]%
        {deepsteal}
\bibfield{author}{\bibinfo{person}{Adnan~Siraj Rakin}, \bibinfo{person}{Md~Hafizul~Islam Chowdhuryy}, \bibinfo{person}{Fan Yao}, {and} \bibinfo{person}{Deliang Fan}.} \bibinfo{year}{2022}\natexlab{}.
\newblock \showarticletitle{{DeepSteal}: Advanced model extractions leveraging efficient weight stealing in memories}. In \bibinfo{booktitle}{\emph{Proc. IEEE Symp. Security Privacy (SP)}}. \bibinfo{pages}{1157--1174}.
\newblock
\href{https://doi.org/10.1109/sp46214.2022.9833743}{doi:\nolinkurl{10.1109/sp46214.2022.9833743}}


\bibitem[Shen et~al\mbox{.}(2022)]%
        {soter}
\bibfield{author}{\bibinfo{person}{Tianxiang Shen}, \bibinfo{person}{Ji Qi}, \bibinfo{person}{Jianyu Jiang}, \bibinfo{person}{Xian Wang}, \bibinfo{person}{Siyuan Wen}, \bibinfo{person}{Xusheng Chen}, \bibinfo{person}{Shixiong Zhao}, \bibinfo{person}{Sen Wang}, \bibinfo{person}{Li Chen}, \bibinfo{person}{Xiapu Luo}, \bibinfo{person}{Fengwei Zhang}, {and} \bibinfo{person}{Heming Cui}.} \bibinfo{year}{2022}\natexlab{}.
\newblock \showarticletitle{{SOTER}: Guarding black-box inference for general neural networks at the edge}. In \bibinfo{booktitle}{\emph{Proc. USENIX Annu. Tech. Conf. (ATC)}}. \bibinfo{pages}{723--738}.
\newblock
\urldef\tempurl%
\url{https://www.usenix.org/conference/atc22/presentation/shen}
\showURL{%
\tempurl}


\bibitem[Socher et~al\mbox{.}(2013)]%
        {sst2}
\bibfield{author}{\bibinfo{person}{Richard Socher}, \bibinfo{person}{Alex Perelygin}, \bibinfo{person}{Jean Wu}, \bibinfo{person}{Jason Chuang}, \bibinfo{person}{Christopher~D. Manning}, \bibinfo{person}{Andrew~Y. Ng}, {and} \bibinfo{person}{Christopher Potts}.} \bibinfo{year}{2013}\natexlab{}.
\newblock \showarticletitle{Recursive deep models for semantic compositionality over a sentiment treebank}. In \bibinfo{booktitle}{\emph{Proc. Conf. Empirical Methods Natural Lang. Process. (EMNLP)}}. \bibinfo{pages}{1631--1642}.
\newblock
\urldef\tempurl%
\url{https://aclanthology.org/D13-1170/}
\showURL{%
\tempurl}


\bibitem[Spielman et~al\mbox{.}(2012)]%
        {spielman}
\bibfield{author}{\bibinfo{person}{Daniel~A. Spielman}, \bibinfo{person}{Huan Wang}, {and} \bibinfo{person}{John Wright}.} \bibinfo{year}{2012}\natexlab{}.
\newblock \showarticletitle{Exact recovery of sparsely-used dictionaries}. In \bibinfo{booktitle}{\emph{Proc. 25th Annu. Conf. Learn. Theory (COLT)}} \emph{(\bibinfo{series}{JMLR Workshop and Conference Proceedings}, Vol.~\bibinfo{volume}{23})}. \bibinfo{pages}{37.1--37.18}.
\newblock
\urldef\tempurl%
\url{https://proceedings.mlr.press/v23/spielman12.html}
\showURL{%
\tempurl}


\bibitem[Sridhara et~al\mbox{.}(2024)]%
        {acai}
\bibfield{author}{\bibinfo{person}{Supraja Sridhara}, \bibinfo{person}{Andrin Bertschi}, \bibinfo{person}{Benedict Schl{\"u}ter}, \bibinfo{person}{Mark Kuhne}, \bibinfo{person}{Fabio Aliberti}, {and} \bibinfo{person}{Shweta Shinde}.} \bibinfo{year}{2024}\natexlab{}.
\newblock \showarticletitle{{ACAI}: Protecting accelerator execution with {Arm Confidential Computing Architecture}}. In \bibinfo{booktitle}{\emph{Proc. 33rd USENIX Security Symp.}} \bibinfo{pages}{3423--3440}.
\newblock
\urldef\tempurl%
\url{https://www.usenix.org/conference/usenixsecurity24/presentation/sridhara}
\showURL{%
\tempurl}


\bibitem[Sun et~al\mbox{.}(2025)]%
        {tsqp}
\bibfield{author}{\bibinfo{person}{Yu Sun}, \bibinfo{person}{Gaojian Xiong}, \bibinfo{person}{Jianhua Liu}, \bibinfo{person}{Zheng Liu}, {and} \bibinfo{person}{Jian Cui}.} \bibinfo{year}{2025}\natexlab{}.
\newblock \showarticletitle{{TSQP}: Safeguarding real-time inference for quantization neural networks on edge devices}. In \bibinfo{booktitle}{\emph{Proc. IEEE Symp. Security Privacy (SP)}}. \bibinfo{pages}{2114--2132}.
\newblock
\href{https://doi.org/10.1109/sp61157.2025.00001}{doi:\nolinkurl{10.1109/sp61157.2025.00001}}


\bibitem[Sun et~al\mbox{.}(2023)]%
        {shadownet}
\bibfield{author}{\bibinfo{person}{Zhichuang Sun}, \bibinfo{person}{Ruimin Sun}, \bibinfo{person}{Changming Liu}, \bibinfo{person}{Amrita~Roy Chowdhury}, \bibinfo{person}{Long Lu}, {and} \bibinfo{person}{Somesh Jha}.} \bibinfo{year}{2023}\natexlab{}.
\newblock \showarticletitle{{ShadowNet}: A secure and efficient on-device model inference system for convolutional neural networks}. In \bibinfo{booktitle}{\emph{Proc. IEEE Symp. Security Privacy (SP)}}. \bibinfo{pages}{1596--1612}.
\newblock
\href{https://doi.org/10.1109/sp46215.2023.10179382}{doi:\nolinkurl{10.1109/sp46215.2023.10179382}}


\bibitem[Touvron et~al\mbox{.}(2023)]%
        {llama}
\bibfield{author}{\bibinfo{person}{Hugo Touvron}, \bibinfo{person}{Thibaut Lavril}, \bibinfo{person}{Gautier Izacard}, \bibinfo{person}{Xavier Martinet}, \bibinfo{person}{Marie-Anne Lachaux}, \bibinfo{person}{Timoth{\'e}e Lacroix}, \bibinfo{person}{Baptiste Rozi{\`e}re}, \bibinfo{person}{Naman Goyal}, \bibinfo{person}{Eric Hambro}, \bibinfo{person}{Faisal Azhar}, \bibinfo{person}{Aurelien Rodriguez}, \bibinfo{person}{Armand Joulin}, \bibinfo{person}{Edouard Grave}, {and} \bibinfo{person}{Guillaume Lample}.} \bibinfo{year}{2023}\natexlab{}.
\newblock \bibinfo{title}{{LLaMA}: Open and efficient foundation language models}.
\newblock
\showeprint[arxiv]{2302.13971}
\urldef\tempurl%
\url{https://arxiv.org/abs/2302.13971}
\showURL{%
\tempurl}


\bibitem[Tram{\`e}r and Boneh(2019)]%
        {slalom}
\bibfield{author}{\bibinfo{person}{Florian Tram{\`e}r} {and} \bibinfo{person}{Dan Boneh}.} \bibinfo{year}{2019}\natexlab{}.
\newblock \showarticletitle{{Slalom}: Fast, verifiable and private execution of neural networks in trusted hardware}. In \bibinfo{booktitle}{\emph{Proc. 7th Int. Conf. Learn. Represent. (ICLR)}}.
\newblock
\urldef\tempurl%
\url{https://arxiv.org/abs/1806.03287}
\showURL{%
\tempurl}


\bibitem[Tram{\`e}r et~al\mbox{.}(2016)]%
        {tramer}
\bibfield{author}{\bibinfo{person}{Florian Tram{\`e}r}, \bibinfo{person}{Fan Zhang}, \bibinfo{person}{Ari Juels}, \bibinfo{person}{Michael~K. Reiter}, {and} \bibinfo{person}{Thomas Ristenpart}.} \bibinfo{year}{2016}\natexlab{}.
\newblock \showarticletitle{Stealing machine learning models via prediction {APIs}}. In \bibinfo{booktitle}{\emph{Proc. 25th USENIX Security Symp.}} \bibinfo{pages}{601--618}.
\newblock
\urldef\tempurl%
\url{https://www.usenix.org/conference/usenixsecurity16/technical-sessions/presentation/tramer}
\showURL{%
\tempurl}


\bibitem[Vaswani et~al\mbox{.}(2017)]%
        {attention}
\bibfield{author}{\bibinfo{person}{Ashish Vaswani}, \bibinfo{person}{Noam Shazeer}, \bibinfo{person}{Niki Parmar}, \bibinfo{person}{Jakob Uszkoreit}, \bibinfo{person}{Llion Jones}, \bibinfo{person}{Aidan~N. Gomez}, \bibinfo{person}{{\L}ukasz Kaiser}, {and} \bibinfo{person}{Illia Polosukhin}.} \bibinfo{year}{2017}\natexlab{}.
\newblock \showarticletitle{Attention is all you need}. In \bibinfo{booktitle}{\emph{Adv. Neural Inf. Process. Syst.}}, Vol.~\bibinfo{volume}{30}. \bibinfo{pages}{5998--6008}.
\newblock
\urldef\tempurl%
\url{https://papers.nips.cc/paper_files/paper/2017/hash/3f5ee243547dee91fbd053c1c4a845aa-Abstract.html}
\showURL{%
\tempurl}


\bibitem[Volos et~al\mbox{.}(2018)]%
        {graviton}
\bibfield{author}{\bibinfo{person}{Stavros Volos}, \bibinfo{person}{Kapil Vaswani}, {and} \bibinfo{person}{Rodrigo Bruno}.} \bibinfo{year}{2018}\natexlab{}.
\newblock \showarticletitle{{Graviton}: Trusted execution environments on {GPUs}}. In \bibinfo{booktitle}{\emph{Proc. 13th USENIX Symp. Operating Syst. Design Implementation (OSDI)}}. \bibinfo{pages}{681--696}.
\newblock
\urldef\tempurl%
\url{https://www.usenix.org/conference/osdi18/presentation/volos}
\showURL{%
\tempurl}


\bibitem[Wang et~al\mbox{.}(2025)]%
        {arrowmatch}
\bibfield{author}{\bibinfo{person}{Pengli Wang}, \bibinfo{person}{Bingyou Dong}, \bibinfo{person}{Yifeng Cai}, \bibinfo{person}{Zheng Zhang}, \bibinfo{person}{Junlin Liu}, \bibinfo{person}{Huanran Xue}, \bibinfo{person}{Ye Wu}, \bibinfo{person}{Yao Zhang}, {and} \bibinfo{person}{Ziqi Zhang}.} \bibinfo{year}{2025}\natexlab{}.
\newblock \showarticletitle{Game of arrows: On the (in-)security of weight obfuscation for on-device {TEE}-shielded {LLM} partition algorithms}. In \bibinfo{booktitle}{\emph{Proc. 34th USENIX Security Symp.}} \bibinfo{pages}{279--298}.
\newblock
\urldef\tempurl%
\url{https://www.usenix.org/conference/usenixsecurity25/presentation/wang-pengli}
\showURL{%
\tempurl}


\bibitem[Wang et~al\mbox{.}(2026)]%
        {bishield}
\bibfield{author}{\bibinfo{person}{Zhiyuan Wang}, \bibinfo{person}{Yuezhi Zhou}, \bibinfo{person}{Ziqi Zhang}, \bibinfo{person}{Zhu Zhang}, \bibinfo{person}{Zhixing Tan}, {and} \bibinfo{person}{Yongheng Deng}.} \bibinfo{year}{2026}\natexlab{}.
\newblock \bibinfo{title}{{BiShield-TEE}: On the (in-)security of unilateral weight obfuscation in on-device {TEE}-shielded {LLM} partition}.
\newblock
\showeprint[arxiv]{2610.21565v2}
\urldef\tempurl%
\url{https://arxiv.org/abs/2610.21565v2}
\showURL{%
\tempurl}


\bibitem[Xiong et~al\mbox{.}(2025)]%
        {loro}
\bibfield{author}{\bibinfo{person}{Gaojian Xiong}, \bibinfo{person}{Yu Sun}, \bibinfo{person}{Jianhua Liu}, \bibinfo{person}{Jian Cui}, {and} \bibinfo{person}{Jianwei Liu}.} \bibinfo{year}{2025}\natexlab{}.
\newblock \showarticletitle{{LoRO}: Real-time on-device secure inference for {LLMs} via {TEE}-based low rank obfuscation}. In \bibinfo{booktitle}{\emph{Adv. Neural Inf. Process. Syst.}}, Vol.~\bibinfo{volume}{38}. \bibinfo{pages}{19240--19264}.
\newblock
\href{https://doi.org/10.52202/085713-0645}{doi:\nolinkurl{10.52202/085713-0645}}


\bibitem[Yuan et~al\mbox{.}(2024)]%
        {hypertheft}
\bibfield{author}{\bibinfo{person}{Yuanyuan Yuan}, \bibinfo{person}{Zhibo Liu}, \bibinfo{person}{Sen Deng}, \bibinfo{person}{Yanzuo Chen}, \bibinfo{person}{Shuai Wang}, \bibinfo{person}{Yinqian Zhang}, {and} \bibinfo{person}{Zhendong Su}.} \bibinfo{year}{2024}\natexlab{}.
\newblock \showarticletitle{{HyperTheft}: Thieving model weights from {TEE}-shielded neural networks via ciphertext side channels}. In \bibinfo{booktitle}{\emph{Proc. ACM SIGSAC Conf. Comput. Commun. Secur. (CCS)}}. \bibinfo{pages}{4346--4360}.
\newblock
\href{https://doi.org/10.1145/3658644.3690317}{doi:\nolinkurl{10.1145/3658644.3690317}}


\bibitem[Yuan et~al\mbox{.}(2025)]%
        {ciphersteal}
\bibfield{author}{\bibinfo{person}{Yuanyuan Yuan}, \bibinfo{person}{Zhibo Liu}, \bibinfo{person}{Sen Deng}, \bibinfo{person}{Yanzuo Chen}, \bibinfo{person}{Shuai Wang}, \bibinfo{person}{Yinqian Zhang}, {and} \bibinfo{person}{Zhendong Su}.} \bibinfo{year}{2025}\natexlab{}.
\newblock \showarticletitle{{CipherSteal}: Stealing input data from {TEE}-shielded neural networks with ciphertext side channels}. In \bibinfo{booktitle}{\emph{Proc. IEEE Symp. Security Privacy (SP)}}. \bibinfo{pages}{4136--4154}.
\newblock
\href{https://doi.org/10.1109/sp61157.2025.00079}{doi:\nolinkurl{10.1109/sp61157.2025.00079}}


\bibitem[Zhang et~al\mbox{.}(2026)]%
        {beyond}
\bibfield{author}{\bibinfo{person}{Menghui Zhang}, \bibinfo{person}{Aoying Zheng}, \bibinfo{person}{Guoxiao Liu}, \bibinfo{person}{Zizhuang Deng}, \bibinfo{person}{Jiejing Wen}, \bibinfo{person}{Jincheng Zhuang}, {and} \bibinfo{person}{Ran Tao}.} \bibinfo{year}{2026}\natexlab{}.
\newblock \bibinfo{title}{Beyond vector hiding: Breaking and mitigating shared-direction weight obfuscation in {TEE}-offloaded large language models}.
\newblock
\showeprint[arxiv]{2608.26651v1}
\urldef\tempurl%
\url{https://arxiv.org/abs/2608.26651v1}
\showURL{%
\tempurl}


\bibitem[Zhang et~al\mbox{.}(2024a)]%
        {noprivacy}
\bibfield{author}{\bibinfo{person}{Ziqi Zhang}, \bibinfo{person}{Chen Gong}, \bibinfo{person}{Yifeng Cai}, \bibinfo{person}{Yuanyuan Yuan}, \bibinfo{person}{Bingyan Liu}, \bibinfo{person}{Ding Li}, \bibinfo{person}{Yao Guo}, {and} \bibinfo{person}{Xiangqun Chen}.} \bibinfo{year}{2024}\natexlab{a}.
\newblock \showarticletitle{No privacy left outside: On the (in-)security of {TEE}-shielded {DNN} partition for on-device {ML}}. In \bibinfo{booktitle}{\emph{Proc. IEEE Symp. Security Privacy (SP)}}. \bibinfo{pages}{3327--3345}.
\newblock
\href{https://doi.org/10.1109/sp54263.2024.00052}{doi:\nolinkurl{10.1109/sp54263.2024.00052}}


\bibitem[Zhang et~al\mbox{.}(2024b)]%
        {groupcover}
\bibfield{author}{\bibinfo{person}{Zheng Zhang}, \bibinfo{person}{Na Wang}, \bibinfo{person}{Ziqi Zhang}, \bibinfo{person}{Yao Zhang}, \bibinfo{person}{Tianyi Zhang}, \bibinfo{person}{Jianwei Liu}, {and} \bibinfo{person}{Ye Wu}.} \bibinfo{year}{2024}\natexlab{b}.
\newblock \showarticletitle{{GroupCover}: A secure, efficient and scalable inference framework for on-device model protection based on {TEEs}}. In \bibinfo{booktitle}{\emph{Proc. 41st Int. Conf. Mach. Learn. (ICML)}} \emph{(\bibinfo{series}{Proceedings of Machine Learning Research}, Vol.~\bibinfo{volume}{235})}. \bibinfo{pages}{59992--60003}.
\newblock
\urldef\tempurl%
\url{https://proceedings.mlr.press/v235/zhang24bn.html}
\showURL{%
\tempurl}


\bibitem[Zhou et~al\mbox{.}(2026)]%
        {boundary}
\bibfield{author}{\bibinfo{person}{Hanyi Zhou}, \bibinfo{person}{Chenyang Li}, \bibinfo{person}{Yuanzhe Pang}, \bibinfo{person}{Ke Xu}, \bibinfo{person}{Mingwei Xu}, {and} \bibinfo{person}{Zhuotao Liu}.} \bibinfo{year}{2026}\natexlab{}.
\newblock \showarticletitle{Understanding the security boundary of obfuscation-based on-device {LLM} protection}. In \bibinfo{booktitle}{\emph{Proc. ACM SIGSAC Conf. Comput. Commun. Secur. (CCS)}}.
\newblock
\href{https://doi.org/10.1145/3830454.3846712}{doi:\nolinkurl{10.1145/3830454.3846712}}


\bibitem[Zhou et~al\mbox{.}(2023)]%
        {nnsplitter}
\bibfield{author}{\bibinfo{person}{Tong Zhou}, \bibinfo{person}{Yukui Luo}, \bibinfo{person}{Shaolei Ren}, {and} \bibinfo{person}{Xiaolin Xu}.} \bibinfo{year}{2023}\natexlab{}.
\newblock \showarticletitle{{NNSplitter}: An active defense solution for {DNN} model via automated weight obfuscation}. In \bibinfo{booktitle}{\emph{Proc. 40th Int. Conf. Mach. Learn. (ICML)}} \emph{(\bibinfo{series}{Proceedings of Machine Learning Research}, Vol.~\bibinfo{volume}{202})}. \bibinfo{pages}{42614--42624}.
\newblock
\urldef\tempurl%
\url{https://proceedings.mlr.press/v202/zhou23h.html}
\showURL{%
\tempurl}


\bibitem[Zhu et~al\mbox{.}(2021)]%
        {hermes}
\bibfield{author}{\bibinfo{person}{Yuankun Zhu}, \bibinfo{person}{Yueqiang Cheng}, \bibinfo{person}{Husheng Zhou}, {and} \bibinfo{person}{Yantao Lu}.} \bibinfo{year}{2021}\natexlab{}.
\newblock \showarticletitle{{Hermes} attack: Steal {DNN} models with lossless inference accuracy}. In \bibinfo{booktitle}{\emph{Proc. 30th USENIX Security Symp.}} \bibinfo{pages}{1973--1988}.
\newblock
\urldef\tempurl%
\url{https://www.usenix.org/conference/usenixsecurity21/presentation/zhu}
\showURL{%
\tempurl}


\end{thebibliography}

\pdfbookmark[1]{Generative AI Usage}{sec.generative-ai-usage}
\section*{Generative AI Usage}
Generative AI assisted with drafting and revising manuscript text, organizing
sections, and editing figures and tables. It also assisted with checks of
reported statistics against supplied records and with LaTeX compilation.

\appendix

\section{Ethical Considerations}
\label{app:ethics}

\textbf{Experimental safety and data provenance.}
All experiments in this study were conducted locally in isolated simulation using
publicly released open-weight checkpoints from HuggingFace (\path{bert-base-uncased},
\path{textattack/bert-base-uncased-SST-2}, \path{textattack/bert-base-uncased-QNLI},
\path{Qwen/Qwen2.5-0.5B-Instruct}, \path{LahiruWije/Qwen2.5-0.5B-Instruct-GPRO-GSM8K},
\path{Qwen/Qwen2.5-1.5B}, and \path{YWZBrandon/openai-gsm8k_Qwen-Qwen2.5-1.5B_full_sft_2e-6})
and standard public benchmarks (SST-2, QNLI, and GSM8K). No live commercial
services, proprietary deployments, human subjects, or private user data were
queried or accessed at any point.

\textbf{Dual-use assessment.}
The findings concern deployments in which a host can inspect accelerator
memory or TEE boundary traffic. They can inform decisions about isolation
and replay policies, and they present a risk when those interfaces protect
private models. The local evaluation uses public checkpoints and benchmarks.
The defensive implications are discussed in \S\ref{sec:defense}.

\section{Open Science}
\label{app:openscience}

\textbf{Source available.}
The artifact includes SOP-VarPro, \sysbs{}, $\sysox{}$, \sysbc{}, and blind
recovery source, BERT and Qwen evaluation code, and audit scripts. The
November~26, 2026 manifest lists public checkpoints and datasets.
Anonymous reviewer access remains unconfirmed.

\begin{table}[ht]
\centering
\caption{Saved evidence and limits by result family. Table references use the
present manuscript.}
\label{tab:artifact-evidence}
\footnotesize
\begin{tabularx}{\columnwidth}{@{}>{\raggedright\arraybackslash}p{.31\columnwidth}X@{}}
\toprule
Result & Available evidence and current limits \\
\midrule
Qwen (Table~\ref{tab:qwen_eval}b, Figure~\ref{fig:results})
& ChatML responses and question IDs support paired greedy statistics.
Teacher-forced token and KL results are aggregate. \\
Noisy and quantized (Table~\ref{tab:noisy_blind})
& Shared trial IDs and B/O scores support counts and median Gram errors
for the published cohort. \\
Layer, weight, and surrogate (Tables~\ref{tab:core_comparison},
\ref{tab:qwen_eval}a, \ref{tab:surrogate_comp}--\ref{tab:bishield_family})
& Saved weight summaries, $72$ BiShield tensor records, and BERT seed
records. PP, SL, and LS/JIO seed vectors are unavailable. \\
Boundary and replay (Tables~\ref{tab:multilayer}, \ref{tab:newquery},
and \ref{tab:pure_blind})
& Saved evaluation records, a $650$-trial historical summary, and
$140$ width-extension trial records. The original noiseless ledger was
not retained. \\
\bottomrule
\end{tabularx}
\end{table}

\textbf{Saved results audited.}
SHA-256 checks verify file identity. Table~\ref{tab:artifact-evidence} maps
the current results to the ChatML, blind-replay, weight, and seed records
used for saved-output checks.

\textbf{End-to-end reproduction.}
Full-model reruns still require independent verification. Weights and
intermediate tensors are excluded. The manifest distinguishes a macOS
arm64 audit, Windows CPU robustness, and BERT fine-tuning on an RTX~4080.

\par\textbf{Reported mean blind-recovery times.}
Ranges span configurations. Trial timings are retained for the width
extension only. Peak-memory measurements are unavailable.

{\centering\footnotesize
\setlength{\tabcolsep}{3pt}
\begin{tabular}{@{}lrrrrr@{}}
\toprule
Width $n$ & $16$ & $32$ & $48$ & $64$ & $128$ \\
\midrule
Time (s) & 0.02--0.03 & 0.11--0.15 & 0.43 & 1.24--1.57 & 17.07--21.45 \\
\bottomrule
\end{tabular}\par}

\par
\textbf{CPU software traces.}
The archived harness and traces cover \codeid{torch.nn.Linear(128,128)}.
The released grid gives output error $7.72\times10^{-15}$, $100\%$ key
and $96.58\%$ update recovery, and dictionary rank $16$ with a persistence
alert. The $16$-column continuous trace gives Gram error $8.86\times10^{-16}$.
Hardware visibility and isolation remain unverified.

\begin{table}[ht]
\centering
\caption{Input provenance. $W_{\mathrm{obf}}$ and $A_t$ are modeled host
views. The aligned quantities and local reference belong to the conditional
boundary simulation (\S\ref{sec:discussion-boundary}).}
\label{tab:observation-provenance}
\footnotesize
\begin{tabularx}{\columnwidth}{@{}lX@{}}
\toprule
Quantity & Definition and verification status \\
\midrule
$W_{\mathrm{obf}}$ & Obfuscated weights in the host model. \\
$A_t$ & Mixed activations in epoch $t$; the replay model assumes a fixed
batch and row correspondence. \\
$U$ & Aligned sub-layer input; raw host representation unverified. \\
$AO$ & Aligned attention output before projection by $W_o$; raw visibility
and remaining mixing unverified. \\
$R$ & Aligned first LayerNorm output; raw source and remaining mixing
unverified. \\
$G$ & Aligned GELU output; host visibility and alignment remain unverified
after butterfly-mask cancellation. \\
$U'$ & Aligned second LayerNorm output; raw visibility and remaining
mixing unverified. \\
$X_{\mathrm{anchor}}^{(\ell)}$ & Derived local reference for layer $\ell$;
provenance of its aligned inputs unverified. \\
$W,X,M_t$ & Private values used for scoring; their exclusion from alignment
and recovery inputs has not been independently verified. \\
\bottomrule
\end{tabularx}
\end{table}

\textbf{Metadata checks.}
\path{teelearn_defense} checks declared placement and flags missing or
reused mask IDs on repeated batches. It summarizes saved errors and
agreement counts. Common $X$, row alignment, mask randomness, record
provenance and completeness, replay prevention, and isolation remain
unverified by these metadata checks.

\section{Cross-Model Weight and Generative Tables}
\label{app:qwen}
Table~\ref{tab:qwen_eval}a reports full-model weight results for BERT-Base
and Qwen2.5-0.5B and a five-layer weight study for Qwen2.5-1.5B.
Table~\ref{tab:qwen_eval}b reports Qwen2.5-0.5B native ChatML evaluation on GSM8K
with parent vs.\ non-parent checkpoint controls (panel~b; \S\ref{sec:eval_end2end}).

\begin{table*}[t]
\centering
\caption{Weight reconstruction and GSM8K functional evaluation.
(a)~Released integer-grid $\sysox{}$ and \sysbs{} on the public parent
checkpoints: full BERT-Base and Qwen2.5-0.5B, and a $5$-layer/$35$-tensor
Qwen2.5-1.5B subset. (b)~Qwen2.5-0.5B under native ChatML: teacher forcing
on $200$ problems and greedy generation on $256$ problems with a
$256$-token cap, including non-parent controls.}
\label{tab:qwen_eval}
\scriptsize
\begin{minipage}[t]{\textwidth}
\centering
\setlength\tabcolsep{4pt}
\textbf{(a) Weight-side recovery across BERT and Qwen2.5}\\[1pt]
\begin{tabular}{@{}lrrrrrl@{}}
\toprule
& & \multicolumn{2}{c}{Mean $\mathrm{relW}$} & \multicolumn{2}{c}{Update-energy recovery (\%)} & \\
\cmidrule(lr){3-4}\cmidrule(lr){5-6}
Model / scheme & Tens. & Public $\Wpre$ & Recovered & Mean & Median & Keys/guard$^\dagger$ \\
\midrule
SST-2 $\sysox{}$ (rel.) & $72$ & $.01877$ & $\mathbf{.00336}$ & $\mathbf{96.56\%}$ & $\mathbf{97.12\%}$ & $68/72$ exact \\
QNLI $\sysox{}$ (rel.) & $72$ & $.02403$ & $\mathbf{.00434}$ & $\mathbf{96.33\%}$ & $\mathbf{97.18\%}$ & $67/72$ exact \\
\midrule
0.5B-Inst $\sysox{}$ (rel.) & $168$ & $.08643$ & $\mathbf{.03398}$ & $\mathbf{83.97\%}$ & $\mathbf{86.27\%}$ & $153/168$ exact \\
0.5B-Inst \sysbs{}$^\ddagger$ & $168$ & $.08643$ & $\mathbf{.01439}$ & $\mathbf{94.74\%}$ & $\mathbf{98.85\%}$ & $g{=}.15$ ($5/168$) \\
\midrule
1.5B $\sysox{}$ (rel.) & $35$ & $.00394$ & $\mathbf{.00062}$ & $\mathbf{97.31\%}$ & $\mathbf{98.00\%}$ & $33/35$ exact \\
1.5B \sysbs{} & $35$ & $.00394$ & $\mathbf{.00099}$ & $\mathbf{86.65\%}$ & $\mathbf{97.93\%}$ & $g{=}.05$ ($1/35$) \\
\bottomrule
\end{tabular}
\end{minipage}\par\medskip
\begin{minipage}[t]{\textwidth}
\centering
\setlength\tabcolsep{6pt}
\textbf{(b) Qwen2.5-0.5B GSM8K functional evaluation}\\[1pt]
\ccsAttackAssetF{}
\end{minipage}
\par\vspace{1pt}\raggedright\scriptsize
Panel (a): Public $\Wpre$ and Recovered are public-parent and recovered mean
$\mathrm{relW}$ (lower is better); Mean and Median are update-energy recovery
(\%, higher is better), preserving per-tensor aggregation. Exact keys count
exact block-key recovery; guard entries give the threshold $g$ and number of
tensors reverted to $\Wpre$ ($g=0.15$, $5/168$ for 0.5B; $g=0.05$, $1/35$
for the 1.5B subset).
Panel (b): token agreement and KL are teacher-forced aggregates. Greedy
agreement, solve accuracy, and cap rate are percentages recomputed from
saved generation records. Agreement requires matching non-missing
predictions. $^\ast$~For the victim, $99.6\%$ is parseable-answer coverage
($255/256$).
$^\dagger$Joint I\&O diverges to mean $\mathrm{relW}=1.3155$ on Qwen2.5-0.5B and $1.3362$ on the $20$ Qwen2.5-1.5B attention tensors.
$^\ddagger$For the $0.5$B decoder rows, Mean/Median update-energy recovery is over the $152$ tensors with $\|\Delta\|/\|\Wpre\|\ge 0.01$; the update-recovery ratio is ill-conditioned for the $16$ near-zero-$\Delta$ tensors (relW is over all $168$). On \sysbs{}, $5/168$ tensors are reverted to $\Wpre$ at $g=0.15$; Public Instruct matches all $122$ non-offloaded victim tensors to $2.98\times 10^{-8}$.
\end{table*}

\textbf{Evaluation records and uncertainty.}
The archived ChatML scorer tries the first complete \texttt{<answer>}
span, then falls back to the full response. After truncation at stop markers,
it uses the first ``answer is'' numeric match or the last number. The
comma-free normalized prediction is compared to the trimmed, comma-free
reference after the last \texttt{\#\#\#\#}. Missing predictions are incorrect.

For the saved greedy records ($256$ problems per model), absolute $95\%$ CIs
use $10{,}000$ problem-level bootstrap resamples (seed $282026$;
$2.5$th/$97.5$th percentiles). Victim solve accuracy is $90/256$ ($35.2\%$; CI
$[29.3,41.0]\%$), and parseable-answer coverage is $255/256$ ($99.6\%$; CI
$[98.8,100.0]\%$). Public Instruct has $87/256$ correct ($34.0\%$; CI
$[28.1,39.8]\%$) and $55/256$ agreement ($21.5\%$; CI $[16.4,26.6]\%$).

Matching the saved Public Instruct and victim records by problem ID shows
that both models solve $45$ problems,
the victim alone solves $45$, Public Instruct alone solves $42$, and neither
solves $124$. Public Instruct minus victim is $-1.17$ percentage points in
solve accuracy (paired bootstrap $95\%$ CI $[-8.20,+5.86]$ percentage
points, exact two-sided McNemar $p=0.8304$). The interval admits differences
in either direction. Of the $55$ Public Instruct agreement flags, $10$ are
on problems both models miss.

For the $12$ greedy variants, agreement requires matching non-missing
predictions. The victim's $255/256$ measures parseable-answer coverage.
Its only missing prediction, GSM8K row~$707$, reached the $256$-token cap
without EOS.

The \sysbs{} and $\sysox{}$ surrogates agree with the victim on $74/256$
and $81/256$, respectively. Their gains over Public Instruct are $+7.4$
and $+10.2$ percentage points ($95\%$ CIs $[+1.6,+13.3]$ and
$[+4.3,+16.4]$). Each paired draw resamples the same question IDs for
both models. Teacher-forced token and KL values remain aggregate.

\section{Notation and Metrics}
\label{app:notation}
Table~\ref{tab:notation} summarizes shared notation; proof-local symbols are defined inline.
\begin{table}[ht]
\centering
\caption{Summary of notation across Regimes~I and~II.}
\label{tab:notation}
\scriptsize
\setlength\tabcolsep{2.5pt}
\begin{tabular}{@{}l>{\raggedright\arraybackslash}p{0.57\linewidth}@{}}
\toprule
Symbol & Meaning \\
\midrule
$W = \Wpre + \Delta \in \mathbb R^{d\times n}$ & private weight, public checkpoint, fine-tuning update \\
$(\Pi, \Thetac, r, s)$, $\Keff(d,n)$ & discrete gauge, continuous manifold, rank/sparsity, key-plus-rank dimension bound \\
$M_{L,t}, M_{R,t}$ & left ($d\times d$) and right ($n\times n$) wrapper keys in $\Pi\times\Thetac$ \\
$W_{\mathrm{obf},t}$, $W_{\mathrm{in},t}$, $\widehat W$ & raw weight observation, input-demixed view, recovered weight \\
$L_t = U_{r,t}V_{r,t}^\top$, $S$ & rank-$r$ per-view mask and $s$-sparse static mask ($\rho_s=s/(dn)$) \\
$X\in\mathbb R^{m\times n}$, $A_t=XM_t$ & activation batch ($m$ tokens, $n$ channels) and epoch-$t$ view \\
$\sigma_t$, $U_{i,t}$, $U_{t,\{a,b\}}$ & epoch-$t$ matching, atom-$i$ plane, observed pair plane \\
$\vartheta_i, \Phi_{\min}, \Phi_{\mathrm{med}}$ & atom-$i$ angular drift and min/median angles (Lemma~\ref{lem:align}) \\
$\gamma_i, \eta_i$ & atom-line spectral gap and projector-sum perturbation \\
\bottomrule
\end{tabular}
\end{table}

\textbf{Activation and key errors.}
Gram error $\epsilon_{\mathrm{Gr}}$ is defined in \S\ref{sec:eval_bert}.
After aligning $\Pi_\star$ (with $r_i=\|x_i\|_2$ and projective angles),
$\epsilon_{\mathrm{act}}=\|\widehat X-X\Pi_\star^\top\|_F/\|X\|_F$,
$\epsilon_M=\|\widehat M_t-\Pi_\star M_t\|_F/\|M_t\|_F$,
$\epsilon_{\mathrm{sc}}=|\widehat r_i-r_i|/r_i$, and
$\epsilon_{\mathrm{dir}}=\sin\angle(\widehat u_i,x_i)$.

\section{Mathematical Proofs}
\label{app:proofs}

\textbf{Parameter counts for Proposition~\ref{prop:lcaw-reduction}.}
Unilateral forms $\Pi_{\mathrm{out}}(W+S+U_rV_r^\top)D\Pi_{\mathrm{in}}$
and GroupCover's right group key fit Definition~\ref{def:lcaw}, with
$\Keff=m_{\mathrm{col}}+r(d+n-r)-r_{\mathrm{ov}}$:
$m_{\mathrm{col}}\in\{d,n\}$ counts scaled/grouped coordinates and
$r_{\mathrm{ov}}\in\{0,r\}$ removes scale--mask overlap.
\sysbs{} has $d+n-1$ diagonal parameters after
$(D_l,D_r)\mapsto(cD_l,c^{-1}D_r)$ and $d+n-2$ Householder parameters,
totaling $2(d+n)-3$; its coupled rank-$2$ residual adds none.
Bilateral $\sysox{}$ has $d+n$ block and $2(d+n-2)$ mask parameters,
totaling $3(d+n)-4$, or $m_{\mathrm{col}}+2(d+n-2)$ after input demixing.

\begin{proof}[Proof of Theorem~\ref{th:unified-sdp}]
Let $\mathcal V_{=r}$ be the manifold of rank-$r$ masks and
$\mathcal V_\Omega$ the linear space of matrices supported on $\Omega$.
At the true parameter $p_\star$, set $W_S=W+S^\star$ and differentiate
the reconstruction map using $A_L=\dot M_L(M_L^\star)^{-1}$ and
$A_R=\dot M_R(M_R^\star)^{-1}$ to obtain
$D\Psi=A_L(W_S+L^\star)-(W_S+L^\star)A_R-\dot L-\dot S$.
For a nonzero rank-$r$ matrix $L^\star=UV^\top$,
$T_{L^\star}\mathcal V_{=r}=\{U\dot V^\top+\dot U V^\top\}$, so
$A_LL^\star-L^\star A_R$ already lies in this tangent space.
Independent variation of $\dot L$ and $\dot S$ yields
$\mathcal T_\star=\{A_LW_S-W_SA_R\}+T_{L^\star}\mathcal V_{=r}+\mathcal V_\Omega$,
where the braces range over admissible key directions. The rank tangent
has dimension $r(d+n-r)$ and the support space has dimension $s$, proving
Eq.~\eqref{eq:keff_bound}. Coupled families use the derivative restricted
to their admissible parameter variations; for $r=0$ the rank tangent is zero.

The constant-rank theorem, applied on a sufficiently small parameter
neighborhood, supplies a local embedded image through $W$, excluding other
branches. In orthonormal tangent coordinates it is a normal graph
$\psi(z)=W+Jz+q(z)$, where $J^\top J=I_K$, $q(z)\perp\mathcal T_\star$,
and $q(0)=Dq(0)=0$. Choose a chart radius $a>0$ and a curvature bound
$\|D^2q\|\le1/\mu$ with $\mu>0$. These are fixed by the local geometry;
take $\|\Delta\|_F$ sufficiently small relative to $\min(a,\mu)$.
For the objective $f(z)=\frac12\|Jz+q(z)+\Delta\|_F^2$,
the derivative at $(z,\Delta)=(0,0)$ has Hessian $I_K$.
The implicit-function theorem gives a unique nearby stationary point,
which is a strict local minimum. Since $q(z)=O(\|z\|^2/\mu)$ and
$Dq(z)=O(\|z\|/\mu)$, its stationarity equation yields
$z^\dagger=-J^\top\Delta+O(\|\Delta\|_F^2/\mu)$.
Substitution gives a remainder $O(\|\Delta\|_F^2/\mu)$, proving
Eq.~\eqref{eq:first_order_proj} for fixed $\mu$.

For the isotropic benchmark, take an independent perturbation $E$ satisfying
$\mathbb E[\operatorname{vec}(E)\operatorname{vec}(E)^\top]=\sigma^2 I_{dn}/(dn)$.
Conditioning on the fixed geometry, the ratio of expected energies is
$\mathbb E\|P_{\mathcal T_\star}E\|_F^2/\mathbb E\|E\|_F^2
=\operatorname{tr}(P_{\mathcal T_\star})/(dn)
=K/(dn)\le (\Keff+s)/(dn)$.
Section~\ref{sec:bishield-sdp} measures the projection of the actual update $\Delta$.
\end{proof}

\begin{proposition}[Gaussian marginal averaging benchmark]
\label{prop:marginal-benchmark}
As an idealized Gaussian location benchmark for averaging, observe one
column $z_t=w+\xi_t$ with independent
$\xi_t\sim\mathcal N(0,\delta^2I_d/d)$ and unrestricted $w\in\mathbb R^d$.
Then $\inf_{\widehat w}\sup_w
(\mathbb E\|\widehat w-w\|_2^2)^{1/2}=\delta/\sqrt T$.
At $\delta=0.89\|w_{\mathrm{ref}}\|_2$, minimax RMS error at most
$0.05\|w_{\mathrm{ref}}\|_2$ requires $317$ epochs.
\end{proposition}
\begin{proof}
The sample mean has squared risk $\delta^2/T$.
For a Gaussian prior $w\sim\mathcal N(0,\tau^2 I_d)$, the posterior
covariance is $(\tau^{-2}+Td/\delta^2)^{-1}I_d$.
Every estimator's maximum squared risk is at least the optimal Bayes risk
$d(\tau^{-2}+Td/\delta^2)^{-1}$. Letting $\tau\to\infty$ gives the matching
lower bound, including biased estimators. Taking square roots and
$\lceil(0.89/0.05)^2\rceil=317$ proves the claim.
\end{proof}

\begin{lemma}[Sparse representation uniq\kern0pt ueness and limitation of pairwise independence]
\label{lem:sparse}
\label{th:counter}
Under A1*, if $Xc = Xc'$ with $\|c\|_0, \|c'\|_0 \le 4$, then $c - c' \in \ker X$
has support at most $8$, so $c = c'$. By contrast, pairwise column independence (A1w)
alone is insufficient: for $X = \bigl(\begin{smallmatrix}1&0&1&1\\0&1&1&2\end{smallmatrix}\bigr)$
($\operatorname{rank}X=2, n=4$, violating A1* via $e_1+e_2-e_3\in\ker X$), every column pair is
independent, yet under matchings $(12)(34)$, $(13)(24)$, and $(14)(23)$ every
block plane equals $\mathbb{R}^2$ and $\bigcap_t U_{i,t} = \mathbb{R}^2$.
\end{lemma}

\begin{lemma}[Persistent-pair probability bound]
\label{th:persistent}
Under independent uniform perfect matchings, a pair matched in epoch~$1$ remains
matched through all $T$ epochs with probability $(n-1)^{-(T-1)}$. By a union
bound over all $n/2$ initial pairs, $\Pr[\exists\text{ persistent pair}] \le
\frac{n}{2(n-1)^{T-1}}$, which is $O(1/n)$ for $T=3$ and $O(1/n^2)$ for $T=4$.
Any persistent pair yields a two-dimensional intersection across all $T$ epochs
and is automatically flagged.
\end{lemma}

\begin{proof}[Proof of Theorem~\ref{th:base}]
For a permutation matrix $\Pi_\star$, the views obey $(X\Pi_\star^\top)(\Pi_\star M_t) = XM_t
= A_t$ with admissible keys $\Pi_\star M_t \in \mathcal{M}$. Conversely, write
$\widehat X = X\Pi_\star^\top C$ with $C = \operatorname{diag}(c_1,\dots,c_n)$.
Since $\widehat X \widehat M_t = XM_t$, $X(\Pi_\star^\top C\widehat M_t
- M_t) = 0$. Each column of $\Pi_\star^\top C\widehat M_t - M_t$ is the
difference of two $2$-sparse vectors (support size $\le 4$); by A1*
(Lemma~\ref{lem:sparse}), every column vanishes, so $\widehat M_t =
C^{-1}\Pi_\star M_t$. Membership in $\mathcal{M}$ restricts $(c_a^{-1},c_b^{-1})$
on each block to the finite candidate set of Theorem~\ref{th:blockfamily}, whose
intersection across $T\ge 2$ independent epochs is almost surely $\{1\}$.
\end{proof}

\begin{proof}[Proof of Theorem~\ref{th:blockfamily}]
For $P,Q\in\{I,J\}$, solve the entrywise equality
$Q\operatorname{diag}(\sigma_1,\sigma_2)\allowbreak
B(\alpha,\beta)\allowbreak P=\allowbreak B(\alpha',\beta')$.
The cases are indexed by $(Q,P)$:
$(I,I): (\sigma_1,\sigma_2)=(1,1)$;
$(I,J): (\sigma_1,\sigma_2)=(1/\alpha, -\alpha)$ with $|\alpha'| = |1/\alpha|
\ge 1.25 > 0.8$;
$(J,I): (\sigma_1,\sigma_2)=\allowbreak(-\beta, 1/\beta)$
with $\alpha'=\allowbreak(1+\alpha\beta)/\beta$;
and $(J,J): (\sigma_1,\sigma_2)=(\varrho, \varrho^{-1})$ with $(\alpha',\beta') =
(\beta/\varrho, \alpha\varrho)$. Equating any non-identity rational function of
epoch~$1$'s $(\alpha_1,\beta_1)$ to one of epoch~$2$'s independent
$(\alpha_2,\beta_2)$ defines a proper algebraic hypersurface of Lebesgue measure
zero.
\end{proof}

\begin{proof}[Proof of Theorem~\ref{th:exclusion}]
By Lemma~\ref{lem:sparse}, vectors of atom-support size $\le 4$ have unique
coordinates. In epoch $t$, any nonzero vector $w$ in a cross-block plane drawing
columns $u,v$ from distinct blocks $B_{t}^{(1)},B_{t}^{(2)}$ has support size $2$
or $4$, with intra-block coordinate ratios fixed to those of $u$ and $v$.
For~(i), if a family contains two cross-block epochs $t_1,t_2$, support size $2$
requires a shared block and matching parameter ratios, while support size $4$ on
$\{i,j,k,\ell\}$ requires either identical block partitions with matching ratios
$s_1=r_1, s_2=r_2$ or crossed partitions $\{i,k\},\{j,\ell\}$ forcing
$r_2 s_1 - r_1 s_2 = 0$. Because $r_1,r_2$ belong to distinct blocks in epoch
$t_1$ and $s_1,s_2$ belong to distinct blocks in epoch $t_2$, each relation
defines a proper algebraic hypersurface in the joint block parameters of
$(t_1,t_2)$, which has Lebesgue measure zero under A4. Claims~(ii)--(iv) follow
from $2$-sparse uniqueness across within-block epochs.
\end{proof}

\begin{proof}[Proof of Theorem~\ref{th:blind}]
By Theorem~\ref{th:exclusion}, $1$D intersections between epochs~$1$ and~$2$
consist almost surely of true atom lines ($\sigma_1(i)\ne\sigma_2(i)$) plus
mixed lines on shared blocks $\{i,j\}$. Because no pair is persistent across all
$T\ge 3$ epochs, Step~2 eliminates every mixed line at the first separating epoch
$t^\ast\ge 3$, while Step~3 splits each shared initial $2$D plane at $t^\ast$ by
intersecting it with the two true epoch-$t^\ast$ block planes containing $i$ and
$j$. Step~4 pins exact scales via Theorem~\ref{th:blockfamily}. Step~1 evaluates
$\binom{n}{2}^2=O(n^4)$ pair intersections in $O(n^4m)$ operations.
There are at most $n$ distinct true atom lines and four mixed lines per
shared true block, each repeated in at most $O(n)$ plane pairs. Thus the
raw $1$D list has $O(n^2)$ entries but only $O(n)$ distinct lines; there are
at most $n/2$ shared $2$D planes. Exact equality tests against retained
representatives deduplicate these lists before Step~2 in $O(n^3m)$ operations.
Steps~2--3 scan $\binom{n}{2}$ planes per epoch for $O(n)$ lines and shared
planes, including at most two repaired lines per shared plane, costing
$O(n^3Tm)$. Grouping by atom--plane incidence and the blockwise scale solves
fit within the same bound, giving the stated total.
\end{proof}

\begin{proof}[Proof of Theorem~\ref{th:stability}]
Write $U_{i,t}=\operatorname{span}(x_i,x_{\sigma_t(i)})$ and let
$E_t^{\mathrm{blk}}$ perturb its clean two-column block, whose least
singular value is $\sigma_{\min,t}^{\mathrm{blk}}$.
For $|\alpha|,|\beta|\le0.8$, $\|B\|_F^2\le5$ and $\det B=1$ give
$\sigma_{\min,t}^{\mathrm{blk}}\ge
\sigma_{\min}(X_{\{i,\sigma_t(i)\}})/\sqrt5$.
If $\|E_t^{\mathrm{blk}}\|_2<\sigma_{\min,t}^{\mathrm{blk}}$, QR
factorization of $\widehat A=A+E$ gives
$\|P_{\widehat U}-P_U\|_2=\|Q_\perp^\top E\widehat R^{-1}\|_2
\le\|E\|_2/(\sigma_{\min}(A)-\|E\|_2)$, so
$\eta_i\le\sum_t\|E_t^{\mathrm{blk}}\|_2/(\sigma_{\min,t}^{\mathrm{blk}}-\|E_t^{\mathrm{blk}}\|_2)$.
Project the two partner directions onto $x_i^\perp$ and let $\varphi_{ts}$
denote their projective angle. Every unit vector $y\perp x_i$ satisfies
$\sum_t\sin^2\angle(y,U_{i,t})\ge\tfrac12\sin^2\varphi_{ts}$, so
$\gamma_i\ge\tfrac12\max_{t\ne s}\sin^2\varphi_{ts}>0$.
The minimum eigenvalue of $\widehat H_i$ is at most $\eta_i$. Projecting its
eigenvector equation onto $x_i^\perp$ gives
$(\gamma_i-\eta_i)\sin\angle(\widehat u_i,x_i)\le\eta_i$,
which yields $\sin\angle(\widehat u_i,x_i)\le 2\eta_i/\gamma_i$ when $\eta_i<\gamma_i/2$.

For the finite collection of clean families, set
$H_{\mathcal F}=\sum_{U\in\mathcal F}(I-P_U)$,
$\delta_\ast=\min_{\ker H_{\mathcal F}=\{0\}}\lambda_1(H_{\mathcal F})$,
and $\gamma_{\mathrm{sep}}=
\min_{\dim\ker H_{\mathcal F}=1}\lambda_2(H_{\mathcal F})$.
The minima range over nonempty classes and are positive. Suppose each
family has projector-sum perturbation at most
$\eta<\min(\delta_\ast,\gamma_{\mathrm{sep}})/2$. Then the tests
$\lambda_1(\widehat H_{\mathcal F})\le\delta_\ast/2$ and
$\lambda_2(\widehat H_{\mathcal F})\ge\gamma_{\mathrm{sep}}/2$
select precisely the true one-dimensional class. Weyl's inequality
excludes zero-dimensional intersections by the first test and shared
planes by the second, while atom lines pass both.
\end{proof}

\begin{corollary}[Conditional consolidation of atom candidates]
\label{cor:pipeline}
Assume A1* and nonzero block coefficients. After extension and repair,
suppose every candidate is within projective distance $\varepsilon$ of a
true atom line, every atom has a candidate, and each plane projector has
error at most $e$. If distinct atoms are separated by more than
$4\varepsilon$ and every atom is more than $2(\sqrt2\varepsilon+e)$ from
any clean candidate plane not containing it, thresholds exist that retain
one candidate per atom and recover the correct blocks, with retained
direction error at most $\varepsilon$.
\end{corollary}
\begin{proof}[Proof of Corollary~\ref{cor:pipeline}]
Write $\Delta_{\mathrm{atom}}$ for the minimum inter-atom distance,
$\delta_{\mathrm{grp}}$ for the minimum nonincident atom--plane distance,
and $\kappa=\sqrt2\varepsilon+e$. The assumptions ensure nonempty threshold
intervals $2\varepsilon\le\rho_{\mathrm{dup}}<\Delta_{\mathrm{atom}}-2\varepsilon$
and $\kappa\le\tau_{\mathrm{grp}}<\delta_{\mathrm{grp}}-\kappa$.
Since $\|P_u-P_v\|_2=\sin\angle(u,v)$ bounds same-atom candidate distances by
$2\varepsilon$ and different-atom distances below by
$\Delta_{\mathrm{atom}}-2\varepsilon$, greedy consolidation keeps one
representative per atom regardless of leader order. Sign-aligned unit vectors
satisfy $\|\widehat u-u\|_2\le\sqrt2\varepsilon$, so a unit atom's plane
residual changes by at most $\kappa$, and grouping accepts the exact incidences.
By A1* and nonzero block coefficients, cross-block planes contain no atom line;
only within-block planes contain two atoms, recovering the disjoint blocks.
\end{proof}

\begin{proof}[Proof of Theorem~\ref{th:recovery-law}]
Start from the assumed aligned views $Z_t=W_S+U_{r,t}V_{r,t}^\top$.
Then $Z_t-Z_s=U_{r,t}V_{r,t}^\top-U_{r,s}V_{r,s}^\top$ has column space
$\mathcal V_t\oplus\mathcal V_s$ by the pairwise row-rank hypothesis.
For distinct $t,s,u$, the triple direct-sum hypothesis gives
$(\mathcal V_t\oplus\mathcal V_s)\cap(\mathcal V_t\oplus\mathcal V_u)
=\mathcal V_t$. Choose any orthonormal basis $Q_t$ of that intersection.
Projecting via $P_t^\perp = I_d - Q_t Q_t^\top$
gives $P_t^\perp Z_t = P_t^\perp W_S$. Since $\mathcal{P}_T = \sum_{t=1}^T
P_t^\perp = T I_d - \sum_{t=1}^T Q_t Q_t^\top$, Weyl's identity gives
$\lambda_{\min}(\mathcal{P}_T) = T - \lambda_{\max}(\sum_{t=1}^T Q_t Q_t^\top)$.
The Gram matrix $G_{\mathrm{blk}} \in \mathbb{R}^{Tr\times Tr}$ of
$[Q_1,\dots,Q_T]$ has diagonal $r\times r$ blocks $I_r$ and off-diagonal blocks
$Q_t^\top Q_s$; by the block Gershgorin theorem, $\lambda_{\max}(\sum_{t=1}^T
Q_t Q_t^\top) = \lambda_{\max}(G_{\mathrm{blk}}) \le 1 + (T-1)\max_{t\ne s}
\|Q_t^\top Q_s\|_2$, yielding $\lambda_{\min}(\mathcal P_T)\ge(T-1)(1-c)>0$ and exact recovery
$W_S = \mathcal{P}_T^{-1}\sum_{t=1}^T P_t^\perp Z_t$.
\end{proof}

\begin{proposition}[Ambiguity of the layer-local additive observation model]
\label{prop:additive}
Suppose that observations depend on unrestricted $W$ and an $s$-sparse $S$
only through $W+S$, as in $Z_t=W+S+L_t$ with fixed nuisance matrices $L_t$.
For any $H$ supported on $\supp(S)$, replacing $(W,S)$ by $(W+H,S-H)$
preserves every $Z_t$ and every product $XZ_t$ for fixed $X$ (a later nonlinear
boundary such as $\operatorname{GELU}(XW)$ can supply additional constraints).
\end{proposition}

\section{Blind Recovery: Algorithm and Numerical Bounds}
\label{app:blind}

\textbf{Exact algorithm (Theorem~\ref{th:blind}).}
An optional public dictionary labels $\Pi_\star$ after recovery.
\textbf{Step~1:}~Enumerate all $\binom{n}{2}^2$ plane pairs between epochs~$1$
and~$2$, retaining $1$D intersections and flagging shared $2$D planes
(deduplicated by exact equality).
\textbf{Step~2:}~Keep each line iff a candidate plane contains it in all epochs
$t=3,\dots,T$.
\textbf{Step~3:}~For each flagged plane $P$, find the first epoch $t^\ast\ge3$
with no plane equal to $P$ (or flag persistence), intersect $P$ with epoch
$t^\ast$'s planes, verify the two atom lines by Step~2, deduplicate, and group
each epoch's columns by disjoint two-atom planes.
\textbf{Step~4:}~For each block and epoch, evaluate
$K=[u_i,u_j]^+A_t^{\mathrm{blk}}$ over all $16$ order/sign choices, compute
$r_i=K_{11}$, $r_j=\det K/K_{11}$, $\alpha=K_{12}/K_{11}$,
$\beta=K_{11}K_{21}/\det K$, keep $|\alpha|,|\beta|\le0.8$, and select the
unique signed scale class consistent across epochs.

\textbf{Numerical implementation and perturbation bounds.}
We use eigenvalue thresholds $(\tau_1,\tau_2)$, extension tolerance
$\tau_{\mathrm{ext}}$, projector-sum refinement, greedy consolidation radius
$\rho_{\mathrm{dup}}$, grouping tolerance $\tau_{\mathrm{grp}}$, parameter slack
$\varepsilon_{\alpha,\beta}$, and scale tolerance $\tau_{\mathrm{key}}$. With
identical matchings through epoch $T-1$ and separation thereafter, $2n(n-2)$
noiseless mixed-line entries represent $2n$ distinct lines almost surely;
retaining copies costs $\Theta(n^4Tm)$ incidence work, or $O(n^4m)$ for fixed
$T\in\{3,4\}$. In Table~\ref{tab:noisy_blind}, \emph{Cond.} checks
Corollary~\ref{cor:pipeline} using ground truth as an evaluation diagnostic.
This does not make its margins available to an observation-only attacker.
The following scale-error bounds are conditional on correct block
identification and ordering; they do not guarantee either discrete choice
or selection of the correct scale branch. For such a block $A=UK$ ($U=[u_i,u_j]$) perturbed to $\widehat A=A+E$ with sign-aligned
$\|\widehat U-U\|_2\le 2\varepsilon$, let $\mu=\sigma_{\min}(U)$,
$K_{\max}=\|K\|_2$, $\varsigma=|K_{11}|$, and $r_{\max}=|\det K/K_{11}|$. If
$\mu>2\varepsilon$ and $\varsigma>\varepsilon_K$, then $\widehat K=\widehat U^+\widehat A$
satisfies $\|\widehat K-K\|_2\le\varepsilon_K=\allowbreak(\|E\|_2+2\varepsilon K_{\max})/(\mu-2\varepsilon)$
and $\varepsilon_r=\allowbreak\max\{\varepsilon_K,\allowbreak(2K_{\max}\varepsilon_K+\varepsilon_K^2+r_{\max}\varepsilon_K)/\allowbreak(\varsigma-\varepsilon_K)\}$,
bounding the errors of $\widehat K_{11}$ and $\det\widehat K/\widehat K_{11}$ via
$\widehat K-K=\allowbreak\widehat U^+(E+(U-\widehat U)K)$ and $|\det\widehat K-\det K|\le
2K_{\max}\varepsilon_K+\varepsilon_K^2$.

\section{Dictionary-Learning Comparison}
\label{app:compare}

\begin{table}[ht]
\centering
\caption{Comparison between sparse dictionary learning~\cite{agarwal2014learning},
deterministic sparse-coding uniqueness~\cite{garfinkle2019uniqueness}, and our
Regime~II block-mixing replay model.}
\label{tab:dictionary}
\scriptsize
\setlength\tabcolsep{2pt}
\begin{tabular}{@{}>{\raggedright\arraybackslash}p{0.17\linewidth}>{\raggedright\arraybackslash}p{0.25\linewidth}>{\raggedright\arraybackslash}p{0.25\linewidth}>{\raggedright\arraybackslash}p{0.25\linewidth}@{}}
\toprule
Aspect & Agarwal et al.~\cite{agarwal2014learning} & Garfinkle--Hillar~\cite{garfinkle2019uniqueness} & This paper (Regime~II) \\
\midrule
Supports & Uniform random $s$-subsets & Singleton-intersection hypergraph & Epoch-wise perfect matchings $\sigma_t$ \\
Coefficients & Independent, bounded magnitudes & General-position $k$-sparse vectors & Coupled $2\times 2$ blocks $B(\alpha,\beta)$, $\det B=1$ \\
Latent matrix & Pairwise incoherence \& spectral bound & Spark / general-position columns & $8$-sparse kernel condition A1* \\
Sample condition & $N\ge C r^2(M/m)^2\allowbreak\log(2r/\delta)$ cols & $>(k-1)\binom{\bar m}{k}$ samples per support & $Tn$ columns across $T\ge3$ epochs (no persistent pair) \\
Gauge / output & Unit-norm columns up to sign \& perm. & Identifiability up to scale \& perm. & Constructive recovery; exact scales pinned up to perm. $\Pi_\star$ \\
\bottomrule
\end{tabular}
\end{table}

\textbf{Garfinkle--Hillar and Hadamard counterexample.}
In Table~\ref{tab:dictionary}, Garfinkle and
Hillar~\cite[Thm.~1]{garfinkle2019uniqueness} require $(k-1)\binom{\bar m}{k}+1$
general-position samples per support and identify dictionaries only up to
scaling, whereas $\sysox{}$ provides two coupled columns per block per epoch.
If $\mathcal{M}$ allowed arbitrary invertible $2\times 2$ blocks, let $n=4$,
$X=I_4$, and take matchings $(12)(34)$, $(13)(24)$, $(14)(23)$ in $t=1,2,3$
with $B_H = \bigl(\begin{smallmatrix}1&1\\1&-1\end{smallmatrix}\bigr)$,
$\Pi_{\mathrm{in},t}=I_4$, and $\Pi_{\mathrm{out},t}$ orders $(1,2,3,4)$,
$(1,3,2,4)$, $(1,4,2,3)$. Then the Hadamard dictionary
$Q = \frac{1}{2}\bigl(\begin{smallmatrix}1&1&1&1\\1&1&-1&-1\\1&-1&1&-1\\1&-1&-1&1\end{smallmatrix}\bigr)$
satisfies $Q(Q^\top M_t) = A_t$ with $2$-sparse columns in $\widetilde M_t = Q^\top M_t$
($\Pi_{\mathrm{out},t}^\top\widetilde M_t [e_1,e_3,e_2,e_4]=\operatorname{diag}(B_H,B_H)$),
breaking direction identifiability under non-persistent matchings. Finally,
unit atoms $u_i=x_i/\|x_i\|_2$ with coherence $\mu=\max_{i\ne j}|u_i^\top u_j| < 1/7$
have $q$-atom Gram matrices with $\lambda_{\min}\ge 1-(q-1)\mu > 0$ for all
$q\le 8$, implying A1*.

\section{Solver Settings and Diagnostics}
\label{app:repro}
\label{app:solver-settings}

\textbf{Matching, masks, and refinement.}
Unilateral matching projects off the top-$r$ left singular space, scales columns
by $1.4826\operatorname{med}|\,\cdot\,|$, clips sparse views at $2.5$ scales,
and runs Hungarian assignment (TransLinkGuard: sorted quantiles). BiShield Stage~I
keeps ratios above the $60$th checkpoint-magnitude percentile ($\ge 3$ entries
per row/column) for $95$th-percentile-weighted sign power iteration and $5$
log-median magnitude steps. $\sysox{}$ uses
$Q_w=U_p\operatorname{diag}(\sigma_i/\sqrt{\sigma_i^2+\lambda})$ ($\lambda=0.05\sigma_{\max}^2$
initially, $0.01\sigma_{\max}^2$ after peeling) and searches top-$12$ primary/all
secondary atoms ($1$-to-$2$ matching). Scanning $u(\theta)$ ($\theta\in[0,\pi)$)
in the top-$2$ left singular basis $U_2$ of $M_0-W_{\mathrm{obf}}$ minimizes
$\sigma_2(U_2^\top(M_0-H(u(\theta))W_{\mathrm{obf}}))$, with residual power
iteration for $v$. Mask peeling alternates rank-$r$ SVD and $3.5$-scale
thresholding ($5$ steps). BiShield forms $Z=H(u)W_{\mathrm{obf}}G(v)$,
$P=Z\odot\Wpre$, $Q=Z\odot Z$, and runs $5$ sweeps
$\alpha_l\leftarrow(P\alpha_r)/(Q\alpha_r^2)$,
$\alpha_r\leftarrow(P^\top\alpha_l)/(Q^\top\alpha_l^2)$ for diagonals of
$D_l^{-1},D_r^{-1}$. Continuous block fits use
$(\alpha,\beta)\in[-0.8,0.8]^2$ outside $\supp(\widehat S)$; the released
integer-grid instance instead searches its $25$ block inverses.
The $T=1$ left-key fit projects via
$I_n-Q_{\mathrm{row},1}Q_{\mathrm{row},1}^\top$.

\textbf{Diagnostics and GELU calibration.}
Layer~0 $\sysox{}$ alternates tangent projections to residual $10^{-9}\|\Delta\|_F$
($8\times10$ dense-Jacobian error $2.53\times10^{-11}$; $5$-seed mean energy
$0.017078$). Across the $216$-tensor \sysbs{} audit (adjoint error
$1.52\times 10^{-16}$, central-difference error $2.40\times 10^{-9}$), projected
update energy is $0.68\%$ mean / $0.70\%$ median / $0.97\%$ max on SST-2 and
$0.73\%$--$0.75\%$ mean / $0.75\%$--$0.76\%$ median / $1.41\%$--$1.50\%$ max
across two QNLI key seeds; across the $213/216$ baseline-improving fits
($\|\widehat W-W\|_F<\|\Wpre-W\|_F$), the median actual-to-theoretical
$\mathrm{relW}$ ratio is $1.18\times$--$1.32\times$ ($r=0.31$--$0.52$).
GELU minimum-based scale calibration is a finite-sample estimate: the batch
need not attain the global minimum. The public-preactivation proximity filter
below provides checkpoint-assisted inverse-branch selection in GELU's
non-injective negative-output range. For GELU calibration ($m_j=\min_i\widehat G_{ij}$, public min $p_j$), target
$t_j=y_{\min}$ (if $p_j<0.995y_{\min}$, else $p_j$) rescales by $t_j/m_j$ when
discrepancy $>1.5\times10^{-3}$, cosine $>0.70$, $m_j<-10^{-4}$, and
$10$th-smallest ratio $>0.985$; inversion keeps
$\{G>10^{-4}\}\cup\{-0.12<G<-2\times10^{-3}\}$ within $0.35$ of
$R\Wpre+b_{\mathrm{pre}}$ via Newton--Raphson ($40$ SVD-PCG steps,
$\lambda=10^{-6}\|[R,\mathbf1]\|_2^2$),
and post-LN Wiener ALS runs $100$ rounds ($\lambda=10^{-5}\|[A,\mathbf1]\|_2^2$)
with norm-matched $\widehat\sigma_i$ and $5$ LS polish steps.

\textbf{Surrogate and baseline training protocol.}
All BERT surrogates, the head-only baseline, and public full fine-tuning use the
same $134$ victim-labeled examples (shuffle seed $7$), spent entirely on training
with no validation-based model selection (final-epoch weights). This shared
label budget does not include the separate activation-calibration inputs and
observations in Table~\ref{tab:protocol_scope}. Head-only trains the pooler
and linear classifier on a frozen encoder (AdamW, lr $5\times10^{-4}$,
weight decay $0.01$, batch $16$, $10$ epochs/$90$ steps, max length $128$; seeds
$42$--$46$); public full fine-tuning updates all \path{bert-base-uncased}
parameters under the same label budget (AdamW, lr $2\times10^{-5}$, gradient
clip $1.0$, no scheduler; seeds $42$--$44$). The multi-layer guard reverts a
fitted tensor to $\Wpre$ when its observable residual
$\|\widehat W-\Wpre\|_F/\|\Wpre\|_F$ exceeds a threshold: the fixed-rule
$\operatorname{median}+4\,\mathrm{MAD}$ threshold, or a fixed threshold
specified for the run. The manuscript reports fixed $g=0.05$ for the BERT
\sysbs{} sensitivity setting. For the \sysbs{} rows in
Table~\ref{tab:qwen_eval}a, the reported fixed thresholds are $g=0.15$ for
Qwen2.5-0.5B ($5/168$ tensors reverted) and $g=0.05$ for the
Qwen2.5-1.5B subset ($1/35$ reverted). The separate adaptive result in
\S\ref{sec:eval_end2end} uses the median-plus-MAD rule.
\section{Detailed Evaluation Tables}
\label{app:detailed-evaluation}

Table~\ref{tab:surrogate_comp} gives the BERT results behind
Figure~\ref{fig:results}. Tables~\ref{tab:lcaw_taxonomy}--\ref{tab:noisy_blind}
give the layer, tensor-family, activation, and replay results.

\par\noindent\begin{minipage}{\columnwidth}
\centering
\captionsetup{hypcap=false,type=table}
\caption{BERT-Base validation accuracy and victim agreement on SST-2
($872$ examples) and QNLI ($5{,}463$), with $134$ victim labels.
Values are mean $\pm$ sample SD (\%) across $5$ head-training seeds or
$3$ full-fine-tuning seeds.}
\label{tab:surrogate_comp}
\scriptsize
\setlength\tabcolsep{2pt}
\ccsAttackAssetE{}
\par\raggedright\scriptsize
On a second QNLI wrapper-key seed, \sysbs{} reaches $90.98\pm0.01\%$ accuracy
and $97.23\pm0.02\%$ victim agreement, separate from the training-seed means.
\end{minipage}\par

\begin{table*}[t]
\centering
\caption{Controlled component benchmark of $13$ wrapper configurations
across five seeds. The target is BERT Layer~0 $W_{f_1}^\top$ ($3072\times768$,
public $\mathrm{relW}=0.01991$), except for \sysbc{} ($W_o$).
The proposed method is SOP-VarPro except for \sysbc{}, which uses
conditionally aligned inputs and one extra calibration pass for boundary
regression. For $\sysox{}$, this
benchmark assumes pre-removal of $M_{L,t}$. Raw bilateral results appear
in Table~\ref{tab:bishield_family}. PP, SL, and LS denote projected peeling,
rank-$1$ SpectralLeak adaptation, and scheme-adapted least squares
(Joint I\&O for \sysbs{}).}
\label{tab:lcaw_taxonomy}
\footnotesize
\setlength\tabcolsep{1.5pt}
\ccsAttackAssetD{}
\par\vspace{1pt}\raggedright\footnotesize
$\mathrm{relW}$ is a dimensionless relative weight error (lower is better);
update-energy recovery is a percentage (higher is better), retaining the
reported aggregation.
$^\dagger$SOTER~\cite{soter}/TSQP~\cite{tsqp} share diagonal scaling $D$; NNSplitter~\cite{nnsplitter}/Magnitude~\cite{magnitude} share $1\%$ sparse patching $S$ ($12$ concrete defenses plus $\mathcal{O}_{\mathrm{prior}} = 13$ configurations). The \sysbc{} boundary reconstruction uses one calibration pass ($\mathrm{relW}=0.00127$ on Layer~0 $W_{f_1}$ and $0.00054$ on $W_o$).
$^\S$In the forward $768\times 3072$ orientation, $\Keff(d,n)$ is $d{+}2n{-}1$ ($0.29\%$) for ArrowCloak and $2d{+}3n{-}4$ ($0.46\%$) for $\mathcal{O}_{\mathrm{prior}}$.
\end{table*}

\begin{table*}[t]
\centering
\caption{Full-model recovery of BERT-Base linear components. Static
\sysbs{} and raw-view bilateral $\sysox{}$ report weight metrics across all
$72$ tensors ($12$ per family); \sysbc{} reports $35$ boundary-regression
weight estimates and $36$ functional Q/K/V fits ($T=1$).}
\label{tab:bishield_family}
\footnotesize
\setlength\tabcolsep{2pt}
\ccsAttackAssetA{}
\par\vspace{1pt}\raggedright\footnotesize
Weight entries report mean $\mathrm{relW}$ (lower is better), with
update-energy recovery (\%, higher is better) in parentheses. Mean per-tensor
BiShield gain is $\bsGain{}\times$ (ratio of mean errors $\bsRatioGain{}\times$).
$^\S$Raw-view bilateral $\sysox{}$ with local anchor propagation from Layer~0 achieves $4.82\times$ ($T{=}1$) and $6.70\times$ ($T{=}4$) gain over $\Wpre$.
$^\ddagger$\sysbc{} weight estimates comprise $12$ $W_{f_1}$
(mean $\mathrm{relW}=0.00077$), $12$ $W_o$ ($0.00088$), and $11$ $W_d$
($0.00268$). L11 $W_d$ feeds the enclave pooler and is outside the same
boundary route. On static weights, orthogonal-residual matching recovers
$100\%$ of row permutations $\Pi_{\mathrm{row}}$ and scales $D$
(median error $7.5\times 10^{-4}$).
$^\P$The $36$ \sysbc{} Q/K/V projections are functionally fitted to
attention outputs; no original-weight recovery error is assigned to them.
Calibration attention-output MSE is $2.45\times 10^{-3}\to 1.08\times 10^{-4}$;
held-out attention-output MSE is $\valQkvPublicMSE\to\valQkvRecoveredMSE$.
\end{table*}

\begin{table*}[t]
\centering
\caption{Checkpoint-guided full-width activation ablation ($n=768$, $T=4$,
$\rho=\operatorname{rank}X$): end-to-end reference
$X_{\mathrm{pub}}^{(\ell)}$ versus local anchor $X_{\mathrm{anchor}}^{(11)}$.
R1--R5 report column-support recovery; angular drift and separation are
$(\vartheta_{\mathrm{med}},\Phi_{\min})$ in radians
($\Phi_{\mathrm{med}}\in[1.02,1.12]\text{ rad}$).}
\label{tab:multilayer}
\scriptsize
\setlength\tabcolsep{4pt}
\begin{tabular}{@{}lrrrrrrrrr@{}}
\toprule
Layer & $\rho$ & R1 & R2 & R3 & R5 & $\epsilon_{\mathrm{sc}}$ & $\max\epsilon_M$ & $\epsilon_{\mathrm{Gr}}$ & $\vartheta_{\mathrm{med}}/\Phi_{\min}$ \\
\midrule
L0 Q$^\dagger$ & $647$ & $88.6$ & $98.1$ & $99.2$ & $99.93\%$ & $2.4\text{e-}8$ & $2.1\text{e-}2$ & $2.9\text{e-}4$ & $.04/.18$ \\
L0 AO & $768$ & $84.0$ & $97.2$ & $98.6$ & $100.0\%$ & $9.4\text{e-}15$ & $1.6\text{e-}12$ & $1.6\text{e-}13$ & $.16/.42$ \\
L3 Q & $768$ & $81.5$ & $95.3$ & $97.5$ & $100.0\%$ & $9.0\text{e-}15$ & $6.9\text{e-}13$ & $6.2\text{e-}14$ & $.30/.40$ \\
L6 Q & $768$ & $75.0$ & $91.7$ & $94.8$ & $100.0\%$ & $7.4\text{e-}15$ & $2.0\text{e-}13$ & $2.4\text{e-}14$ & $.50/.54$ \\
L11 Q$^\ddagger$ & $768$ & $49.9$ & $65.5$ & $68.9$ & $87.01\%$ & $6.8\text{e-}4$ & $1.4\text{e+}0$ & $6.1\text{e-}1$ & $.94/.63$ \\
\midrule
\textbf{L11 Loc.} & $768$ & $\mathbf{96.4}$ & $\mathbf{99.5}$ & $\mathbf{99.8}$ & $\mathbf{100.0\%}$ & $\mathbf{8.1\text{e-}15}$ & $\mathbf{1.2\text{e-}12}$ & $\mathbf{2.2\text{e-}14}$ & $\mathbf{.06/.63}$ \\
\bottomrule
\end{tabular}
\par\vspace{1pt}\raggedright\scriptsize
R1, R2, R3, and R5 are support percentages (higher is better);
$\epsilon_{\mathrm{sc}}$, $\max\epsilon_M$, and $\epsilon_{\mathrm{Gr}}$ are
dimensionless errors (lower is better). The sufficient angular bound in
Lemma~\ref{lem:align} uses $\Phi_{\min}/2$, not the tabulated $\Phi_{\min}$.
$^\dagger$Column supports count the $T{\times}n=3072$ per-epoch block columns; atoms count the $n=768$ directions. On rank-deficient L0 Query ($\rho=647 < 768$), R4 reaches $99.80\%$ and R5 recovers $3070/3072$ ($99.93\%$) column supports, leaving $2$ scale-flagged atoms ($\max\epsilon_M=2.1\times 10^{-2}$).
$^\ddagger$At L11 (E2E), R4 reaches $78.84\%$, R5 recovers $2673/3072$ ($87.01\%$) column supports, and Step~4 flags $248/768$ atoms for scale inconsistency.
\end{table*}

\begin{table*}[t]
\centering
\caption{Historical summary of prior-free blind recovery ($650$ trials)
under continuous random-matching keys with $\alpha,\beta\sim U[-0.8,0.8]$.
Persistent-trial counts are observed counts; bound percentages are theoretical
upper bounds from Lemma~\ref{th:persistent}. Success uses only non-persistent
eligible trials. Errors are maxima over the $644$ non-persistent trials.}
\label{tab:pure_blind}
\scriptsize
\setlength\tabcolsep{2.4pt}
\ccsAttackAssetC{}
\par\vspace{1pt}\raggedright\scriptsize
Mx/Rp denotes Step~2 rejections / Step~3 repairs. All $6$ persistent-pair
trials are flagged and excluded from the $644/644$ recovery result.
$^\dagger$Synthetic rank-$10$ matrix ($m=14, n=16, \rho=10$); all other rows use BERT SST-2 activation submatrices.
\end{table*}

\begin{table*}[t]
\centering
\caption{Noisy and quantized blind recovery for $(n,m,T)=(32,24,4)$:
$40$ non-persistent trials per row. B uses budget-informed/preset thresholds;
O uses observation-only thresholds. Support, Fits, and Unflagged are separate
pipeline statistics; the theoretical diagnostics are reported separately.}
\label{tab:noisy_blind}
\scriptsize
\setlength\tabcolsep{3pt}
\ccsAttackAssetB{}
\par\vspace{1pt}\raggedright\scriptsize
Support reports the fraction of trial records marked as exact support;
Fits counts recorded completed fits, and Unflagged counts completed fits
marked as unflagged. B and O use the same $40$ trial IDs per condition
($320$ trials, $640$ mode records). Gram-error medians include all
completed fits, including flagged fits.
Cond. checks the coverage, separation, and nonincident-plane margin conditions
of Corollary~\ref{cor:pipeline} using clean/ground-truth quantities during
evaluation. DK hold checks the direction-error bound of
Theorem~\ref{th:stability} across $1{,}280$ atoms per row; it does not certify
complete activation and key recovery. These diagnostics are not
observation-only success certificates.
\end{table*}

\end{document}